\RequirePackage{fix-cm}
\documentclass[11pt,twocolumn]{article}
\usepackage[T1]{fontenc}
\usepackage{amsmath,amssymb,amsthm,mathtools,bm}
\usepackage[defaultsups]{newtxtext}
\usepackage{newtxmath}
\usepackage[letterpaper,left=.68in,right=.68in,top=.65in,bottom=.68in]{geometry}
\usepackage{graphicx,booktabs,microtype,array}
\usepackage{tikz}
\usetikzlibrary{arrows.meta,positioning,calc,fit}
\usepackage{listings,placeins}
\usepackage[font=small,labelfont=bf,labelsep=period]{caption}
\usepackage[super,sort&compress,comma]{natbib}
\usepackage[colorlinks=true,allcolors=black]{hyperref}
\usepackage{bookmark,titlesec,stfloats,needspace,balance}
\providecommand{\doi}[1]{\href{https://doi.org/#1}{\nolinkurl{#1}}}
\allowdisplaybreaks[2]
\titleformat{\section}{\normalfont\bfseries\large}{}{0pt}{}
\titlespacing*{\section}{0pt}{9pt plus 2pt minus 1pt}{4pt}
\titleformat{\subsection}{\normalfont\bfseries\normalsize}{}{0pt}{}
\titlespacing*{\subsection}{0pt}{8pt plus 2pt minus 1pt}{3pt}
\newtheoremstyle{articlethm}{5pt}{5pt}{\normalfont}{}{\bfseries}{.}{.4em}{}
\theoremstyle{articlethm}
\newtheorem{theorem}{Theorem}
\newtheorem{lemma}[theorem]{Lemma}
\newtheorem{proposition}[theorem]{Proposition}
\newtheorem{corollary}[theorem]{Corollary}

\newtheorem{remark}[theorem]{Remark}
\newcommand{\Tr}{\operatorname{Tr}}\newcommand{\Var}{\operatorname{Var}}
\newcommand{\E}{\mathbb E}\newcommand{\Prb}{\mathbb P}
\newcommand{\R}{\mathbb R}
\newcommand{\cG}{\mathcal G}\newcommand{\cL}{\mathcal L}\newcommand{\cA}{\mathcal A}
\newcommand{\cP}{\mathcal P}\newcommand{\cH}{\mathcal H}\newcommand{\cC}{\mathcal C}
\newcommand{\cR}{\mathcal R}\newcommand{\cK}{\mathcal K}
\newcommand{\vph}{\mathsf V_{\mathrm{ph}}}\newcommand{\vcoh}{\mathsf V_{\mathrm{coh}}}
\newcommand{\ket}[1]{\left|#1\right\rangle}\newcommand{\bra}[1]{\left\langle#1\right|}
\newcommand{\kb}[1]{\ket{#1}\!\bra{#1}}\newcommand{\norm}[1]{\left\|#1\right\|}
\newcommand{\pos}[1]{\left(#1\right)_+}\newcommand{\ind}{\mathbf 1}
\DeclareMathOperator{\Bin}{Bin}\DeclareMathOperator{\rank}{rank}
\hypersetup{pdftitle={Photon-number fluctuations and exact capacity corrections for quantum optical communication},pdfauthor={Adeel Mahmood, Aaron B.~Wagner, Mark M. Wilde},pdfsubject={Main article, Methods, and Supplementary Information}}
\begin{document}
\begingroup\small
\twocolumn[\begin{@twocolumnfalse}
\begin{center}
{\LARGE\bfseries Photon-number fluctuations and exact capacity corrections for quantum optical communication\par}
\vspace{8pt}
{\large Adeel Mahmood$^{1}$, Aaron B.~Wagner$^{2}$, and Mark M. Wilde$^{2}$\par}
\vspace{5pt}
{\small $^1$Radio Systems Research, Nokia Bell Labs, USA\\
$^2$School of Electrical and Computer Engineering, Cornell University, Ithaca, New York 14853, USA\par}
\vspace{4pt}
{\small\href{mailto:adeel.mahmood@nokia.com}{adeel.mahmood@nokia.com}\quad
\href{mailto:wagner@cornell.edu}{wagner@cornell.edu}\quad
\href{mailto:wilde@cornell.edu}{wilde@cornell.edu}\par}
\end{center}
\noindent\textbf{Quantum optical channel capacities allow for arbitrarily long transmissions and require reliable decoding, whereas practical links use finite blocks and tolerate a specified decoding error. The average energy constraint conventionally used in information-theoretic analyses of optical communication permits large fluctuations in the total photon number of a transmitted block. Constraining its variance quantifies the transmitter’s control of these fluctuations and connects communication limits to measurable source statistics. We derive an exact formula for the leading finite-block correction to classical capacity for phase-insensitive bosonic Gaussian channels under mean and variance constraints. Matching achievable and converse bounds cover arbitrary joint quantum encodings and collective receivers. An optimal achievable strategy has each message encoded into a passively distributed Fock state that is generally entangled across the transmitted optical modes. Photon sources and programmable interferometers developed for boson sampling provide components for realizing these encodings. Once the variance allowance admits shot noise, ordinary coherent states recover first-order capacity but retain a strict penalty in the leading correction at every finite allowance. Passively distributed Fock states avoid this penalty and attain the optimal leading correction through controlled photon-number fluctuations, establishing a new signaling paradigm for quantum optical communication. Our results provide benchmarks for optical-source preparation and communication performance, and a foundation for extending fluctuation-sensitive limits to other communication scenarios.
}
\vspace{12pt}
\end{@twocolumnfalse}]
The capacity of a channel describes the reliable rate of communication as the number of uses grows without bound. 
In optical links, photon loss, background noise, and noise introduced by optical amplifiers limit the information carried by light. Phase-insensitive bosonic Gaussian channels provide a common quantum description of these effects, making them natural models for studying communication through optical fibers and free space.\cite{Shapiro2009,Serafini2017} For these channels, a landmark solution of the minimum-output-entropy problem established their energy-constrained classical capacities and showed that they are achieved by coherent-state encoding.\cite{Giovannetti2014Capacity,GiovannettiHolevoMari2015} Together with an earlier result for the pure-loss bosonic channel,\cite{Giovannetti2004} these findings identify the asymptotic limit for a broad class of optical links.

However, practical optical communication takes place in finite trains of pulses. A receiver must make a decision before its memory, the allowed delay, or the available optical modes are exhausted. Capacity analysis provides imperfect guidance for practical design in that it can obscure finite-length effects that disappear in the infinite-blocklength limit: two schemes that are both capacity achieving may have significantly different finite-blocklength performance. Determining the highest attainable rate at a prescribed blocklength and decoding error requires a more precise characterization of how capacity is approached.  

Finite-size optical communication is not unexplored. It is central to experimental quantum key distribution,\cite{Jouguet2013} and a second-order achievable rate for coherent-state communication over the pure-loss channel is known.\cite{WildeRenesGuha2016}A natural question in establishing a fundamental performance benchmark for finite-size optical transmissions is what transmitter resources should be held fixed. Mean photon number is a conventional starting point, but quantum optical states with the same mean can have markedly different photon-number fluctuations. We therefore ask how much information a finite optical transmission can carry when both its average energy and its photon-number fluctuations are controlled.

Under these simultaneous mean and variance constraints, we establish an exact formula for the leading correction to capacity for the full class of phase-insensitive bosonic Gaussian channels, while also allowing arbitrary quantum encodings and collective measurements.
For a positive finite variance allowance, an optical transmitter can attain the optimal leading correction by assigning each message one of two fixed total photon numbers for the entire block. Within each of these two groups of messages, different passive interferometer settings distribute the same input Fock state among the optical modes, producing distinct signals with a common total photon number. These passively distributed Fock states are generally entangled across the optical modes. 
The optimal leading correction to capacity depends on the variance, which reinforces the view that photon-number fluctuations constitute a resource distinct from the mean.

A particularly striking consequence of our analysis is that entangled
optical codewords achieve communication rates beyond the reach of
every coherent-state encoding. For these bosonic Gaussian channels,
the long-established optimality of coherent states under an
average-energy constraint implies that entangling the channel inputs
cannot increase the asymptotic classical capacity.\cite{Giovannetti2004,Giovannetti2014Capacity,GiovannettiHolevoMari2015}
However, controlling photon-number fluctuations reveals an advantage
at the leading finite-block order, even when coherent states achieve
the same capacity and the receiver may perform arbitrary collective
measurements. Under more stringent variance constraints, coherent-state
signaling is suboptimal even at first order. Our passively distributed
Fock codewords combine entanglement across the transmitted modes with
a definite total photon number for each message. They can therefore
allocate the variance allowance entirely to deliberate differences
between messages, without incurring intrinsic Poisson fluctuations.

These encodings connect the communication limits to optical
technologies already developed for multiphoton interference experiments. Fock-state
sources and passive interferometers are central to boson
sampling,\cite{AaronsonArkhipov2013,Spring2013,Broome2013,Tillmann2013,Crespi2013}
while programmable photonic processors provide control of the
transformations that encode a message.\cite{Carolan2015,Maring2024}
We further show that the optimal leading correction is retained when
each selected photon total is divided arbitrarily among any fixed
number of input modes before passive interferometry. This extension includes the preparation used in
Hong--Ou--Mandel interference\cite{HongOuMandel1987}
as well as preparations used in experiments with several
populated Fock inputs,\cite{Sturges2021} giving these distinctly
quantum optical preparations a direct role in optimal optical
communication.

\section*{Energy control beyond the mean}
A single-mode phase-insensitive bosonic Gaussian channel models attenuation, phase-insensitive amplification, or additive Gaussian noise. We write such a channel as $\mathcal G_{\kappa,\nu}$: an input state with mean photon number $N$ produces an output state with mean photon number $\kappa N+\nu$. The intensity factor is denoted by $\kappa$, and $\nu$ denotes the mean output photon number generated by a vacuum input. Physical parameters satisfy \(\kappa\geq0\) and \(\nu\geq\max\{0,\kappa-1\}\), with the stronger restriction \(\nu\geq\kappa\) for the phase-conjugating subclass. Thermal loss has $\kappa=\eta$ and $\nu=(1-\eta)N_B$, where $N_B$ is the mean photon number of a thermal state of the environment; thermal amplification has $\kappa=G$ and $\nu=(G-1)(N_B+1)$. Additive noise has $\kappa=1$. 

Now consider $n$ independent, identical uses of the channel $\mathcal G_{\kappa,\nu}$, with no preshared entanglement or feedback. In a general scheme for communication, the transmitted states may nevertheless be entangled across these uses, and the receiver may measure all outputs jointly. If $\overline\rho$ is the input state averaged over the equally likely messages, we impose the mean and variance constraints
\begin{equation}\label{eq:constraints}
 \begin{aligned}
 \operatorname{Tr}[\widehat N_n\overline\rho]&\le nN,\qquad
 \operatorname{Var}_{\overline\rho}(\widehat N_n)\le nV,
 \end{aligned}
\end{equation}
where the total photon number operator is defined as
\begin{equation}\label{eq:totalnumber}
 \widehat N_n\coloneqq\sum_{i=1}^{n}a_i^\dagger a_i.
 \end{equation}
Here $a_i$ and $a_i^\dagger$ are the annihilation and creation operators of optical mode $i$. The variance is that of an actual measurement of the total transmitted photon number. The photon-number variance of the average transmitted state \(\overline{\rho}\) includes both fluctuations within individual codewords and differences in mean photon number between codewords.

Practical optical sources are characterized by both their mean output power and the fluctuations of that output over a specified observation time. A mean-power specification alone leaves the variability of individual transmissions undetermined. This variability matters for reproducible signal preparation and for selecting operating margins when equipment responds to energy accumulated over that interval. At a fixed optical frequency, the total photon number is proportional to the energy of a transmitted block, so its mean and variance quantify average energy expenditure and fluctuations in that expenditure. The mean--variance constraints in \eqref{eq:constraints} concern energy integrated over the block and can be supplemented by limits on individual pulse peaks when required by the hardware.

Photon-number fluctuations remain relevant even when a pure quantum state is prepared perfectly reproducibly. A coherent state has Poisson photon statistics, with variance equal to its mean, whereas a state of definite total photon number has zero photon-number variance. For positive mean photon number, the Fano factor is defined as the photon-number variance divided by the mean. Its Poisson reference value is one, with values below and above one describing sub-Poissonian and super-Poissonian fluctuations, respectively.\cite{Mandel:79} When the mean total photon number is \(nN>0\), the variance constraint in \eqref{eq:constraints} bounds the block Fano factor by \(V/N\), connecting our model directly to a familiar measure of optical fluctuations. 

We adopt a linear variance allowance \(nV\) to describe sources whose total photon-number variance grows at most proportionally to the number of modes. This scaling holds for independent photon counts with uniformly bounded per-mode variances. It also holds for correlated counts if each mode's variance plus the sum of its absolute covariances with the other modes is bounded independently of \(n\). Under \eqref{eq:constraints}, Chebyshev's inequality bounds the probability of exceeding \(n(N+\delta)\) photons by \(V/(n\delta^2)\), for any \(\delta>0\). Thus, the probability that the energy per mode exceeds its prescribed budget by a fixed amount tends to zero as the number of modes grows, giving a direct statistical meaning to the source-stability requirement.

Beyond the motivations given above, the mean--variance framework resolves a genuine information-theoretic limitation of the traditional mean-only formulation. An average constraint alone permits a code to allocate disproportionately more energy to the messages it decodes successfully while sacrificing others. Under a mean-only constraint, rates above capacity can be achieved with decoding error bounded away from one.\cite{WildeWinter2014} Earlier work recovered a sharp threshold for capacity by imposing a photon-number cutoff proportional to $n$ and requiring the code to lie below it with probability approaching one.\cite{WildeWinter2014,Bardhan2015} Above capacity, the decoding error then approaches one, rather than merely remaining nonzero. This property is called a \emph{strong converse}. Following the mean--variance framework from classical information theory\cite{MahmoodWagner2024,MahmoodWagner2025} that has recently been extended to classical--quantum channels,\cite{cqpaper_mean_var} here we instead control fluctuations without forbidding every high-energy event. Our main result shows that every fixed finite~$V$ restores a common first-order limit and, beyond that, determines its precise leading correction. The variance constraint in \eqref{eq:constraints} permits fluctuations in total
photon number of order $\sqrt{n}$. The mean--variance model thus resolves a transmitter property that matters at the same scale
as the correction being studied, as we shall see in the next section.

\section*{The information carried by a finite optical block}
Let $M^*(n,\varepsilon,N,V)$ be the largest number of equiprobable messages that can be distinguished with average error at most $\varepsilon$ under~\eqref{eq:constraints}. Then $\log_2M^*$ is the number of information bits per block; the rate in bits per optical mode is $\frac{1}{n}\log_2M^*$. The capacity function, the bosonic entropy function, and the increase in capacity per additional mean input photon are respectively given by
\begin{equation}\label{eq:capacity}
 \begin{aligned}
 C(N)&\coloneqq g(\kappa N+\nu)-g(\nu),\\
 g(x)&\coloneqq(x+1)\log_2(x+1)-x\log_2x,\\
 \lambda&\coloneqq \frac{\partial}{\partial N}C(N)=\kappa\log_2\!\left(1+\frac1{\kappa N+\nu}\right),
 \end{aligned}
\end{equation}
where $x\geq 0$ and  $g(0)\coloneqq0$.

We now state our main result:

\begin{theorem}[Photon-number mean--variance limit]\label{thm:main}
Consider a phase-insensitive bosonic Gaussian channel with physical parameters \(\kappa>0\) and \((\kappa,\nu)\neq(1,0)\).
Under the constraints~\eqref{eq:constraints}, let $N>0$, $0\le V<\infty$, and $0<\varepsilon<1$. With $C(N)$ and $\lambda$ given by~\eqref{eq:capacity},
\begin{equation}\label{eq:main}
 \log_2 M^*(n,\varepsilon,N,V)
 =nC(N)+\sqrt n\,r_\varepsilon(N,V)+O(\log n).
\end{equation}
The second-order coefficient $r_\varepsilon(N,V)$ is the unique real number $r$ satisfying
\begin{equation}\label{eq:scalar}
 \min_{\substack{\mathbb E S=0\\\operatorname{Var}(S)= V}}
 \mathbb E\!\left[\Phi\!\left(
 \frac{r-\lambda S}{\sqrt{\mathsf V_{\rm ph}(N)}}
 \right)\right]=\varepsilon.
\end{equation}
Here $\Phi$ is the standard normal cumulative distribution function. Define $\beta_x\coloneqq\log_2(1+1/x)$ for $x>0$. The information variance~$\mathsf V_{\rm ph}(N)$ is defined as
\begin{equation}\label{eq:dispersion}
\begin{aligned}
 \mathsf V_{\rm ph}(N)\coloneqq{}&\nu(\nu+1)
 (\beta_{\kappa N+\nu}-\beta_\nu)^2\\
 &+\kappa N(2\nu+1-\kappa)\beta_{\kappa N+\nu}^{\,2}.
\end{aligned}
\end{equation}
The first term of $\mathsf V_{\rm ph}(N)$ is zero at $\nu=0$ by continuity. This variance is positive under the stated assumptions and is measured in squared bits, unlike the photon-number variance allowance $V$. The minimizing distribution in~\eqref{eq:scalar} is unique. For $V>0$ it uses exactly two offsets, one below zero and one above. For $V=0$ it assigns probability one to $S=0$. The $O(\log n)$ remainder in~\eqref{eq:main} is bounded in absolute value by $B\log_2n$ for $n\ge n_0$, where $B$ and $n_0$ depend only on the fixed channel, $N$, $V$, and $\varepsilon$.
\end{theorem}

Zero input energy, complete signal erasure, and the identity channel are treated separately in Methods.

Equation~\eqref{eq:scalar} separates two fluctuations. Consider a code with logarithmic size \(nC(N)+r\sqrt n+o(\sqrt n)\), using a single-input passively distributed Fock signal with $k=nN+s\sqrt n+O(1)$ photons. Expanding its capacity contribution gives $nC(k/n)=nC(N)+\lambda s\sqrt n+O(1)$ for fixed $s$. The effective second-order rate relative to this shifted capacity is therefore $r-\lambda s$. For this signal family, the residual information fluctuations have asymptotic variance $n\mathsf V_{\rm ph}(N)$, giving the conditional error benchmark $\Phi((r-\lambda s)/\sqrt{\mathsf V_{\rm ph}(N)})$. Minimizing this benchmark over photon-number offsets $S$ with $\mathbb E S\le0$ and $\operatorname{Var}(S)\le V$ yields~\eqref{eq:scalar}, with both constraints saturated at the optimum.

At $V=0$, we have that $S=0$ and $r_\varepsilon(N,0)=\sqrt{\mathsf V_{\rm ph}(N)}\,\Phi^{-1}(\varepsilon)$. This has the familiar Gaussian-quantile form of finite-dimensional classical--quantum coding,\cite{TomamichelTan2015} but with a different dispersion reflecting fixed photon number and optical noise. With $V>0$, the two groups of messages can have different conditional errors while meeting the same average-error target. Increasing the photon number for one group lowers its error, at the cost of a higher error for the other group.

The expansion \eqref{eq:main} yields a computable finite-block approximation:
\begin{equation}\label{eq:normal}
 R_{\rm app}(n)\coloneqq C(N)+r_\varepsilon(N,V)/\sqrt n.
\end{equation}
Such approximations connect capacity with finite-block design.\cite{PolyanskiyPoorVerdu2010} The rate remainder is $O((\log n)/n)$ for fixed parameters, but its constants are not evaluated here. We therefore distinguish the approximation~\eqref{eq:normal} from the nonasymptotic bounds used below.

\section*{Why passively distributed Fock states are optimal}
The signaling states that attain the expansion in Theorem~\ref{thm:main} have a simple optical description. For a unit vector $u\in\mathbb C^n$, define
\begin{equation}\label{eq:signal}
 |u;k\rangle\coloneqq\frac{1}{\sqrt{k!}}
 \left(\sum_{i=1}^{n}u_i a_i^\dagger\right)^k|0\rangle^{\otimes n}.
\end{equation}
Equation~\eqref{eq:signal} describes a passively distributed Fock state prepared by applying an interferometer to $|k,0,\ldots,0\rangle$. The interferometer's first column is~$u$, so all photons occupy the same optical supermode, distributed coherently among the $n$ physical modes. Its mode profile $u$ carries the message (Fig.~\ref{fig:architecture}). For $k>0$, the state is entangled across any partition of the physical modes on which $u$ has nonzero weight on both sides.\cite{Kim2002} Supplementary Section~\ref{supp:subsec:numbercoherent} gives its Schmidt decomposition. We first explain this single-input construction, then extend it to several occupied input modes.

Pure loss reveals why this encoding is useful. Equal attenuation in every mode changes the photon number without changing the supermode carrying the message. For the pure-loss channel $\mathcal L_\eta$ of transmissivity $\eta$,
\begin{equation}\label{eq:loss-preserves-direction}
 \mathcal L_\eta^{\otimes n}(|u;k\rangle\langle u;k|)
 =\sum_{\ell=0}^{k}\binom{k}{\ell}\eta^\ell(1-\eta)^{k-\ell}|u;\ell\rangle\langle u;\ell|.
\end{equation}
Conditional on $\ell$ surviving photons, the received state remains pure. Whenever photons survive, their normalized mode profile is still $u$. Loss reduces the number of excitations available for distinguishing messages without randomizing that profile. This conditional preservation of purity is the fixed-photon-number counterpart of coherent-state purity under attenuation; the unconditional output is generally mixed because the survivor count is uncertain.

\begin{figure*}[!t]
\centering\resizebox{.98\textwidth}{!}{\begin{tikzpicture}[>=Latex,
 font=\rmfamily\fontsize{8}{9.5}\selectfont,
 box/.style={draw,rounded corners=2pt,align=center,text width=3.15cm,minimum height=1.25cm,inner sep=4pt},
 every path/.style={line width=.6pt}]
\node[anchor=west,font=\rmfamily\bfseries\fontsize{9}{11}\selectfont] at (-.25,1.05) {Optical preparation and decoding};
\node[box] (source) at (1.4,0) {Number source\\$|k\rangle\otimes|0\rangle^{\otimes(n-1)}$};
\node[box] (unitary) at (5.25,0) {Passive interferometer\\$\widehat U_u\longrightarrow |u;k\rangle$};
\node[box] (channel) at (9.1,0) {Identical channel uses\\$\mathcal G_{\kappa,\nu}^{\otimes n}$};
\node[box] (receiver) at (12.95,0) {Collective receiver\\pretty-good measurement};
\draw[->] (source)--(unitary); \draw[->] (unitary)--(channel); \draw[->] (channel)--(receiver);
\node[align=center,text width=14.8cm] at (7.15,-1.03) {Two photon totals for $V>0$, one for $V=0$. Within each group, the transmitter encodes the message in the mode direction $u$.};
\node[anchor=west,font=\rmfamily\bfseries\fontsize{9}{11}\selectfont] at (-.25,-1.88) {The particle description of the same optical channel};
\node[box] (k) at (1.4,-2.95) {Input photon sector\\$\operatorname{Sym}^{k}(\mathbb C^n)$};
\node[box] (loss) at (5.25,-2.95) {Pure loss: partial trace\\$k\longrightarrow\ell$ particles};
\node[box] (amp) at (9.1,-2.95) {Amplification\\symmetric cloning\\$\ell\longrightarrow j$ particles};
\node[box] (j) at (12.95,-2.95) {Output photon sector\\$\operatorname{Sym}^{j}(\mathbb C^n)$};
\draw[->] (k)--(loss); \draw[->] (loss)--(amp); \draw[->] (amp)--(j);
\node[align=center,text width=14.8cm] at (7.15,-4.03) {Particle labels are mathematical; the physical block still contains $n$ optical modes.};
\end{tikzpicture}
}
\caption{\textbf{Encoding with passively distributed Fock states and the particle picture behind the proof.} In the basic single-input construction, a Fock state and vacuum modes enter a passive interferometer. Its setting encodes a message in $|u;k\rangle$ without changing $k$. The signals are generally entangled across the optical modes. The transmitted block then encounters $n$ identical bosonic Gaussian channels and a collective decoding measurement. The lower row is a mathematical correspondence, conditioned on the intermediate and output photon numbers. A $k$-photon state in $n$ modes is a symmetric state of $k$ particles with $n$ possible single-particle modes. Loss removes particles by a partial trace; amplification acts as an optimal symmetric cloning channel.}\label{fig:architecture}
\end{figure*}
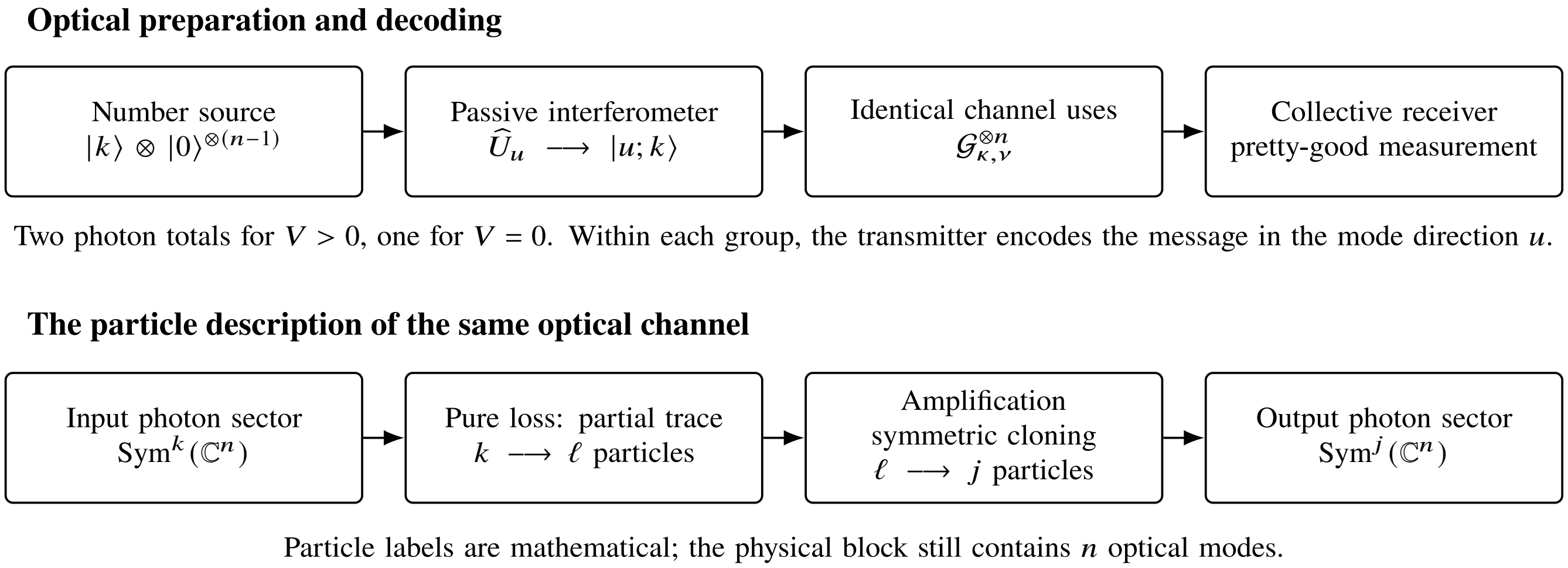

Amplification adds excitations and noise, so conditional purity alone no longer characterizes the optimum. Every phase-covariant bosonic Gaussian channel can be decomposed as pure loss followed by quantum-limited amplification.\cite{GarciaPatron2012} To understand both operations, identify the $n$-mode, $k$-photon space with the symmetric space of $k$ particles, each having $n$ possible modes. The state in~\eqref{eq:signal} becomes $|u\rangle^{\otimes k}$; these mathematical particle labels are distinct from the physical modes across which the optical state is entangled. Conditional on $\ell$ survivors, loss is a partial trace. Conditional on $j$ output photons, amplification is a universal symmetric $\ell$-to-$j$ cloning channel.\cite{Werner1998,Scarani2005} The phase-conjugating case is reduced to this setting in Methods.

The converse must control arbitrary codewords. For fixed input and output photon numbers, the states $|u;k\rangle$ produce the most concentrated output spectra: the largest eigenvalues contain as much probability as possible. Inspired by bosonic output majorization,\cite{MariGiovannettiHolevo2014,GiovannettiHolevoMari2015} we use the Lieb--Solovej theorem for symmetric cloning\cite{LiebSolovej2016} to obtain the following comparison (Supplementary Theorem~\ref{supp:thm:sectormaj}):

\noindent\textbf{Photon-sector majorization.} Fix $k$ input photons and $j$ output photons. Every input state with total photon number $k$ has the same probability of producing $j$. Conditional on that outcome having nonzero probability, the output eigenvalues for any \(k\)-photon input are majorized by those from the input $|u;k\rangle$: i.e., the sum of the largest $q$ eigenvalues is no larger, for every~$q$. The output from \(|u;k\rangle\) thus has the most concentrated spectrum in each photon-number sector. 

This concentration has a direct role in the converse. We compare each received signal with a common thermal reference state at the mean output energy, defined in~\eqref{eq:referencepair}. Its eigenvalues are equal within each photon-number sector. A test on a subspace of a given dimension can therefore capture more signal probability without accepting more reference probability. Majorization gives this comparison for every dimension, as quantified in~\eqref{eq:testingcomparison}. A common eigenvalue ordering preserves the comparison when we average over lost photons. Controlling coherence between input sectors then extends the converse to arbitrary encodings, giving the same scalar limit as achievability.

To attain~\eqref{eq:main}, we assign messages photon totals $k_{\pm}=nN+s_{\pm}\sqrt n+O(1)$ using the optimal offsets $s_\pm$ determined by the optimization problem in~\eqref{eq:scalar}, and choose independent interferometer directions within each group. Rounding the totals and their message fractions preserves the constraints~\eqref{eq:constraints}. The receiver uses the pretty-good measurement; Cheng's trace inequality\cite{Cheng2023} bounds its error through binary discrimination costs and the same photon-counting likelihoods used in the converse. Their fluctuations give the Gaussian optimization~\eqref{eq:scalar}, with the $O(\log n)$ remainder controlled in Methods and the supplement. Two total photon numbers thus attain the expansion, although the exact optimum at a particular short blocklength can require more (Supplementary Section~\ref{supp:subsec:scalarfacts}).

We further show that all photons need not enter through one source mode, as in \eqref{eq:signal}. Any prescribed division of a selected total $k$ among a fixed number $d_{\rm in}$ of input modes can be used: prepare $|k_1,\ldots,k_{d_{\rm in}},0,\ldots,0\rangle$, with $\sum_i k_i=k$, and encode the message through a passive interferometer. These more general passively distributed Fock states retain the capacity, optimal leading correction, and $O(\log n)$ remainder in~\eqref{eq:main} (Supplementary Proposition~\ref{supp:prop:multimodefock}). The number $d_{\rm in}$ remains fixed as $n$ grows, while the individual photon occupations can grow and vary between messages. These inputs need not produce the exact extremal spectrum: the additional output mixing shifts the information threshold by only $O(\log n)$, up to a vanishing probability error, below the leading $\sqrt n$ correction.

\section*{Quantifying the finite-block improvement}

Let us compare our optimal signaling scheme, based on passively distributed Fock states, with conventional coherent-state signaling. Let
$\boldsymbol\alpha\coloneqq (\alpha_1,\ldots,\alpha_n) \in \mathbb{C}^n$ denote the
amplitude vector selected by the encoder for the $n$-mode product coherent state and let
$E\coloneqq\sum_{i=1}^{n}|\alpha_i|^2$.
Conditional on the selected amplitude \(\boldsymbol\alpha\), the total photon-number outcome \(K\) is Poisson with mean~\(E\). Averaging over this selection gives the photon-number distribution of \(\bar\rho\). Consequently,
\begin{equation}\label{eq:coherentvariance}
 \operatorname{Var}_{\overline\rho}(\widehat N_n)
 =\mathbb E[E]+\operatorname{Var}(E),
\end{equation}
Here the expectation averages over messages and any encoder randomness. The first term is intrinsic shot noise; the second is variation in the selected energy. Passively distributed Fock signals have no intrinsic photon number variance, leaving the full allowance for differences between messages. Equation~\eqref{eq:coherentvariance} implies $\mathbb E[E]\le n\min\{N,V\}$, and the optimal coherent-state first-order rate is $C(\min\{N,V\})$ (Supplementary Theorem~\ref{coh:thm:coherent}). Thus capacity is recovered only for $V\ge N$. At $V=0$, coherent signaling can use only vacuum, whereas Fock signaling can use a common nonzero photon number. For $V<N$, Figure~\ref{fig:coherentfinite} depicts a certified finite-block advantage; Supplementary Section~\ref{supp:subsec:coherentcomparison} gives the bounds.

\begin{figure}[!t]
\centering\includegraphics[width=\columnwidth]{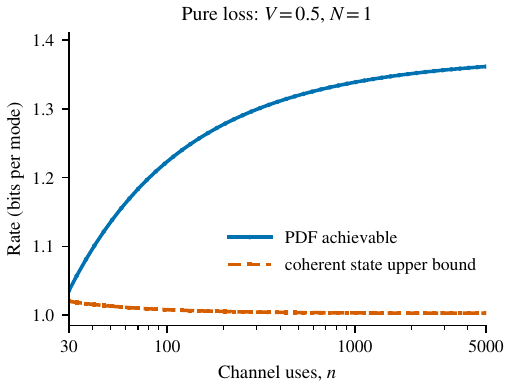}
\caption{\textbf{A finite-block advantage over coherent signaling.} Pure loss with $\eta=0.5$, $N=1$, $V=0.5$, and $\varepsilon=0.1$. PDF denotes passively distributed Fock states. The single-input construction uses exactly $n$ photons per message. Its achievable bound~\eqref{supp:eq:recomputedpgmbound} exceeds the Holevo--Fano upper bound~\eqref{supp:eq:comparisonholevofano} for every coherent-state encoder at all $49$ evaluated blocklengths. Both bounds allow collective decoding. Lines join the certified integer-blocklength points; the code, data, and exact-arithmetic certificates accompany the paper.}\label{fig:coherentfinite}
\end{figure}

For every finite $V\ge N$ under Theorem~\ref{thm:main}, coherent signals recover capacity but have a strictly smaller $\sqrt n$ coefficient. Shot noise raises their information variance to $\mathsf V_{\rm ph}(N)+N[\frac{\partial}{\partial N}C(N)]^2$ and leaves only $V-N$ for fluctuations in selected energy. Methods and Supplementary Section~\ref{supp:sec:coherent} derive the restricted coefficient and prove the strict gap. This establishes an advantage of signals entangled across the transmitted modes over every coherent-state encoding, without preshared entanglement. The comparison leaves open whether separable nonclassical encodings can attain the same correction. Figure~\ref{fig:coherentcomparison} illustrates the leading-rate gap using asymptotic approximations.

\begin{figure}[!t]
\centering\includegraphics[width=\columnwidth]{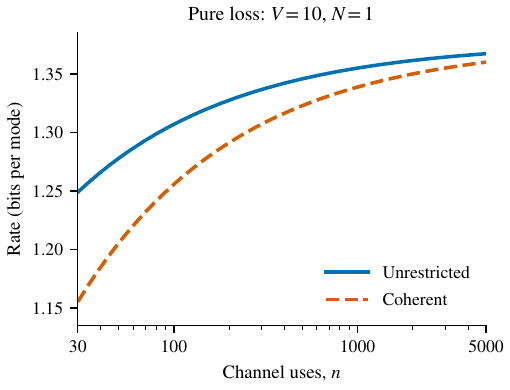}
\caption{\textbf{A second-order advantage over coherent signaling.} Pure loss with $\eta=0.5$, $N=1$, $V=10$, and $\varepsilon=0.1$. The curves show the second-order rate approximations for unrestricted and coherent-state signaling; they are not finite-block bounds.}\label{fig:coherentcomparison}
\end{figure}

Allowing several occupied inputs makes the connection to multiphoton interference direct. A balanced beam splitter acting on $|1,1\rangle$ produces the Hong--Ou--Mandel superposition $(|2,0\rangle-|0,2\rangle)/\sqrt2$, up to phase convention: destructive interference eliminates coincident detections.\cite{HongOuMandel1987} This state belongs to the extended family, which permits larger photon numbers and more output modes. Fock inputs followed by passive interferometry also form the preparation architecture of boson sampling,\cite{AaronsonArkhipov2013} realized in its four pioneering demonstrations.\cite{Spring2013,Broome2013,Tillmann2013,Crespi2013} Our result gives this family of multiphoton preparations a communication role, with a provable leading-rate advantage over coherent signals.

Programmable photonic processors,\cite{Carolan2015,Maring2024} efficient photon sources, and low-loss interferometers\cite{Loredo2017,Wang2017,Wang2019} provide components for exploring these encodings. Experiments interfering pairs of higher-order Fock states are particularly close to the several-input construction.\cite{Sturges2021} A balanced division requires approximately $k/d_{\rm in}$ photons per source, giving flexibility without changing the leading rate. Those occupations still grow with blocklength: the theorem does not automatically cover an increasing number of single-photon inputs. Heralded Fock-state preparation also has fidelity and generation-rate costs,\cite{Tiedau2019} and photon counting in a boson sampler does not implement the general collective decoder assumed here. Supplementary Section~\ref{supp:subsec:experimentalpreparation} relates the demonstrated capabilities to these remaining requirements. Preparation loss, source repetition and heralding rates, interferometer reconfiguration time, and receiver complexity therefore enter an assessment of practical throughput.

\section*{Quantifying the capacity-correction improvement}

Figure~\ref{fig:channels} compares the approximation~\eqref{eq:normal} at fixed mean photon number and error, with different variance allowances. Increasing $V$ does not change capacity, but it reduces the backoff needed at the chosen reliability. For the thermal-loss example in Figure~\ref{fig:channels}(a), the second-order coefficients $r_{0.1}(1,V)$ for $V=0$ and $V=50$ are approximately $-1.381$ and $-0.590$ bits. At $n=1{,}000$, their predicted rates differ by about $0.025$ bits per mode. Within the approximation, reaching a backoff of $0.01$ bits per mode requires about $19{,}100$ rather than $3{,}480$ uses. These are design estimates, not finite-block guarantees.

\begin{figure*}[!t]
\centering\includegraphics[width=\textwidth]{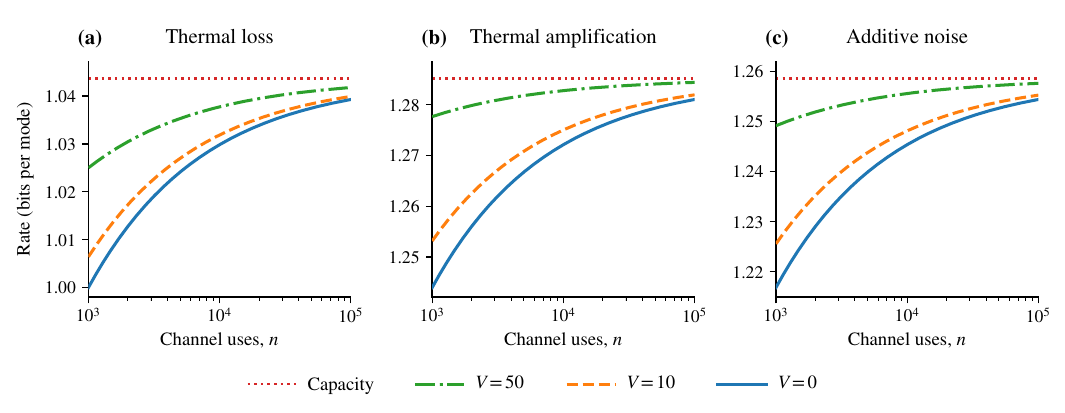}
\caption{\textbf{Photon-number variance controls the approach to capacity.} Second-order rate approximations~\eqref{eq:normal} for $N=1$, $\varepsilon=0.1$, and variance allowances $V=50,10,0$. \textbf{a}, Thermal loss with transmissivity $\eta=0.5$ and environmental occupation $N_B=0.2$ ($\kappa=0.5$, $\nu=0.1$). \textbf{b}, Thermal amplification with gain $G=1.5$ and $N_B=0.2$ ($\kappa=1.5$, $\nu=0.6$). \textbf{c}, Additive Gaussian noise with $\kappa=1$ and $\nu=0.3$. The dotted lines indicate capacity. The curves are approximations, not certified achievable rates. The parameters are illustrative, and a larger variance allowance permits a transmitter to retain any scheme using a smaller variance.}\label{fig:channels}
\end{figure*}

The examples also clarify the scale of the resource. At mean $nN$, the relative standard deviation permitted by~\eqref{eq:constraints} is $\sqrt{V/n}/N$. Even $V=50$ therefore allows only about $22\%$ relative fluctuation at $n=1{,}000$, decreasing with blocklength. For the thermal-loss curve at $V=50$, about $94.3\%$ of messages use the higher photon number and $5.7\%$ the lower. Their respective offsets $(k-n)/\sqrt n$ approach approximately $+1.74$ and $-28.71$. The more frequent setting is only slightly above the mean, while the rarer setting lies much farther below it. Figure~\ref{fig:reliability} shows the broader trade with error tolerance. A positive correction at some errors does not contradict capacity: it is an $O(n^{-1/2})$ rate excess and vanishes as $n$ increases. Taking $V$ to infinity before this limit would define a different problem.

\begin{figure}[!t]
\centering\includegraphics[width=\columnwidth]{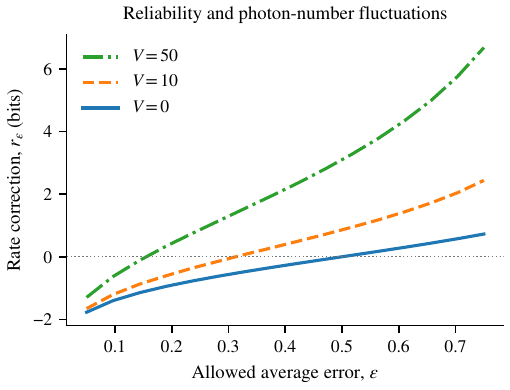}
\caption{\textbf{The reliability--fluctuation trade-off.} The second-order coefficient $r_\varepsilon(N,V)$ for the thermal-loss channel of Fig.~\ref{fig:channels}(a), as a function of allowed average error. At $V=0$ it is a rescaled Gaussian quantile. Allowing a distribution of photon-number offsets changes that dependence. Curves join numerically computed roots.}\label{fig:reliability}
\end{figure}

\begin{figure}[!t]
\centering\includegraphics[width=.90\columnwidth]{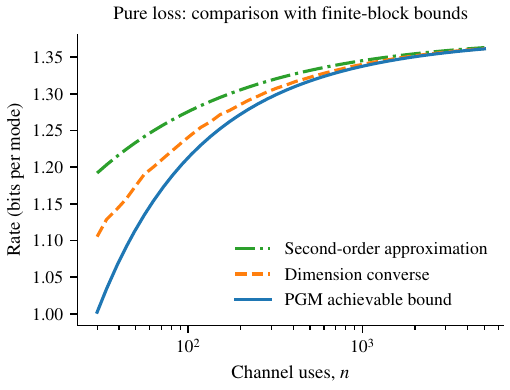}
\caption{\textbf{Checking a Gaussian approximation against finite-block limits.} Pure loss with $\eta=0.5$, $N=1$, $V=0$ and $\varepsilon=0.1$. The single-input pretty-good-measurement lower rate and dimension-converse upper rate follow from~\eqref{eq:finitebounds}; the achievable curve includes a conservative allowance for integer message size. The second-order approximation approaches the bounds but is not itself a finite-$n$ bound. At shorter blocks, the approximation overestimates the finite-block converse.}\label{fig:finite}

\end{figure}

Figure~\ref{fig:finite} compares~\eqref{eq:normal} with nonasymptotic bounds for pure loss at fixed photon number. The approximation approaches these bounds as the block grows, but exceeds the converse at shorter blocks. Quantifying a particular finite-block advantage therefore requires the certified bounds.

\FloatBarrier
\balance
\section*{Outlook}

Photon-number control changes both the precision of optical capacity limits and the states that attain them. The mean--variance framework brings source statistics into the definition of an optimal communication system: optical states with the same mean energy can have different communication capabilities at finite blocklength. Passively distributed Fock states attain the optimal leading correction, providing a benchmark against which experimentally prepared signals and collective receivers can be assessed. Their connection to multiphoton interference makes this benchmark relevant to a growing range of quantum optical state preparation techniques.

\indent The next step is to develop codes and receivers that approach these limits with realistic source fidelity, loss, memory, and processing time. This calls for a joint study of photon statistics, optical state preparation, and decoding, with communication performance guiding the use of nonclassical light. Higher-order constraints on photon statistics,\cite{adeel_multifaceted} correlations between channel uses, unequal transmission losses, and communication networks with several senders or receivers offer further directions. Such extensions could reveal when controlling fluctuations changes the useful optical states and how the communication gains survive implementation costs. The results open a research program in which the fluctuations that experiments can prepare, stabilize, and measure become quantitative resources for the design of optical communication systems.

\section*{Acknowledgments}
A.B.W.\ and M.M.W.~acknowledge support from the Cornell University School of Electrical and Computer Engineering.

\section*{Statement of AI assistance}
ChatGPT Astra 6 and 6.2 (OpenAI) were used in developing and checking mathematical arguments, revising the exposition, preparing the manuscript, locating and checking literature, and writing code for numerical checks and figures. AI-assisted checks were internal audits, not independent external peer review or formal verification. The authors retain responsibility for the manuscript and its claims.
\label{page:mainend}
\clearpage
\endgroup
\nobalance
\twocolumn
\label{page:references}
\section*{References}
\renewcommand{\refname}{}
\begingroup\fontsize{8.7}{9.9}\selectfont\setlength{\bibsep}{.5pt}\vspace{-12pt}
\bibliographystyle{unsrtnat}
\bibliography{references}
\endgroup
\clearpage
\begingroup\small
\setlength{\abovedisplayskip}{6pt plus 2pt minus 1pt}
\setlength{\belowdisplayskip}{6pt plus 2pt minus 1pt}
\setlength{\abovedisplayshortskip}{3pt plus 1pt}
\setlength{\belowdisplayshortskip}{4pt plus 1pt}
\section*{Methods}\label{page:methods}
\subsection*{Channel convention and boundary cases}
Define $D(z)\coloneqq\exp(za^\dagger-\overline z a)$ and $\chi_\rho(z)\coloneqq\operatorname{Tr}[\rho D(z)]$. The phase-covariant bosonic Gaussian channel $\mathcal G_{\kappa,\nu}$ acts as\cite{Serafini2017}
\begin{equation}\label{eq:char}
 \chi_{\mathcal G_{\kappa,\nu}(\rho)}(z)=
 \chi_\rho(\sqrt\kappa z)e^{-[\nu+(1-\kappa)/2]|z|^2}.
\end{equation}
A thermal state of mean photon number $x\ge0$ is defined as
\begin{equation}\label{eq:thermal}
 \tau_x\coloneqq\frac1{x+1}\sum_{j=0}^{\infty}
 \left(\frac{x}{x+1}\right)^j|j\rangle\langle j|.
\end{equation}
At $x=0$, it is vacuum. The product channel $\mathcal G_{\kappa,\nu}^{\otimes n}$ commutes with passive interferometers: a unitary rotation of the characteristic-function argument preserves its Euclidean norm, while the gain and noise factors in~\eqref{eq:char} are identical in every mode. Unequal channel parameters across the block would invalidate this step. For pure loss,~\eqref{eq:dispersion} becomes
\begin{equation}
 \mathsf V_{\rm ph}(N)=\eta(1-\eta)N\beta_{\eta N}^{\,2},
\end{equation}
which records the binomial variance of the surviving photon number.

A phase-conjugating bosonic Gaussian channel replaces the argument in~\eqref{eq:char} by $-\sqrt\kappa\,\overline z$. We have the following correspondence with the covariant channel. Sending each codeword \(\rho^m\) through the phase-conjugating channel produces  the same output as sending its transpose in the Fock basis through the phase-covariant channel at the same parameters $\kappa$ and $\nu$. This global transposition also preserves the two moments in~\eqref{eq:constraints}.

The zero-energy case requires no assumption of channel Gaussianity: \(N=0\) forces the unique multimode vacuum input for every channel. Separately, $\kappa=0$ makes any channel in this phase-insensitive family a replacer, whose output is independent of its input. In either case every code has success probability $1/M$, and
\begin{equation}\label{eq:replacer}
 M^*(n,\varepsilon,N,V)=\lfloor(1-\varepsilon)^{-1}\rfloor.
\end{equation}

The identity channel, $(\kappa,\nu)=(1,0)$, is a distinct degenerate boundary. For $N>0$ its expansion is
\begin{equation}\label{eq:identitymain}
 \log_2M^*=ng(N)+\sqrt n\,\beta_N
 \sqrt{\frac{V\varepsilon}{1-\varepsilon}}+o(\sqrt n).
\end{equation}
Since the variance in~\eqref{eq:dispersion} vanishes for the identity channel, \eqref{eq:scalar} does not apply. Supplementary Section~\ref{supp:subsec:identity} establishes \eqref{eq:identitymain} directly using a photon-sector dimension argument.

\subsection*{Photon sectors, loss, and amplification}
Let $\mathcal H_{n,k}$ be the span of Fock vectors $|m_1,\ldots,m_n\rangle$ with $\sum_{i=1}^n m_i=k$, and let $\Pi_{n,k}$ be the orthogonal projector onto this space. Then
\begin{equation}\label{eq:dimension}
 \begin{aligned}
 d_{n,k}&\coloneqq\dim\mathcal H_{n,k}=\binom{n+k-1}{k},\\
 \mathcal H_{n,k}&\cong\operatorname{Sym}^k(\mathbb C^n).
 \end{aligned}
\end{equation}
The isomorphism sends the  occupation vector $|m_1,\ldots,m_n\rangle$ to the normalized symmetric tensor with
\(m_i\) copies of the single-particle mode state \(|i\rangle\).
Thus $|u;k\rangle$ corresponds to $|u\rangle^{\otimes k}$, where \(|u\rangle=\sum_{i=1}^n u_i|i\rangle\). With normalized unitary-invariant measure $du$,
\begin{equation}\label{eq:invariantaverage}
 \int |u;k\rangle\langle u;k|\,du=\frac{\Pi_{n,k}}{d_{n,k}}.
\end{equation}
Under the above isomorphism, the integral in~\eqref{eq:invariantaverage} gives a normalized continuous resolution of the identity on \(\operatorname{Sym}^{k}(\mathbb C^n)\). \cite{Harrow2013,LiebSolovej2016} Supplementary Section~\ref{supp:sec:sectors} proves~\eqref{eq:invariantaverage} directly in the Fock basis, without invoking representation theory.

Composing characteristic functions gives\cite{GarciaPatron2012}
\begin{equation}\label{eq:decomposition}
 \mathcal G_{\kappa,\nu}=\mathcal A_G\circ\mathcal L_\eta,
 \quad G\coloneqq\nu+1,\quad \eta\coloneqq\frac\kappa{\nu+1}.
\end{equation}
For a fixed input photon number $k$, loss produces $\ell$ photons with probability
\begin{equation}\label{eq:lossweight}
 b_{k,\ell}\coloneqq\binom{k}{\ell}\eta^\ell(1-\eta)^{k-\ell}.
\end{equation}
Its conditional channel $\mathcal R_{k\to\ell}$ traces out $k-\ell$ particle slots. Amplification then produces $j\ge\ell$ with probability
\begin{equation}\label{eq:ampweight}
 a_{\ell,j}\coloneqq\binom{j+n-1}{j-\ell}
 \frac{(G-1)^{j-\ell}}{G^{j+n}},
\end{equation}
and conditional particle-space channel
\begin{equation}\label{eq:clone}
 \mathcal C_{\ell\to j}(\rho)=\frac{d_{n,\ell}}{d_{n,j}}P_j
 (\rho\otimes I^{\otimes(j-\ell)})P_j.
\end{equation}
Here $\rho$ is supported on $\operatorname{Sym}^{\ell}(\mathbb C^n)$, and $P_j$ projects onto symmetric tensors in $(\mathbb C^n)^{\otimes j}$. This is the trace-preserving universal symmetric cloning channel; see Werner's construction and the review by Scarani and colleagues.\cite{Werner1998,Scarani2005}

Theorem~4.2 of Lieb and Solovej\cite{LiebSolovej2016} states that the output of \(\mathcal C_{\ell\to j}\) on any density operator supported on the symmetric subspace \(\operatorname{Sym}^{\ell}(\mathbb C^n)\) is majorized by its output on \(|u\rangle\langle u|^{\otimes\ell}\). In a mode basis beginning with $u$, the latter output has eigenvalue
\begin{equation}\label{eq:cloneeigen}
 c_{\ell,j}(q)=\frac{\binom q\ell}{\binom{j+n-1}{j-\ell}}
\end{equation}
on a vector with $q$ photons in that mode. It is nondecreasing in $q$ for every $\ell$. The extremal outputs therefore share an eigenbasis and eigenvalue ordering. Convexity of sums of the largest eigenvalues permits averaging the comparisons with weights $b_{k,\ell}a_{\ell,j}$; separate comparisons without this ordering would not suffice.

Define a representative signal output and the thermal reference by
\begin{equation}\label{eq:referencepair}
\begin{aligned}
 \omega_{n,k}&\coloneqq\mathcal G_{\kappa,\nu}^{\otimes n}
 (|k,0,\ldots,0\rangle\langle k,0,\ldots,0|),\\
\sigma_n&\coloneqq\tau_{\kappa N+\nu}^{\otimes n}.
\end{aligned}
\end{equation}
On the $j$-photon sector, $\sigma_n=s_j I_j$, where
\begin{equation}
 s_j\coloneqq(\kappa N+\nu+1)^{-n}
 \left(\frac{\kappa N+\nu}{\kappa N+\nu+1}\right)^j.
\end{equation}
For a positive semidefinite operator \(X\) on a \(d\)-dimensional Hilbert space with decreasing eigenvalues $x_i$, one has
\begin{equation}
 \operatorname{Tr}(X-cI)_+=\max_{0\le q\le d}
 \left(\sum_{i=1}^q x_i-qc\right),\qquad c\ge0.
\end{equation}
Majorization bounds every sum inside this maximum. Apply it with $c=ts_j$ and sum over photon sectors. Passive covariance rotates $|u;k\rangle$ to $|k,0,\ldots,0\rangle$, while leaving $\sigma_n$ invariant. Hence, for every fixed-$k$ state $\rho_k$ and $t\ge0$,
\begin{equation}\label{eq:testingcomparison}
 \operatorname{Tr}(\mathcal G_{\kappa,\nu}^{\otimes n}(\rho_k)-t\sigma_n)_+
 \le\operatorname{Tr}(\omega_{n,k}-t\sigma_n)_+.
\end{equation}
This explains both why majorization gives the testing bound and why the representative output $\omega_{n,k}$ can replace any direction $u$.

\subsection*{The likelihood shared by the two coding proofs}
The states in~\eqref{eq:referencepair} commute. Denoting their respective eigenvalues in a common eigenbasis by \(w_x\) and \(s_x\), define the classical log-likelihood for $w_x > 0$ by
\begin{equation}\label{eq:loglikelihooddefinition}
 L_{n,k}(x)\coloneqq\log_2(w_x/s_x),\qquad \Pr\{X=x\}=w_x.
\end{equation}
The first-mode photon count under $\omega_{n,k}$ has the independent-sum representation
\begin{equation}\label{eq:counts}
 J_k\coloneqq G_0+\sum_{i=1}^{k}Z_i,
\end{equation}
where $G_0$ is geometric on the nonnegative integers with mean $\nu$, and each $Z_i$ is zero with probability $1-\eta$ and otherwise positive geometric with mean $G$. Thus $\mathbb E Z_i=\kappa$ and $\operatorname{Var}(Z_i)=\kappa(2\nu+1-\kappa)$. Let $q_k$ be the probability distribution of $J_k$, and let $R_n$ be the total photon count in the other $n-1$ independent thermal modes of $\omega_{n, k}$. Taking the eigenvalue ratio gives
\begin{equation}\label{eq:likelihood}
\begin{aligned}
 L_{n,k}={}&nC(N)+\lambda(k-nN)+Y_{n,k}\\
 &+g(\nu)+\log_2q_k(J_k),
\end{aligned}
\end{equation}
where
\begin{equation}\label{eq:centered}
\begin{aligned}
 Y_{n,k}\coloneqq{}&\beta_{\kappa N+\nu}(J_k-\kappa k-\nu)\\
 &+(\beta_{\kappa N+\nu}-\beta_\nu)(R_n-(n-1)\nu).
\end{aligned}
\end{equation}
At $\nu=0$, omit the absent thermal terms. As $k/n\to N$, $\operatorname{Var}(Y_{n,k})/n\to\mathsf V_{\rm ph}(N)$. Moreover,
\begin{equation}
 \mathbb E[-\log_2q_k(J_k)]=H(q_k)\le g(\kappa k+\nu)=O(\log n)
\end{equation}
for $k=O(n)$. Markov's inequality makes this correction negligible relative to $\sqrt n$, which suffices for the leading correction. To retain the $O(\log n)$ precision in~\eqref{eq:main}, the stronger self-information tail bound~\eqref{supp:eq:selfinformationtail} is combined with Berry--Esseen estimates. Supplementary Lemma~\ref{supp:lem:CLT} then gives a uniform $O((\log n)/\sqrt n)$ probability error near $nN$ and a one-sided bound valid for every photon number. The latter lets the converse average over arbitrary feasible inputs.

\subsection*{Converse: retaining arbitrary input coherence}
Set $k_{\max}\coloneqq\lceil n^2+2nN\rceil$ and project each input onto total photon number at most $k_{\max}$, replacing its discarded weight by vacuum. The average discarded probability obeys
\begin{equation}
 \overline q\le\frac{nN}{k_{\max}+1}=O(n^{-1}).
\end{equation}
The average trace-distance change is at most $\sqrt{\overline q}+\overline q/2=O(n^{-1/2})$. Channel contraction of trace distance bounds the error change by the same quantity. Replacement preserves both moment bounds. If the original photon count has mean $\mu$, setting its discarded tail to zero changes its variance by $-b_2+2\mu a-a^2\le0$, where $a$ and $b_2$ are the discarded first and second moments and $b_2\ge2\mu a$ because $k_{\max}\ge2\mu$.

Define the number of retained input photon sectors by
\begin{equation}\label{eq:pinchingcount}
 \mathsf L_n\coloneqq k_{\max}+1=O(n^2).
\end{equation}
Input pinching and channel positivity imply $A_m\le\mathsf L_nB_m$, where $A_m$ is the actual truncated output and $B_m$ is its global-phase-dephased output. Splitting the original decoder with $Q_m\coloneqq\{B_m>t\sigma_n\}$ and bounding cross terms gives
\begin{equation}
 P_{\rm succ}\le\frac1M\sum_{m=1}^M\operatorname{Tr}[Q_mB_m]
 +2\sqrt{\frac{\mathsf L_nt}{M}}+\frac{\mathsf L_nt}{M}.
\end{equation}
Choosing $t=M/(\mathsf L_nn^4)$, applying~\eqref{eq:testingcomparison}, and slightly lowering the testing threshold gives
\begin{equation}\label{eq:conv}
 \varepsilon_n\ge\sum_{k=0}^{k_{\max}}p_k
 \Pr\{L_{n,k}\le\log_2M-O(\log n)\}-o(1).
\end{equation}
The modified photon distribution $p_k$ satisfies the original moment constraints \eqref{eq:constraints}. A threshold-sensitive Gaussian estimate has error $O((\log n)/\sqrt n)$ uniformly from below for every $k$: low sectors have error near one, while in high sectors the comparison Gaussian probability is already negligible. Averaging therefore yields the scalar error with the same quantitative remainder. Its positive local lower slope converts this estimate, together with~\eqref{eq:ach}, into the $O(\log n)$ code-size remainder. Supplementary Lemma~\ref{supp:lem:scalar} identifies its minimizing distribution. Sections~\ref{supp:sec:conv} and~\ref{supp:sec:ach} give the coding proofs.

\subsection*{Achievability: the decoder, its test, and the choice of message size}
Fix each message's photon number $k_m$ before choosing independent Haar directions. Let $W_m$ be its received state and $Z\coloneqq\sum_{m=1}^M W_m$. The pretty-good measurement (PGM) uses $Z^{-1/2}W_mZ^{-1/2}$ on the support of $Z$, with any completion on its kernel. Define it in each finite-dimensional output photon sector and take the bounded direct sum; no bounded global inverse is assumed.

For positive trace-class operators $A,B$, define
\begin{equation}\label{eq:binary}
 e(A,B)\coloneqq\inf_{0\le T\le I}
 \{\operatorname{Tr}[(I-T)A]+\operatorname{Tr}[TB]\}.
\end{equation}
Cheng's trace inequality bounds message $m$'s directional PGM error by $e(W_m,\sum_{\ell\ne m}W_\ell)$.\cite{Cheng2023} To evaluate that bound, choose the binary analysis test
\begin{equation}\label{eq:analysistest}
 T_m\coloneqq\{W_m>2^\gamma\sigma_n\}.
\end{equation}
This accepts $W_m$ above a likelihood threshold; it does not define the PGM. Its missed-detection probability is $\Pr\{L_{n,k_m}\le\gamma\}$, and $\operatorname{Tr}[T_m\sigma_n]\le2^{-\gamma}$.

The Haar-averaged competitor obeys
\begin{equation}\label{eq:domination}
 \overline\omega_{n,k}\le\pi_n(k)^{-1}\sigma_n,
 \qquad\pi_n(k)\coloneqq d_{n,k}\frac{N^k}{(N+1)^{n+k}}.
\end{equation}
Indeed, $\tau_N^{\otimes n}=\sum_{k=0}^{\infty}\pi_n(k)\Pi_{n,k}/d_{n,k}$ is a positive mixture. Applying the channel proves~\eqref{eq:domination}. This comparison controls the false-acceptance contribution of \emph{every competing codeword}: condition on $W_m$, average its independent competitors, and use~\eqref{eq:analysistest}. With $c_n\coloneqq\max_{1\le m\le M}\pi_n(k_m)^{-1}$, there exists a code satisfying
\begin{equation}\label{eq:achfinite}
 \varepsilon_n\le\frac1M\sum_{m=1}^M\Pr\{L_{n,k_m}\le\gamma\}
 +(M-1)c_n2^{-\gamma}.
\end{equation}
For a finite set of bounded offsets, $k_m=nN+s_m\sqrt n+O(1)$, Stirling's formula gives $c_n=O(\sqrt n)$. Take $\gamma\coloneqq\log_2[(M-1)c_n]+\log_2n$, making the final term $1/n$ and yielding
\begin{equation}\label{eq:ach}
 \varepsilon_n\le\frac1M\sum_{m=1}^M
 \Pr\{L_{n,k_m}\le\log_2M+O(\log n)\}+o(1).
\end{equation}
For prescribed error $\varepsilon$, use an optimizer at $r_\varepsilon(N,V)$ and choose
\begin{equation}\label{eq:Mchoice}
 M_n\coloneqq\left\lfloor2^{nC(N)+r_\varepsilon(N,V)\sqrt n-A\log_2n}\right\rfloor.
\end{equation}
For $V>0$, first round the number of messages using the higher photon total. With that fraction fixed, round down the separation of the two totals to meet the variance budget, then round down the lower total to meet the mean budget. Both totals are within $O(1)$ photons of their targets. The likelihood error is $O((\log n)/\sqrt n)$, and the conditional Gaussian error has a positive local slope in $r$. A sufficiently large fixed $A$ therefore makes the average error at most $\varepsilon$ for all sufficiently large $n$. Every realized code has the prescribed moments; no expurgation is needed. Supplementary Sections~\ref{supp:sec:quantitativerounding}--\ref{supp:sec:logach} give the quantitative argument.

\subsection*{Coherent-state encodings}
Let $M^*_{\rm coh}$ be the largest feasible message size when the encoder is restricted to ordinary multimode coherent states. Equation~\eqref{eq:coherentvariance} implies $\mathbb E [E]\le n\min\{N,V\}$. The unrestricted converse at this mean and a fixed-amplitude-energy coherent construction give first-order rate $C(\min\{N,V\})$. For $V\ge N$, define
\begin{equation}\label{eq:cohD}
 \mathsf V_{\rm coh}(N)\coloneqq\mathsf V_{\rm ph}(N)+\lambda^2N.
\end{equation}
The expansion is $\log_2M^*_{\rm coh}=nC(N)+\sqrt n\,r_{\varepsilon,\rm coh}(N,V)+o(\sqrt n)$, where $r_{\varepsilon,\rm coh}(N,V)$ is the unique real number $r$ satisfying
\begin{equation}\label{eq:coherentroot}
 \min_{\substack{\mathbb E T=0\\\operatorname{Var}(T)= V-N}}
 \mathbb E\!\left[\Phi\!\left(\frac{r-\lambda T}
 {\sqrt{\mathsf V_{\rm coh}(N)}}\right)\right]=\varepsilon.
\end{equation}
Supplementary Section~\ref{supp:sec:coherent} proves this restricted theorem. Its converse uses the conditional photon-number distribution $K\mid E\sim\operatorname{Poisson}(E)$: near capacity, $(K-nN)/\sqrt n$ converges along subsequences to $T+\sqrt N Z$, with independent standard normal $Z$. The achievability analysis randomizes coherent directions at prescribed energies and deliberately dephases global phase at the receiver before a PGM.

By Supplementary Lemma~\ref{supp:lem:scalar}, the only distribution minimizing the unrestricted error at positive variance has two photon-number offsets. Coherent-state shot noise spreads each energy setting over a continuum of offsets in the limit: $T+\sqrt N Z$ has a density since $N>0$. Its limiting error therefore strictly exceeds the unrestricted optimum at the same rate offset, giving $r_{\varepsilon,\rm coh}(N,V)<r_\varepsilon(N,V)$ for every finite $V\ge N$ under Theorem~\ref{thm:main}.

\subsection*{Numerical and finite-block checks}
We compute the mean--variance Gaussian function 
\begin{equation}\label{eq:Kmain}
 \mathcal K(a,v)\coloneqq\inf_{\substack{\mathbb E Z\ge a\\\operatorname{Var}(Z)\le v}}
 \mathbb E\left[\Phi(Z)\right].
\end{equation}
Equation~\eqref{eq:scalar} is equivalent to
\begin{equation}\label{eq:methodsnumericalroot}
 \mathcal K\!\left(\frac{r}{\sqrt{\mathsf V_{\rm ph}(N)}},
 \frac{\lambda^2V}{\mathsf V_{\rm ph}(N)}\right)=\varepsilon.
\end{equation} The two-point formula~\eqref{supp:eq:twolevelvalue} reduces the minimization to one real parameter.

For pure loss, let $J\sim\operatorname{Bin}(k,\eta)$ and let $\varepsilon_k^*(n,M)$ optimize over codes with exactly $k$ photons in every input. A dimension converse and the PGM give
\begin{equation}\label{eq:finitebounds}
\begin{aligned}
 \mathbb E\left(1-\frac{d_{n,J}}M\right)_+
 &\le\varepsilon_k^*(n,M)\\
 &\le\mathbb E\!\left[\frac{M-1}{d_{n,J}+M-1}\right].
\end{aligned}
\end{equation}
Each conditional density operator is at most the identity of its $d_{n,J}$-dimensional sector, so summing decoder effects bounds conditional success by $\min\{1,d_{n,J}/M\}$. The upper bound follows from the PGM estimate in~\eqref{supp:eq:purelosscommon}. Figure~\ref{fig:finite} inverts the finite sums at $k=\lfloor nN\rfloor$. Binomial stochastic monotonicity extends the converse to any smaller common $k$, as allowed when $V=0$. The plotted achievable rate subtracts one bit per block for conservative integer-message rounding.

\subsection*{Locating the constraint in an experiment}
Photon moments must be specified at the physical plane chosen as channel input. For uniform preparation transmissivity $\zeta$, binomial thinning relates photon counts before and after preparation loss:
\begin{equation}\label{eq:preparationloss}
\begin{aligned}
 \mathbb E K_{\rm launch}&=\zeta\mathbb E K_{\rm src},\\
 \operatorname{Var}(K_{\rm launch})
 &=\zeta^2\operatorname{Var}(K_{\rm src})
 +\zeta(1-\zeta)\mathbb E K_{\rm src}.
\end{aligned}
\end{equation}
Conditional on the source photon count, the launched count is binomial even for a nonclassical source. The second line follows by total variance. A definite source number chosen to launch mean $nN$ therefore acquires launched variance $nN(1-\zeta)$, up to rounding. Alternatively include source loss in the channel, but then apply the constraints at the earlier input plane.

The same relation applies to an ideal number-resolving detector of known efficiency. Calibration must also account for detector noise. Estimating these moments does not require a nondestructive measurement on every block. Heralding probability and source repetition rate enter the throughput in bits per second.

\paragraph{Data availability.} The source archive includes the numerical data for every plotted rate comparison, the scalar-optimization bounds, and the exact-arithmetic certificates for Figure~\ref{fig:coherentfinite}. No experimental data were generated.

\paragraph{Code availability.} All code needed to reproduce the rate comparisons is included in the source archive, with instructions in its README.

\label{page:methodsend}
\endgroup
\clearpage
\newgeometry{left=.75in,right=.75in,top=.7in,bottom=.7in}
\onecolumn
\setcounter{page}{1}\renewcommand{\thepage}{S\arabic{page}}
\providecommand{\theHpage}{}\renewcommand{\theHpage}{supp.\arabic{page}}
\setcounter{section}{0}\renewcommand{\thesection}{S\arabic{section}}
\renewcommand{\theHsection}{supp.\arabic{section}}
\setcounter{equation}{0}\renewcommand{\theequation}{S\arabic{equation}}
\renewcommand{\theHequation}{supp.\arabic{equation}}
\setcounter{figure}{0}\renewcommand{\thefigure}{S\arabic{figure}}
\renewcommand{\theHfigure}{supp.\arabic{figure}}
\setcounter{table}{0}\renewcommand{\thetable}{S\arabic{table}}
\numberwithin{theorem}{section}
\renewcommand{\thetheorem}{\thesection.\arabic{theorem}}
\renewcommand{\theHtheorem}{supp.\arabic{section}.\arabic{theorem}}
\titleformat{\section}{\normalfont\bfseries\large}{\thesection}{.7em}{}
\titleformat{\subsection}{\normalfont\bfseries\normalsize}{\thesubsection}{.7em}{}
\titleformat{\subsubsection}{\normalfont\bfseries\normalsize}{\thesubsubsection}{.7em}{}
\titlespacing*{\section}{0pt}{14pt plus 3pt minus 2pt}{7pt}
\titlespacing*{\subsection}{0pt}{11pt plus 2pt minus 1pt}{5pt}
\setcitestyle{numbers,square,comma,sort&compress}
\setlength{\abovedisplayskip}{7pt plus 2pt minus 1pt}
\setlength{\belowdisplayskip}{7pt plus 2pt minus 1pt}
\setlength{\abovedisplayshortskip}{3pt plus 1pt}
\setlength{\belowdisplayshortskip}{4pt plus 1pt}
\setlength{\parindent}{1em}\setlength{\parskip}{0pt}
\hypersetup{linkcolor=blue,citecolor=blue,urlcolor=blue}
\begin{center}
{\LARGE\bfseries Supplementary Information\par}
\vspace{6pt}
{\large Photon-number fluctuations and exact capacity corrections for quantum optical communication\par}
\vspace{5pt}
Adeel Mahmood, Aaron B.~Wagner, and Mark M.~Wilde
\end{center}
\label{page:suppstart}
\suppressfloats[t]
\noindent This supplement proves the coding results and gives finite-block formulas. Sections~\ref{supp:sec:model}--\ref{supp:sec:main} introduce the model and restate the main theorem. Section~\ref{supp:sec:sectors} develops the photon-sector and likelihood calculations shared between the achievability and converse proofs. The complete converse and achievability proofs follow in Sections~\ref{supp:sec:conv} and~\ref{supp:sec:ach}, respectively. Section~\ref{supp:subsec:multimodefock} then extends the achieving family to several occupied Fock-state inputs, and Section~\ref{supp:subsec:experimentalpreparation} relates their preparation to multiphoton experiments. Sections~\ref{supp:sec:special}--\ref{supp:app:finite} treat boundary channels, coherent-state restrictions, and finite-block formulas. The external inputs are identified where used, including Lieb--Solovej majorization~\cite{LiebSolovej2016}, Cheng's finite-dimensional trace inequality~\cite{Cheng2023}, and classical probability limit theorems.

\paragraph{Reading the proof in order.}\label{supp:par:readingguide}
Table~\ref{supp:tab:roadmap} gives the dependencies. Shared calculations do not presume optimal inputs; converse and achievability establish separate bounds, combined in~\eqref{supp:eq:optimalerrorbound} and~\eqref{supp:eq:logremainderbound}. For a concrete example, Section~\ref{supp:subsec:finitepureloss} illustrates the coding bounds in the simpler setting of pure loss with fixed input photon number, using photon counts and sector dimensions.

\begin{table}[t]
\centering\small
\begin{tabular}{@{}>{\raggedright\arraybackslash}p{.22\textwidth}>{\raggedright\arraybackslash}p{.71\textwidth}@{}}\toprule
Part of the proof & What it establishes and where it is used\\\midrule
Shared tools (Section~\ref{supp:sec:sectors}) & Photon sectors, channel decomposition, and the likelihood $L_{n,k}$; its quantitative Gaussian bound is used for both the achievability and converse proofs.\\
Converse (Section~\ref{supp:sec:conv}) & Compare arbitrary sector outputs by majorization, control coherence, and reduce every code to the same scalar error $\mathcal E$.\\
Achievability (Section~\ref{supp:sec:ach}) & Prescribe at most two photon-number offsets, randomize mode directions, and analyze their pretty-good measurement (PGM). Moment rounding preserves both physical constraints.\\
Several input modes (Section~\ref{supp:subsec:multimodefock}) & Preserve the averaged output and couple photon counts to transfer achievability to any photon allocation among finitely many source modes.\\
Coherent encodings (Section~\ref{supp:sec:coherent}) & Use both operational bounds to identify the additional Poisson fluctuation and the restricted rate.\\\bottomrule
\end{tabular}
\caption{Proof roadmap. The shared likelihood is a probabilistic calculation, not an assumption that the achieving states are optimal. Its operational uses are established separately in the achievability and converse parts.}\label{supp:tab:roadmap}
\end{table}

\setcounter{tocdepth}{1}
\tableofcontents
\medskip
\section{Coding model and channel parameters}\label{supp:sec:model}
We specify the allowed inputs, decoding criterion, and photon-number constraints for Theorem~\ref{supp:thm:main}. The channel description and its symmetries then supply the tools for separating quantum photon fluctuations from variation across messages.

We use base-two logarithms throughout; however, $\ln$ denotes the natural logarithm. The symbols $I$, $\norm{\cdot}$, and $\norm{\cdot}_1$ denote the identity, the vector or operator norm according to its argument, and the trace norm, respectively. For Hermitian $X$, its positive part is defined as $X_+\coloneqq(X+|X|)/2$. An effect satisfies $0\le T\le I$, and a projector is a self-adjoint idempotent. A positive operator-valued measure (POVM) is a collection of positive semidefinite operators summing to $I$. The normalized trace distance is defined as $\Delta(\rho,\sigma)\coloneqq\tfrac12\norm{\rho-\sigma}_1$.

For a density operator $\rho$, the von Neumann entropy is defined as
\begin{equation}\label{supp:eq:vonNeumannentropy}
 H(\rho)\coloneqq-\Tr[\rho\log_2\rho],
\end{equation}
with $0\log_2 0\coloneqq0$ and the value $+\infty$ allowed. For a discrete probability mass function $p$, we use the corresponding Shannon entropy $H(p)\coloneqq-\sum_{x:p(x)>0}p(x)\log_2p(x)$. The argument distinguishes these two uses of $H$; they agree for a state diagonal with eigenvalues $p(x)$.

For states $\rho$ and $\sigma$ with the support of $\rho$ contained in that of $\sigma$, the quantum relative entropy is defined as
\begin{equation}\label{supp:eq:relativeentropy}
 D(\rho\Vert\sigma)\coloneqq\Tr[\rho(\log_2\rho-\log_2\sigma)]
\end{equation}
whenever the expectation is finite, following Umegaki \cite{Umegaki1962}. The quantum relative-entropy variance, introduced in the second-order analyses of Tomamichel and Hayashi \cite[Definition~1]{TomamichelHayashi2013} and Li \cite[Eq.~(1)]{Li2014}, is defined as
\begin{equation}\label{supp:eq:relativevariance}
 V_{\rm rel}(\rho\Vert\sigma)\coloneqq
 \Tr\!\left[\rho\bigl(\log_2\rho-\log_2\sigma-D(\rho\Vert\sigma)I\bigr)^2\right]
\end{equation}
when finite. The quadratic form is evaluated on the support of $\rho$; equivalently it is the squared Hilbert--Schmidt norm of $\bigl(\log_2\rho-\log_2\sigma-D(\rho\Vert\sigma)I\bigr)\rho^{1/2}$, with $\log_2\rho$ assigned zero on its kernel. This convention also covers the pure states used below. For the commuting pairs used in the coding proof these are exactly the mean and variance of a classical log-likelihood ratio. The allowance $V$ below instead bounds a physical photon-number variance; it is different from $V_{\rm rel}$.

A single optical mode has Hilbert space $\ell^2(\mathbb N_0)$, where $\mathbb N_0\coloneqq\{0,1,2,\ldots\}$. Its orthonormal photon-number, or Fock, basis is $(\ket j)_{j=0}^{\infty}$: the vector $\ket j$ describes exactly $j$ photons, and $\ket0$ is the vacuum. The annihilation and creation operators are defined on these basis vectors by
\begin{equation}\label{supp:eq:ladderoperators}
 a\ket0\coloneqq0,\qquad
 a\ket j\coloneqq\sqrt j\,\ket{j-1}\ (j\ge1),\qquad
 a^\dagger\ket j\coloneqq\sqrt{j+1}\,\ket{j+1}\ (j\ge0).
\end{equation}
Their linear extensions on finite superpositions give $[a,a^\dagger]=I$ and $a^\dagger a\ket j=j\ket j$. Thus $a^\dagger a$ is the photon-number observable. These operators are unbounded; the displayed algebra holds on the common dense domain of finite-photon vectors, and moment formulas below are used for states with the specified finite moments. For $n$ modes, $a_i$ acts as $a$ on mode $i$ and as the identity on the other modes. The total photon-number observable is defined as
\begin{equation}\label{supp:eq:numberobservable}
 \widehat N_n\coloneqq\sum_{i=1}^n a_i^\dagger a_i.
\end{equation}

An $(n,M)$ code for communication over a quantum channel $\mathcal{G}$ consists of states $\rho_{A^n}^m$, $m\in\{1,\ldots,M\}$, and a decoding measurement $\left(\Lambda_m\right)_{m=1}^M$. There is no preshared entanglement or feedback. The input states may be mixed and entangled across the $n$ uses. The average input state and average error probability are defined as 
\begin{equation}\label{supp:eq:codeerror}
\begin{aligned}
 \overline\rho_{A^n}&\coloneqq\frac1M\sum_{m=1}^M\rho_{A^n}^m,\\
 \varepsilon_n&\coloneqq1-\frac1M\sum_{m=1}^M
 \Tr\!\left[\Lambda_m\cG^{\otimes n}(\rho_{A^n}^m)\right].
\end{aligned}
\end{equation}
For $N,V\geq 0$, the physical mean--variance constraint is
\begin{equation}\label{supp:eq:constraints}
 \Tr[\widehat N_n\overline\rho]\le nN,\qquad
 \Tr[\widehat N_n^2\overline\rho]
 -\bigl(\Tr[\widehat N_n\overline\rho]\bigr)^2\le nV.
\end{equation}
The constraints concern the distribution of a measurement of the entire block observable $\widehat N_n$ on $\overline\rho$. They include both within-message photon-number fluctuations and variation of the mean photon number between messages. Stochastic encoding is included because it can be absorbed into $\rho^m$. Let $M^*(n,\varepsilon,N,V)$ denote the largest feasible message size with average error at most $\varepsilon$, and let $\varepsilon^*(n,M,N,V)$ denote the infimum of the average error at a fixed $M$.

\begin{remark}
\label{KvsK}
   Let \(K\) denote the total photon-number measurement outcome on the input state selected according to the uniformly distributed message, and let \(\mathsf K\) denote the total photon-number measurement outcome on the average input state \(\bar\rho\). By linearity of the trace,
\begin{equation}
    \begin{aligned}
\Pr\{K=k\}
&=\frac{1}{M}\sum_{m=1}^{M}
\operatorname{Tr}[\Pi_{n,k}\rho^m]\\
&=\operatorname{Tr}[\Pi_{n,k}\bar\rho]\\
&=\Pr\{\mathsf K=k\},
\end{aligned}
\end{equation}
where \(\Pi_{n,k}\) projects onto the eigenspace of \(\widehat N_n\) with eigenvalue \(k\). Thus \(K\overset{\mathrm d}{=}\mathsf K\), and \eqref{supp:eq:constraints} is equivalent to $\mathbb{E}[K]\leq nN$ and $\operatorname{Var}(K)\leq nV$. We may use $K$ and $\mathsf K$ interchangeably whenever only their marginal distributions matter. The definition of \(K\) additionally specifies its joint distribution with the message and can accommodate private encoder randomness when modeled explicitly. 
\end{remark}

\subsection{Displacements, coherent states, and the bosonic Gaussian channel}\label{supp:subsec:displacements}
We describe a single-mode phase-insensitive bosonic Gaussian channel $\cG_{\kappa,\nu}$ through its action on displacement operators, which determines its action on every input state, including non-Gaussian codewords. This gives the photon-number transformation~\eqref{supp:eq:photonmean} and the coherent-output formula~\eqref{supp:eq:displacementcov}; both will be used beyond the present subsection. Using the Fock basis and ladder operators~\eqref{supp:eq:ladderoperators}, the displacement operator and characteristic function are defined as
\begin{equation}\label{supp:eq:Weyldef}
 D(z)\coloneqq e^{za^\dagger-\overline z a},\qquad
 \chi_\rho(z)\coloneqq\Tr[\rho D(z)],\qquad z\in\mathbb C.
\end{equation}
Characteristic functions determine trace-class states uniquely, by the Weyl--Parseval identity and inversion theory \cite{Holevo1970Characteristic,Serafini2017}. In our normalization, a trace-class operator $A$ satisfies
\begin{equation}\label{supp:eq:WeylParseval}
 \Tr[A^\dagger A]=\frac1\pi\int_{\mathbb C}|\Tr[A D(z)]|^2\,d^2z.
\end{equation}
Trace-class operators are Hilbert--Schmidt, so the right side is finite. If two states have the same characteristic function, apply~\eqref{supp:eq:WeylParseval} to their difference: its Hilbert--Schmidt norm is zero, so the states agree. This argument does not assume an absolutely convergent trace-norm inversion integral. The convention in~\eqref{supp:eq:Weyldef} fixes all factors of two used below.

The centered, phase-covariant bosonic Gaussian channel $\cG_{\kappa,\nu}$ considered here has parameters
\begin{equation}\label{supp:eq:physical}
 \kappa\ge0,\qquad \nu\ge\max\{0,\kappa-1\}.
\end{equation}
Its adjoint and its action on characteristic functions are
\begin{equation}\label{supp:eq:GaussianWeyl}
\begin{aligned}
 \cG_{\kappa,\nu}^{\dagger}(D(z))
 &=D(\sqrt\kappa\,z)
   \exp\!\left[-\left(\nu+\frac{1-\kappa}{2}\right)|z|^2\right],\\
 \chi_{\cG_{\kappa,\nu}(\rho)}(z)
 &=\chi_\rho(\sqrt\kappa\,z)
   \exp\!\left[-\left(\nu+\frac{1-\kappa}{2}\right)|z|^2\right].
\end{aligned}
\end{equation}
The second line follows from the definition of the adjoint,
$\Tr[\cG_{\kappa,\nu}(\rho)D(z)]=\Tr[\rho\cG_{\kappa,\nu}^\dagger(D(z))]$.
The dimensionless parameter $\kappa$ is the channel's intensity transmission or gain factor: it multiplies the input-dependent part of the output mean photon number, as shown in~\eqref{supp:eq:photonmean}. Thus $0<\kappa<1$ describes attenuation of that contribution, while $\kappa>1$ describes amplification. The corresponding coherent amplitude is multiplied by $\sqrt\kappa$ in~\eqref{supp:eq:displacementcov}. The parameter $\nu$ is the mean output photon number generated by a vacuum input.

The channel $\cG_{\kappa,\nu}$ transforms the mean photon number at the input as $\Tr[a^\dagger a\,\cG_{\kappa,\nu}(\rho)]
 =\kappa\Tr[a^\dagger a\rho]+\nu$. An explicit derivation of this mean-photon-number rule is as follows. Using the normally ordered form  
\begin{equation}\label{supp:eq:normalorder}
 D(z)=e^{-|z|^2/2}e^{za^\dagger}e^{-\overline z a},\qquad
 -\left.\frac{\partial^2}{\partial z\,\partial\overline z}\chi_\rho(z)\right|_{z=0}
 =\Tr[a^\dagger a\rho]+\frac12.
\end{equation}
The derivatives treat $z$ and $\overline z$ as independent variables. The coefficient of $z\overline z$ in the normally ordered product is $-a^\dagger a-I/2$, which proves the second identity for states of finite mean energy. Applying it to \eqref{supp:eq:GaussianWeyl} gives
\begin{equation}\label{supp:eq:photonmean}
\begin{aligned}
 \Tr[a^\dagger a\,\cG_{\kappa,\nu}(\rho)]+\frac12
 &=\kappa\left(\Tr[a^\dagger a\rho]+\frac12\right)
   +\nu+\frac{1-\kappa}{2},\\
 \Tr[a^\dagger a\,\cG_{\kappa,\nu}(\rho)]
 &=\kappa\Tr[a^\dagger a\rho]+\nu.
\end{aligned}
\end{equation}
The vacuum contribution and the scaling of the half quantum cancel in precisely the required way.

Common phase-covariant channel families have the following parameters:
\begin{center}
\begin{tabular}{lll}\toprule
Channel & $\kappa$ & $\nu$\\\midrule
Thermal attenuator & $\eta_0\in[0,1]$ & $(1-\eta_0)N_B$\\
Thermal amplifier & $G_0\ge1$ & $(G_0-1)(N_B+1)$\\
Additive Gaussian noise & $1$ & noise photon number $\xi$\\\bottomrule
\end{tabular}
\end{center}
Here $N_B\ge0$ is the environmental mean photon number.

A coherent state and a thermal state are defined, respectively, by
\begin{equation}\label{supp:eq:coherentthermal}
\begin{aligned}
 \ket\alpha&\coloneqq D(\alpha)\ket0
 =e^{-|\alpha|^2/2}\sum_{j=0}^{\infty}\frac{\alpha^j}{\sqrt{j!}}\ket j,
 \qquad a\ket\alpha=\alpha\ket\alpha,\\
 \tau_x&\coloneqq\frac1{x+1}\sum_{j=0}^{\infty}
 \left(\frac{x}{x+1}\right)^j\kb j,\qquad x\ge0.
\end{aligned}
\end{equation}
At $x=0$ the thermal state is the vacuum. 
The Fock expansion of the coherent state follows by applying \eqref{supp:eq:normalorder} to the vacuum and using $(a^\dagger)^j\ket0=\sqrt{j!}\ket j$.
The characteristic functions of these states are
\begin{equation}\label{supp:eq:statecharacteristics}
 \chi_{\kb\alpha}(z)=e^{-|z|^2/2+z\overline\alpha-\overline z\alpha},\qquad
 \chi_{\tau_x}(z)=e^{-(x+1/2)|z|^2}.
\end{equation}
For example, the thermal identity follows by integrating the coherent-state characteristic function against the circular complex Gaussian density $e^{-|\alpha|^2/x}/(\pi x)$; expansion in the Fock basis gives exactly the thermal probabilities in \eqref{supp:eq:coherentthermal}. The $x=0$ case follows by continuity.

The Weyl relation implies
$D(\alpha)^\dagger D(z)D(\alpha)=e^{z\overline\alpha-\overline z\alpha}D(z)$.
Substitution into \eqref{supp:eq:GaussianWeyl}, followed by uniqueness of characteristic functions, proves displacement covariance and the coherent-output identity:
\begin{equation}\label{supp:eq:displacementcov}
\begin{aligned}
 \cG_{\kappa,\nu}(D(\alpha)\rho D(\alpha)^\dagger)
 &=D(\sqrt\kappa\,\alpha)\cG_{\kappa,\nu}(\rho)D(\sqrt\kappa\,\alpha)^\dagger,\\
 \cG_{\kappa,\nu}(\kb\alpha)
 &=D(\sqrt\kappa\,\alpha)\tau_\nu D(\sqrt\kappa\,\alpha)^\dagger.
\end{aligned}
\end{equation}
In particular, the channel transforms a coherent amplitude by $\alpha\mapsto\sqrt\kappa\alpha$ and adds thermal noise. A fixed output displacement or phase rotation can be undone by the receiver, so the centered convention does not restrict the coding result.

\subsection{Loss--amplifier decomposition and phase conjugation}\label{supp:subsec:decomposition}
The decomposition in \eqref{supp:eq:decomposition} below reduces the phase-covariant channel to two operations with simple photon-sector actions. It will be used in Theorem~\ref{supp:thm:channeldecomposition} and in both coding proofs. The phase-conjugating case is then related to the phase-covariant case by a correspondence between codebooks.

The following decomposition was explicitly exhibited in \cite[Fig.~1 and the paragraph following Eq.~(5)]{GarciaPatron2012}; see also~\cite{GiovannettiHolevoMari2015}. Here $\cL_\eta$ denotes quantum-limited loss of transmissivity $\eta$, and $\cA_G$ denotes a quantum-limited amplifier of gain~$G$:
\begin{equation}\label{supp:eq:decomposition}
 \cG_{\kappa,\nu}=\cA_G\circ\cL_\eta,
 \qquad G\coloneqq\nu+1,\qquad \eta\coloneqq\frac\kappa{\nu+1}.
\end{equation}
The physical condition \eqref{supp:eq:physical} ensures $G\ge1$ and $0\le\eta\le1$. This is an equality of channels on arbitrary input states. Indeed, their characteristic-function actions are
\begin{equation}\label{supp:eq:elementarychar}
\begin{aligned}
 \chi_{\cL_\eta(\rho)}(z)&=\chi_\rho(\sqrt\eta z)e^{-(1-\eta)|z|^2/2},\\
 \chi_{\cA_G(\rho)}(z)&=\chi_\rho(\sqrt G z)e^{-(G-1)|z|^2/2}.
\end{aligned}
\end{equation}
Consequently,
\begin{equation}\label{supp:eq:compositioncalculation}
\begin{aligned}
 \chi_{(\cA_G\circ\cL_\eta)(\rho)}(z)
 &=\chi_\rho(\sqrt{\eta G}\,z)
   e^{-\{G(1-\eta)+G-1\}|z|^2/2}\\
 &=\chi_\rho(\sqrt\kappa\,z)
   e^{-[2(\nu+1)-\kappa-1]|z|^2/2}\\
 &=\chi_\rho(\sqrt\kappa\,z)
   e^{-[\nu+(1-\kappa)/2]|z|^2}.
\end{aligned}
\end{equation}
This agrees with \eqref{supp:eq:GaussianWeyl} for every input, proving \eqref{supp:eq:decomposition}. The ordering matters: loss occurs first and amplification second.

 A \emph{phase-conjugating channel} $\widetilde{\cG}_{\kappa,\nu}$ reverses the phase of a coherent amplitude: its coherent-input output is a displaced thermal state centered at $\sqrt\kappa\,\overline\alpha$, rather than $\sqrt\kappa\alpha$. In the present convention it is specified by
\begin{equation}\label{supp:eq:conjugatingchar}
 \chi_{\widetilde{\cG}_{\kappa,\nu}(\rho)}(z)
 =\chi_\rho(-\sqrt\kappa\,\overline z)
 e^{-[\nu+(1-\kappa)/2]|z|^2},\qquad \nu\ge\kappa \geq 0.
\end{equation}
The noise requirement in \eqref{supp:eq:conjugatingchar} is stronger than in  \eqref{supp:eq:physical}: noiseless complex conjugation is not a quantum channel. The classification and characteristic-function description are standard \cite{Serafini2017}. Section~\ref{supp:subsec:conjugating} proves an exact correspondence between its codes and those for a covariant channel; the proof below can therefore first treat the covariant channel~\eqref{supp:eq:GaussianWeyl}.

\subsection{Why passive interferometers commute with identical channel uses}\label{supp:subsec:passivecovariance}

We establish the covariance identity~\eqref{supp:eq:passivecov}, which, together with the invariance of the thermal reference state in~\eqref{supp:eq:omegadef} under passive interferometers, allows us to concentrate the signal in a single mode. This symmetry removes the signal direction from the likelihood and binary hypothesis-testing analyses. A passive interferometer mixes modes without mixing annihilation and creation operators, and hence conserves total photon number. For $U\in U(n)$, let $\widehat U$ be its Fock-space unitary, fixed by
\begin{equation}\label{supp:eq:passiveunitary}
 \widehat U a_j^\dagger\widehat U^\dagger=\sum_{i=1}^n U_{ij}a_i^\dagger,
 \quad \widehat U\ket0^{\otimes n}=\ket0^{\otimes n},
 \quad \mathcal U_U(\rho)\coloneqq\widehat U\rho\widehat U^\dagger.
\end{equation}
For $\boldsymbol z\in\mathbb C^n$, define
$D(\boldsymbol z)\coloneqq\exp(\sum_{i=1}^n(z_i a_i^\dagger-\overline z_i a_i))$.
Equation~\eqref{supp:eq:passiveunitary} implies that
$\widehat U D(\boldsymbol z)\widehat U^\dagger=D(U\boldsymbol z)$ and therefore
$\chi_{\mathcal U_U(\rho)}(\boldsymbol z)=\chi_\rho(U^\dagger\boldsymbol z)$.
The product channel satisfies
\begin{equation}\label{supp:eq:multimodechar}
 \chi_{\cG_{\kappa,\nu}^{\otimes n}(\rho)}(\boldsymbol z)
 =\chi_\rho(\sqrt\kappa\,\boldsymbol z)
   e^{-[\nu+(1-\kappa)/2]\sum_{i=1}^n|z_i|^2}.
\end{equation}
Since $\sum_{i=1}^n|(U^\dagger\boldsymbol z)_i|^2=\sum_{i=1}^n|z_i|^2$ and multiplication by $\sqrt\kappa$ commutes with $U^\dagger$, applying the two operations in either order gives the same characteristic function. Thus
\begin{equation}\label{supp:eq:passivecov}
 \cG_{\kappa,\nu}^{\otimes n}\circ\mathcal U_U
 =\mathcal U_U\circ\cG_{\kappa,\nu}^{\otimes n}.
\end{equation}
This standard isotropic Gaussian covariance is implicit in the multimode characteristic-function formalism of \cite{Serafini2017,GiovannettiHolevoMari2015}. It would generally fail for a mode mixing that combines channels with unequal gains or noise parameters. 

\subsection{Capacity and its slope} 
The rate expansion needs the capacity $C(N)$ and its response $\lambda$ to a small change in mean photon number. The entropy function $g(x)$, thermal inverse-temperature coefficient $\beta_x$, and capacity function $C(N)$ are defined as
\begin{equation}\label{supp:eq:capacitydefs}
\begin{aligned}
 g(x)&\coloneqq(x+1)\log_2(x+1)-x\log_2x,\qquad g(0)\coloneqq0,\\
 \beta_x&\coloneqq\log_2(1+1/x)\quad(x>0),\\
 C(N)&\coloneqq g(\kappa N+\nu)-g(\nu).
\end{aligned}
\end{equation}
The name \emph{thermal inverse-temperature coefficient} for $\beta_x$ follows from the thermal-state eigenvalues in~\eqref{supp:eq:coherentthermal}. For $x>0$,
\begin{equation}\label{supp:eq:thermalbeta}
 \tau_x=(1-2^{-\beta_x})\,2^{-\beta_x a^\dagger a},\qquad
 \log_2\tau_x=-\log_2(x+1)I-\beta_x a^\dagger a,\qquad
 x=\frac1{2^{\beta_x}-1}.
\end{equation}
For a mode of angular frequency $\omega$ at physical temperature $T_{\rm phys}>0$, the Gibbs operator is $\exp[-\hbar\omega a^\dagger a/(k_{\rm B}T_{\rm phys})]$. Comparing exponents gives
\begin{equation}\label{supp:eq:BoseEinstein}
 (\ln2)\beta_x=\frac{\hbar\omega}{k_{\rm B}T_{\rm phys}},\qquad
 x=\frac1{\exp[\hbar\omega/(k_{\rm B}T_{\rm phys})]-1}.
\end{equation}
Here $k_{\rm B}$ is Boltzmann's constant and $\hbar$ is the reduced Planck constant. Thus $\beta_x$ is a dimensionless inverse-temperature coefficient in base-two units, rather than the dimensionful inverse temperature itself. The denominator with a minus sign gives the Bose--Einstein mean occupation; the zero-point energy cancels on normalizing the Gibbs state \cite{Serafini2017}. Equation~\eqref{supp:eq:thermalbeta} explains the photon-number coefficients in the log-density calculation~\eqref{supp:eq:likelihoodlogs}.

The von Neumann entropy~\eqref{supp:eq:vonNeumannentropy} of the thermal state~\eqref{supp:eq:coherentthermal} is $H(\tau_x)=g(x)$. For $x>0$, its eigenvalue logarithm is $-\log_2(x+1)-j\beta_x$, so averaging over its mean photon number $x$ gives $H(\tau_x)=\log_2(x+1)+x\beta_x=g(x)$; the vacuum has zero entropy. The first-order energy-constrained classical capacity in \eqref{supp:eq:capacitydefs} is established in the Gaussian-optimizer literature \cite{Giovannetti2014Capacity,GiovannettiHolevoMari2015}; Theorem~\ref{supp:thm:main}, specifically~\eqref{supp:eq:ratetheorem}, shows that it remains the first-order coefficient under the additional physical variance constraint~\eqref{supp:eq:constraints}.
Differentiation gives, for $x>0$,
\begin{equation}\label{supp:eq:capacityslope}
\begin{aligned}
 \frac{\partial}{\partial x}g(x)&=\log_2(x+1)+\frac1{\ln2}-\log_2x-\frac1{\ln2}
 =\beta_x,\\
 \lambda&\coloneqq \frac{\partial}{\partial N}C(N)=\kappa \left.\frac{\partial}{\partial x}g(x)\right|_{x=\kappa N+\nu}
 =\kappa\beta_{\kappa N+\nu}.
\end{aligned}
\end{equation}
Under the assumptions of Theorem~\ref{supp:thm:main}, $N>0$, $\kappa>0$, and the channel is not the identity. Equation~\eqref{supp:eq:capacityslope} then gives $\lambda>0$.

\subsection{Photon-number statistics and variance decomposition}
\label{supp:subsec:capacitymoments}
We separate intrinsic photon fluctuations from variations in the selected mean photon number to interpret the constraints~\eqref{supp:eq:constraints}.
Consider a product coherent state
\begin{equation}
\label{supp:eq:nmodecoherentstatedef}
\ket{\boldsymbol\alpha}\coloneqq \bigotimes_{i=1}^n\ket{\alpha_i},
\end{equation}
and let 
\begin{equation}
\label{supp:eq:coherentenergy}
    E = E(\boldsymbol\alpha)\coloneqq\sum_{i=1}^n|\alpha_i|^2,
\end{equation}
where the selection of $\boldsymbol\alpha$ by the encoder may depend on the uniformly distributed message as well as any
additional encoder randomness.
The quantity $E$ is the total \emph{mean} photon number of the state $\ket{\boldsymbol\alpha}$: $\bra{\boldsymbol\alpha}\widehat N_n\ket{\boldsymbol\alpha}=E$. Conditional on the selected amplitude vector $\boldsymbol\alpha$, measuring the photon number of each mode gives independent random variables $K_1,\ldots,K_n$, because the coherent state $\ket{\boldsymbol\alpha}$ is a tensor product. Equation~\eqref{supp:eq:coherentthermal} gives
\begin{equation}\label{supp:eq:modePoisson}
 \Prb\{K_i=j\mid \boldsymbol\alpha\}=e^{-|\alpha_i|^2}\frac{|\alpha_i|^{2j}}{j!},
 \qquad j\in\mathbb N_0,\quad 1\le i\le n.
\end{equation}
For a nonnegative integer-valued random variable $X$, its probability generating function is defined as
\begin{equation}\label{supp:eq:PGFdefinition}
 G_X(z)\coloneqq\E[z^X]=\sum_{j=0}^{\infty}\Prb\{X=j\}z^j,\qquad |z|\le1.
\end{equation}
For independent random variables, the generating function of their sum is the product of their generating functions. A Poisson variable of mean $\mu$ has generating function $e^{\mu(z-1)}$. Applying these facts conditional on $\boldsymbol\alpha$ in~\eqref{supp:eq:modePoisson}, the total photon count $K\coloneqq\sum_{i=1}^nK_i$ has conditional generating function
\begin{equation}\label{supp:eq:Poissonblock}
 \E[z^K\mid\boldsymbol\alpha]
 =\prod_{i=1}^n\exp[|\alpha_i|^2(z-1)]=\exp[E(z-1)].
\end{equation}
Thus $K$, conditional on the amplitude vector $\boldsymbol\alpha$, is Poisson of mean $E=E(\boldsymbol\alpha)$, with conditional second moment $E^2+E$.
For message $m$, let $P(d\boldsymbol\alpha\mid m)$ denote the probability distribution of the amplitude selected by the encoder. Averaging the coherent states~\eqref{supp:eq:nmodecoherentstatedef} over this selection gives the message-conditioned input state
\begin{equation}
\label{9i4jueue}
    \rho_{A^n}^m=\int_{\mathbb C^n}\kb{\boldsymbol\alpha}\,P(d\boldsymbol\alpha\mid m). 
\end{equation}
For uniformly distributed messages and coherent-state encoding as in \eqref{9i4jueue}, the average input state is therefore
\begin{equation}\label{supp:eq:coherentaverage}
\begin{aligned}
 \overline\rho_{A^n}&=\frac1M\sum_{m=1}^M\rho_{A^n}^m
 =\E_{\boldsymbol\alpha}\!\left[\kb{\boldsymbol\alpha}\right].
\end{aligned}
\end{equation}
Here and below, expectations over the selected amplitude or its energy include the uniformly distributed message and any additional encoder randomness. Deterministic encoding is the special case in which $P(d\boldsymbol\alpha\mid m)$ is concentrated at a single amplitude vector for each message. The symbol $\overline\rho$ below denotes the average input state in~\eqref{supp:eq:coherentaverage}. By Remark~\ref{KvsK}, \(\operatorname{Var}_{\bar\rho}(\widehat N_n)=\operatorname{Var}(K)\). The conditional first and second moments of $K$ given $\boldsymbol\alpha$ therefore give
\begin{equation}\label{supp:eq:shotnoise}
\begin{aligned}
 \Var_{\overline\rho}(\widehat N_n)
 &=\E[E^2+E]-\bigl(\E[E]\bigr)^2\\
 &=\E[E]+\Var(E).
\end{aligned}
\end{equation}
The first term is the intrinsic Poissonian photon-number variance. The second is the classical variance of the selected mean photon number, arising from variation across messages and any additional encoder randomness.

More generally, for arbitrary code states $\rho_{A^n}^m$ from~\eqref{supp:eq:codeerror}, the total photon-number variance decomposes into within-message and between-message contributions. Let $\overline\rho_{A^n}=M^{-1}\sum_{m=1}^M\rho_{A^n}^m$ denote the average input state. Suppressing system labels within this calculation, define
$\mu_m\coloneqq\Tr[\widehat N_n\rho^m]$ and
$v_m\coloneqq\Tr[\widehat N_n^2\rho^m]-\mu_m^2$.
Linearity of the trace gives
\begin{equation}\label{supp:eq:totalvariance}
\begin{aligned}
 \Var_{\overline\rho}(\widehat N_n)
 &=\frac1M\sum_{m=1}^M(v_m+\mu_m^2)
   -\left(\frac1M\sum_{m=1}^M\mu_m\right)^2\\
 &=\frac1M\sum_{m=1}^M v_m
   +\frac1M\sum_{m=1}^M(\mu_m-\overline\mu)^2,
 \qquad\overline\mu\coloneqq\frac1M\sum_{m=1}^M\mu_m.
\end{aligned}
\end{equation} 
Note that constraining the second term alone would be a different coding problem. At zero total variance, every codeword is supported in the same photon-number eigenspace: if $\mu\coloneqq\Tr[\widehat N_n\overline\rho]$, then
$\Tr[(\widehat N_n-\mu I)^2\overline\rho]=0$ forces the support of $\overline\rho$ to lie in the kernel of $\widehat N_n-\mu I$. Positivity of each codeword implies the same support restriction separately for every message.

\section{Restatement of the main theorem and scalar optimization}\label{supp:sec:main}
This section restates Theorem~\ref{thm:main} with the coding model and all scalar definitions in one place. The converse is proved in Section~\ref{supp:sec:conv}, followed by matching achievability in Section~\ref{supp:sec:ach}. The information variance $\vph(N)$ in~\eqref{supp:eq:dispersion} separates thermal background fluctuations from the fluctuations caused by transmission of a fixed photon number. It is an information variance measured in squared bits. Define
\begin{equation}\label{supp:eq:dispersion}
 \vph(N)\coloneqq
 \nu(\nu+1)(\beta_{\kappa N+\nu}-\beta_\nu)^2
 +\kappa N(2\nu+1-\kappa)\beta_{\kappa N+\nu}^2.
\end{equation}
When $\nu=0$, the first term is defined by its continuous limit, zero. In particular, for pure loss with $0<\kappa<1$,
\begin{equation}\label{supp:eq:purelossdisp}
 \vph(N)=\kappa(1-\kappa)N\beta_{\kappa N}^2.
\end{equation}
Equation~\eqref{supp:eq:purelossdisp} describes the randomness of loss when the transmitted total photon number is fixed: each input photon survives with probability $\kappa$, so the surviving count has variance $\kappa(1-\kappa)k$. Section~\ref{supp:sec:special} relates this count variance to the information variance and compares fixed-number and coherent signaling.

The coefficient in \eqref{supp:eq:dispersion} is nonnegative term by term. If $0<\kappa<1$, then $2\nu+1-\kappa\ge1-\kappa>0$. If $\kappa>1$, \eqref{supp:eq:physical} gives $2\nu+1-\kappa\ge\kappa-1>0$. If $\kappa=1$ and $\nu>0$, that factor is $2\nu>0$. Thus for $N>0$ and $\kappa>0$ the second term alone is strictly positive except at $(\kappa,\nu)=(1,0)$. At that identity boundary both terms vanish. The limit of the first term at $\nu=0$ is equal to zero because $\nu\log_2^2(1/\nu)\to0$. These checks justify the divisions by $\sqrt{\vph(N)}$ in~\eqref{supp:eq:Edef}; Section~\ref{supp:subsec:identity} treats the identity channel separately.

The standard normal density and cumulative distribution function are defined as
\begin{equation}\label{supp:eq:normalCDF}
 \varphi(t)\coloneqq\frac{e^{-t^2/2}}{\sqrt{2\pi}},\qquad
 \Phi(x)\coloneqq\int_{-\infty}^{x}\varphi(t)\,dt.
\end{equation}
The scalar function of \cite[Definition~6]{MahmoodWagner2024} is defined, for $a\in\mathbb R$ and $v\ge0$, as
\begin{equation}\label{supp:eq:Kdef}
 \cK(a,v)\coloneqq
 \inf\left\{\E[\Phi(Z)]:\E[Z]\ge a,\ \Var(Z)\le v\right\},
\end{equation}
where the infimum is over every real-valued random variable $Z$. From Lemma~\ref{supp:lem:scalar} below, the infimum is attained, and the minimizing distribution satisfies both moment constraints with equality.

To specify the coding scale, write the number of transmitted bits in the form
\begin{equation}\label{supp:eq:targetoffset}
 \log_2M=nC(N)+r\sqrt n,\qquad
 r\coloneqq\frac{\log_2M-nC(N)}{\sqrt n}.
\end{equation}
The offset $r$ in~\eqref{supp:eq:targetoffset} measures the excess number of bits on the $\sqrt n$ scale; it can be positive or negative. If $K$ is the input photon-count outcome, then $S\coloneqq(K-nN)/\sqrt n$ obeys $\E S\le0$ and $\Var(S)\le V$ by~\eqref{supp:eq:constraints}. For a specified offset~$s$, the anticipated limiting error is $\Phi((r-\lambda s)/\sqrt{\vph(N)})$: extra photons shift the information threshold through the capacity slope $\lambda$ in~\eqref{supp:eq:capacityslope}. We therefore define the best average of these conditional errors as
\begin{equation}\label{supp:eq:Edef}
 \mathcal E(r;N,V)\coloneqq
 \inf\left\{\E\!\left[\Phi\!\left(\frac{r-\lambda S}{\sqrt{\vph(N)}}\right)\right]:
 \E[S]\le0,\ \Var(S)\le V\right\},
\end{equation}
Theorem~\ref{supp:thm:main} identifies this scalar value with the optimal decoding error up to the remainder in~\eqref{supp:eq:errorlimit}. Its converse and direct bounds are proved in~\eqref{supp:eq:quantitativeconverseerror} and~\eqref{supp:eq:quantitativeacherror}. To compute the value, we use the universal function $\cK$ in~\eqref{supp:eq:Kdef}: the channel enters through the dimensionless mean $r/\sqrt{\vph(N)}$ and variance $\lambda^2V/\vph(N)$. The precise identity is
\begin{equation}
 \mathcal E(r;N,V)=\cK\!\left(\frac r{\sqrt{\vph(N)}},\frac{\lambda^2V}{\vph(N)}\right).
 \label{supp:eq:E-to-K}
\end{equation}
To verify the equality in \eqref{supp:eq:E-to-K}, set $Z\coloneqq(r-\lambda S)/\sqrt{\vph(N)}$. Since $\lambda>0$,
\begin{equation}\label{supp:eq:affinemoments}
 \E Z=\frac{r-\lambda\E S}{\sqrt{\vph(N)}}\ge\frac r{\sqrt{\vph(N)}},\qquad
 \Var(Z)=\frac{\lambda^2\Var(S)}{\vph(N)}\le\frac{\lambda^2V}{\vph(N)}.
\end{equation}
The objective becomes exactly $\E\Phi(Z)$. The transformed distribution is feasible for the right side of~\eqref{supp:eq:E-to-K}, with the same objective. Taking infima gives $\mathcal E(r;N,V)\ge\cK(r/\sqrt{\vph(N)},\lambda^2V/\vph(N))$. Conversely, for every probability distribution feasible for the right side of \eqref{supp:eq:E-to-K}, define $S\coloneqq(r-\sqrt{\vph(N)}Z)/\lambda$. Reversing both calculations gives $\E S\le0$ and $\Var(S)\le V$. The inverse construction gives the opposite inequality. Thus the change of variable is a bijection of feasible distributions preserving the objective, proving~\eqref{supp:eq:E-to-K}.

\paragraph{What the scalar optimization calculates.}
Consider codewords whose photon numbers are $k=nN+s\sqrt n+O(1)$. To first order in $s/\sqrt n$, their information threshold shifts by
\begin{equation}\label{supp:eq:localcapacityintuition}
 nC(N+s/\sqrt n)=nC(N)+\lambda s\sqrt n+O(1).
\end{equation}
Section~\ref{supp:sec:spectrum} establishes that the log-likelihood ratio \(L_{n,k}\) of the channel output corresponding to any passively distributed Fock state with photon number $k$ relative to the thermal reference state satisfies
\begin{equation}\label{supp:eq:conditionalGaussianintuition}
 \frac{L_{n,k}-nC(N)-\lambda s\sqrt n}{\sqrt{n\vph(N)}}
 \ \Longrightarrow\ Z_{\rm G},\qquad Z_{\rm G}\sim\mathcal N(0,1),
\end{equation}
where $\Longrightarrow$ denotes convergence in distribution and $k=nN+s\sqrt n+O(1)$. The direct and converse coding bounds compare this likelihood with $\log_2M$, up to terms of order $\log n$. At $\log_2M=nC(N)+r\sqrt n$, subtracting the leading likelihood center and dividing by $\sqrt{n\vph(N)}$ gives the threshold $(r-\lambda s)/\sqrt{\vph(N)}$. Applying the normal cumulative distribution function to that threshold yields $\Phi((r-\lambda s)/\sqrt{\vph(N)})$. The coding inequalities, not the Taylor expansion alone, justify interpreting this probability as the limiting error contribution.
A higher-energy sector shifts this conditional error downward, while a lower-energy sector shifts it upward. The constraints permit trading these sectors against one another, but require the scaled photon deviation $S$ to have mean at most zero and variance at most $V$. Equation~\eqref{supp:eq:Edef} minimizes the average of their conditional errors.

Equivalently, if $Z_{\mathrm G}$ is an independent standard normal variable, then
\begin{equation}\label{supp:eq:Kprobability}
 \cK(a,v)=\inf_{\substack{\E Z\ge a\\\Var(Z)\le v}}
                  \Prb\{Z_{\mathrm G}\le Z\}.
\end{equation}
Thus $Z$ is a randomized decoding threshold measured in units of the intrinsic information fluctuation. The normal variable represents the channel's residual noise, while the distribution of $Z$ represents the allowed variation of input photon number. A fixed threshold gives $\Phi(a)$. The optimization can improve on it because the normal cumulative distribution function is not globally convex or concave; replacing the threshold by its mean loses the relevant information. The intrinsic coefficient $\vph(N)$ and the controllable variance allowance $V$ have different roles. Lemma~\ref{supp:lem:scalar} shows that exactly two offsets minimize the error when $V>0$. Table~\ref{supp:tab:roadmap} identifies where the intrinsic likelihood fluctuation and the choice of photon-number offsets enter the two coding proofs.

\begin{theorem}[Second-order asymptotics under photon-number mean and variance constraints]\label{supp:thm:main}
Consider the codes and error criterion in \eqref{supp:eq:codeerror}, with the total-photon-number constraints \eqref{supp:eq:constraints}. Let $N>0$, $0\le V<\infty$, and $0<\varepsilon<1$. Let the channel \eqref{supp:eq:GaussianWeyl} satisfy \eqref{supp:eq:physical}, with $\kappa>0$ and $(\kappa,\nu)\ne(1,0)$. Use $C(N)$ from \eqref{supp:eq:capacitydefs}, $\lambda$ from \eqref{supp:eq:capacityslope}, $\vph(N)$ from \eqref{supp:eq:dispersion}, $\cK$ from \eqref{supp:eq:Kdef}, and $\mathcal E$ from \eqref{supp:eq:Edef}. For every fixed $r\in\R$, set
\begin{equation}
 M_n\coloneqq\left\lceil2^{nC(N)+r\sqrt n}\right\rceil.
\end{equation}
The optimal average error obeys the quantitative approximation
\begin{equation}\label{supp:eq:errorlimit}
 \varepsilon^*(n,M_n,N,V)
 =\mathcal E(r;N,V)+O\!\left(\frac{\log_2 n}{\sqrt n}\right).
\end{equation}
More precisely, for each fixed $\kappa,\nu,N,V,r$ there are finite constants $D_r>0$ and $n_r\ge2$ such that the absolute difference in~\eqref{supp:eq:errorlimit} is at most $D_r(\log_2 n)/\sqrt n$ for every integer $n\ge n_r$. In particular, $\varepsilon^*(n,M_n,N,V)$ converges to $\mathcal E(r;N,V)$.
In addition, the maximal code size satisfies the quantitative expansion
\begin{equation}\label{supp:eq:ratetheorem}
 \log_2 M^*(n,\varepsilon,N,V)
 =nC(N)+\sqrt n\,r_\varepsilon(N,V)+O(\log n),
\end{equation}
where $r_\varepsilon(N,V)$ is the unique solution of
\begin{equation}\label{supp:eq:rroot}
 \cK\!\left(\frac{r_\varepsilon(N,V)}{\sqrt{\vph(N)}},
 \frac{\lambda^2V}{\vph(N)}\right)=\varepsilon.
\end{equation}
For each fixed $\kappa,\nu,N,V,\varepsilon$ satisfying these assumptions, there are finite constants $B>0$ and $n_0\ge2$ such that the absolute value of the remainder in~\eqref{supp:eq:ratetheorem} is at most $B\log_2n$ for every integer $n\ge n_0$.
\end{theorem}
The converse permits arbitrary joint input states from~\eqref{supp:eq:codeerror}. The achieving signals are the passively distributed Fock states defined in~\eqref{supp:eq:numbercoherent}, with at most two nearby total photon numbers; their received states define the PGM in~\eqref{supp:eq:completedPGM}. Equation~\eqref{supp:eq:errorlimit} follows by combining the code-independent converse~\eqref{supp:eq:quantitativeconverseerror} with the achievable bound~\eqref{supp:eq:quantitativeacherror}. Its constants may depend on the fixed offset $r$; no bound uniform over all $r$ is asserted. The code-size remainder additionally uses the local-slope and fixed-optimizer arguments in Sections~\ref{supp:sec:logconverse} and~\ref{supp:sec:logach}. No coefficient of $\log n$ is identified.

\begin{corollary}[Zero photon-number variance]\label{supp:cor:zero}
Consider the channel \eqref{supp:eq:GaussianWeyl} with $N>0$, $\kappa>0$, $(\kappa,\nu)\ne(1,0)$, and satisfying \eqref{supp:eq:physical}. Set the variance allowance in \eqref{supp:eq:constraints} to $V=0$, and fix $\varepsilon\in(0,1)$. With $C(N)$ and $\vph(N)$ defined in \eqref{supp:eq:capacitydefs} and \eqref{supp:eq:dispersion}, the maximal code size obeys
\begin{equation}
 \log_2 M^*(n,\varepsilon,N,0)
 =nC(N)+\sqrt{n\vph(N)}\,\Phi^{-1}(\varepsilon)+O(\log n).
\end{equation}
\end{corollary}
\begin{proof}
A real random variable of variance zero is constant. The minimum in \eqref{supp:eq:Kdef} is therefore $\Phi(a)$ when $v=0$. Substitute this identity into \eqref{supp:eq:rroot} and use~\eqref{supp:eq:ratetheorem}.
\end{proof}
The achievability construction for $V = 0$ uses exactly $\lfloor nN\rfloor$ photons in every codeword. Its individual mode counts may fluctuate and may be correlated; it is only their total, \eqref{supp:eq:numberobservable}, that is fixed. The converse still optimizes over arbitrary code states satisfying the zero-variance constraint. In particular, zero input-number variance does not eliminate random loss or added channel noise, so the coefficient $\vph(N)$ need not vanish.

\subsection{Why two photon numbers suffice}\label{supp:subsec:scalarfacts}
Mahmood and Wagner showed that for $v>0$, a minimizer of~\eqref{supp:eq:Kdef} with two or three support points exists and uses the full variance. Their numerical examples suggested that two points suffice in some regimes \cite[Corollary~2 and Sec.~II.A]{MahmoodWagner2025}. In a recent paper, we resolved this question for all parameters and established additional scalar properties collected below \cite[Proposition~2]{cqpaper_mean_var}. 

\begin{lemma}[Scalar mean--variance optimization]\label{supp:lem:scalar}
For the function $\cK$ in \eqref{supp:eq:Kdef} and every fixed finite $v\ge0$, the function $a\mapsto\cK(a,v)$ is $1/\sqrt{2\pi}$-Lipschitz continuous and strictly increasing. More precisely, for every compact interval $J\subset\mathbb R$, there exists a constant $m_{J,v}>0$ such that
\begin{equation}
 \cK(b,v)\ge\cK(a,v)+m_{J,v}(b-a),
 \qquad a<b,\quad a,b\in J.
\end{equation}
Its endpoint limits are
\begin{equation}\label{supp:eq:scalarendpoints}
 \lim_{a\to-\infty}\cK(a,v)=0,\qquad
 \lim_{a\to+\infty}\cK(a,v)=1.
\end{equation}
For every $a\in\mathbb R$ and finite $v\ge0$, the minimizing distribution in~\eqref{supp:eq:Kdef} exists and is unique. It has mean $a$ and variance~$v$. For $v>0$, it has exactly two support points, and
\begin{equation}\label{supp:eq:twolevelvalue}
 \cK(a,v)=\min_{d>0}
 \frac{v\,\Phi(a-d)+d^2\Phi(a+v/d)}{v+d^2}.
\end{equation}
At $v=0$ the unique optimizer is the point mass at $a$, so $\cK(a,0)=\Phi(a)$. Consequently the root in \eqref{supp:eq:rroot} exists and is unique under the assumptions of Theorem~\ref{supp:thm:main}.
\end{lemma}

\par\medskip\noindent\textbf{Centered formulation:} Since the minimizing distribution has mean $a$, setting $Z=a+U$ in \eqref{supp:eq:Kdef} gives the equivalent centered formulation
\begin{equation}\label{supp:eq:scalarcentered}
 \E U=0,\qquad \E U^2\le v,\qquad
 \cK(a,v)=\min_P\int_{\R}\Phi(a+u)\,dP(u),
\end{equation}
where $P$ ranges over probability distributions satisfying the displayed moment constraints.

\par\medskip\noindent\textbf{Uniform tail estimate:} For any sequence of probability distributions $P_j$ with $\int_{\R}u^2\,dP_j(u)\le v$, and every $R>0$,
\begin{equation}\label{supp:eq:uniformintegrability}
 \int_{|u|>R}|u|\,dP_j(u)\le\frac1R\int_{\R}u^2\,dP_j(u)\le\frac vR.
\end{equation}
Together with $P_j(\{|u|>R\})\le v/R^2$, this gives tightness and uniform integrability of the first moments. Hence a weakly convergent subsequence exists, and the means converge to the limiting mean along every such subsequence \cite[Chapter~1]{Billingsley1999}. These observations will be used in Section~\ref{coh:subsec:converse}.

\par\medskip\noindent\textbf{Local slope of the error function:}
By~\eqref{supp:eq:E-to-K} and Lemma~\ref{supp:lem:scalar}, for every compact interval $I\subset\mathbb R$, there exists a constant $c_I>0$ such that
\begin{equation}\label{supp:eq:localerrorslope}
 \mathcal E(r_2;N,V)-\mathcal E(r_1;N,V)\ge c_I(r_2-r_1)
 \qquad(r_1<r_2,\ r_1,r_2\in I).
\end{equation}
The local slope in~\eqref{supp:eq:localerrorslope} will be needed to turn error bounds into bounds on code size.

For a minimizing $d>0$ in~\eqref{supp:eq:twolevelvalue}, the support points are $a-d$ and $a+v/d$, with respective probabilities $v/(v+d^2)$ and $d^2/(v+d^2)$. The change of variable~\eqref{supp:eq:affinemoments} reverses the order of the two levels: adding photons lowers the decoding threshold. Thus $a-d$ corresponds to the higher photon offset $+\sqrt{\vph(N)}\,d/\lambda$, with probability $v/(v+d^2)$. The other offset is $-\sqrt{\vph(N)}\,v/(\lambda d)$.

\paragraph{Why a short block can need more photon numbers.}
Consider one use of a pure-loss channel of transmissivity $0.9$. Three equiprobable inputs $\ket0,\ket1,\ket2$ have mean one and variance $2/3$. Decoding the detected photon count $j$ as message $j$ succeeds whenever all input photons survive. The average success probability is $(1+0.9+0.9^2)/3>0.9$. 

Conversely, in one mode any two photon numbers span a space of dimension two. If $P$ projects onto that space, every input supported there satisfies $\rho_m\le P$. Pulling the receiver's measurement back through the channel gives effects $T_m$ summing to the identity, so the average success probability is at most $\sum_{m=1}^3\Tr(PT_m)/3=2/3$. Thus the two photon numbers that suffice for the second-order limit need not suffice at a specified finite blocklength.

\section{Tools shared by converse and achievability}\label{supp:sec:sectors}
The shared calculation has three stages: symmetric particle spaces identify the conditional loss and amplification channels; Section~\ref{supp:subsec:referencepair} chooses the reference pair $\omega_{n,k},\sigma_n$; and Section~\ref{supp:sec:spectrum} analyzes its likelihood. The converse will compare arbitrary inputs to this pair, whereas achievability uses randomly chosen signals and their averaged competitors.

\subsection{From occupation numbers to symmetric particle states}\label{supp:subsec:occupations}
The channel input system has $n$ modes, but conditioning on exactly $k$ photons makes the relevant Hilbert space finite dimensional. We identify this space with $k$ identical bosons in an $n$-dimensional one-particle space, so that the usual partial trace and cloning formulas can be applied later. The isomorphism~\eqref{supp:eq:sectorisometry} connects two equivalent descriptions of the same optical states: the occupation-number description, which specifies how many photons occupy each mode, and the symmetric particle description, which specifies each of the $k$ photons by which mode it occupies while respecting permutation symmetry.

Using $\mathbb N_0=\{0,1,2,\ldots\}$, for an occupation vector $\mathbf m\coloneqq(m_1,\ldots,m_n)\in\mathbb N_0^n$, set $|\mathbf m|\coloneqq\sum_{i=1}^n m_i$, $\mathbf m!\coloneqq\prod_{i=1}^n m_i!$, and
\begin{equation}\label{supp:eq:Fockoccupations}
 \ket{\mathbf m}\coloneqq\bigotimes_{i=1}^n\ket{m_i},\qquad
 \mathcal I_{n,k}\coloneqq\{\mathbf m\in\mathbb N_0^n:|\mathbf m|=k\}.
\end{equation}
The total-photon-number operator in \eqref{supp:eq:numberobservable} has eigenvalue $k$ on these vectors. Its $k$-photon eigenspace and orthogonal projector are defined as
\begin{equation}\label{supp:eq:sectorprojector}
 \mathcal H_{n,k}\coloneqq\operatorname{span}\{\ket{\mathbf m}:\mathbf m\in\mathcal I_{n,k}\},\qquad
 \Pi_{n,k}\coloneqq\sum_{\mathbf m\in\mathcal I_{n,k}}\kb{\mathbf m}.
\end{equation}
In particular, $\Pi_{n,0}=\kb0^{\otimes n}$ and $\widehat N_n\Pi_{n,k}=k\Pi_{n,k}$. The identity $\sum_{k=0}^{\infty}\Pi_{n,k}=I$ holds strongly: the finite sums converge to the identity when applied to every vector. This is the sense in which the full optical space is the direct sum of its finite-dimensional photon sectors, i.e., 
\begin{equation}
    \left(\ell^2(\mathbb N_0)\right)^{\otimes n}=\bigoplus_{k=0}^{\infty}\mathcal H_{n,k}.
\end{equation}
Counting the nonnegative solutions of $m_1+\cdots+m_n=k$ by placing $n-1$ separators among $k$ photons gives
\begin{equation}\label{supp:eq:dimension}
 d_{n,k}\coloneqq\dim\mathcal H_{n,k}=\binom{n+k-1}{k}.
\end{equation}

To identify \(\mathcal H_{n,k}\) with the symmetric subspace of \((\mathbb C^n)^{\otimes k}\), let \(W_\pi\) permute the \(k\) tensor factors of $(\mathbb C^n)^{\otimes k}$, for a permutation $\pi$ in the symmetric group $S_k$. Define
\begin{equation}\label{supp:eq:symmetrizer}
 P_{\mathrm{sym}}^{(n,k)}\coloneqq\frac1{k!}\sum_{\pi\in S_k}W_\pi,\qquad
 \operatorname{Sym}^k(\mathbb C^n)\coloneqq\operatorname{ran}P_{\mathrm{sym}}^{(n,k)}.
\end{equation}
The permutation average is a self-adjoint idempotent, so it is an orthogonal projector. For $k=0$, the space is $\mathbb C$ and this projector is the identity on that space. For $\mathbf m\in\mathcal I_{n,k}$ define the normalized symmetric occupation vector
\begin{equation}\label{supp:eq:symmetricoccupation}
 \ket{\mathbf m}_{\mathrm{sym}}
 \coloneqq\sqrt{\frac{k!}{\mathbf m!}}\,
 P_{\mathrm{sym}}^{(n,k)}
 \left(\ket1^{\otimes m_1}\otimes\cdots\otimes\ket n^{\otimes m_n}\right).
\end{equation}
Here, $\ket{\mathbf m}_{\rm sym} \in (\mathbb C^n)^{\otimes k}$ is the normalized
symmetrization of a tensor product describing \(k\) particles, of which exactly \(m_i\) occupy mode \(i\). There are $k!/\mathbf m!$ distinct ordered strings with this occupation. Each occurs $\mathbf m!$ times in the permutation sum, so \eqref{supp:eq:symmetricoccupation} is their equal superposition with coefficient $\sqrt{\mathbf m!/k!}$. Different occupations have disjoint strings. Hence, as $\mathbf m$ ranges over all occupation vectors in $\mathcal I_{n,k}$, the vectors
$\ket{\mathbf m}_{\rm sym}$ form an orthonormal basis
of $\operatorname{Sym}^k(\mathbb C^n)$. The identification with optical states is the unitary isomorphism
\begin{equation}\label{supp:eq:sectorisometry}
 \mathcal V_{n,k}\colon\operatorname{Sym}^k(\mathbb C^n)\longrightarrow\mathcal H_{n,k},
 \qquad \mathcal V_{n,k}\ket{\mathbf m}_{\mathrm{sym}}\coloneqq\ket{\mathbf m}.
\end{equation}
We keep $P_{\mathrm{sym}}^{(n,k)}$ and $\Pi_{n,k}$ distinct: the former acts on a particle tensor product and the latter on optical Fock space. When an optical operator is used in a particle formula below, it is transported by \eqref{supp:eq:sectorisometry}.

\subsection{Passively distributed Fock states: the single-input construction}\label{supp:subsec:numbercoherent}
We now specify the signals used in the achievability part and the extremal states used in the converse. These states have definite total photon numbers, so the within-message variance (the first term in \eqref{supp:eq:totalvariance}) vanishes. The total photon-number variance is therefore entirely due to the variation of mean photon numbers across messages (the second term in \eqref{supp:eq:totalvariance}). Consequently, for these states, the constraints \eqref{supp:eq:constraints} reduce to mean and variance constraints on the photon numbers assigned to the messages. Moreover, the tensor-power representation of these states under the isomorphism \eqref{supp:eq:sectorisometry} facilitates the analysis of loss and amplification in Sections \ref{supp:subsec:conditionalloss} and \ref{supp:subsec:conditionalamplification}.

For a unit vector $\ket u\coloneqq\sum_{i=1}^n u_i\ket i\in\mathbb C^n$, define
\begin{equation}\label{supp:eq:numbercoherent}
 \ket{u;k}\coloneqq\frac1{\sqrt{k!}}
 \left(\sum_{i=1}^n u_i a_i^\dagger\right)^k\ket0^{\otimes n}.
\end{equation}
The multinomial theorem, together with $(a_i^\dagger)^{m_i}\ket0=\sqrt{m_i!}\ket{m_i}$, gives
\begin{equation}\label{supp:eq:numberexpansion}
\begin{aligned}
 \ket{u;k}
 &=\sum_{\mathbf m\in\mathcal I_{n,k}}
 \sqrt{\frac{k!}{\mathbf m!}}\left(\prod_{i=1}^n u_i^{m_i}\right)\ket{\mathbf m},\\
 \norm{\ket{u;k}}^2
 &=\sum_{\mathbf m\in\mathcal I_{n,k}}\frac{k!}{\mathbf m!}
       \prod_{i=1}^n|u_i|^{2m_i}
 =\left(\sum_{i=1}^n|u_i|^2\right)^k=1.
\end{aligned}
\end{equation}
Expanding the tensor product \(|u\rangle^{\otimes k}\) in the symmetric occupation basis gives the same expansion coefficients as those of \(|u;k\rangle\) in the Fock basis, i.e., 
\begin{equation}
|u\rangle^{\otimes k}=\sum_{\mathbf m\in\mathcal I_{n,k}}\sqrt{\frac{k!}{\mathbf m!}}\left(\prod_{i=1}^{n}u_i^{m_i}\right)|\mathbf m\rangle_{\mathrm{sym}}.    
\end{equation}
Thus
\begin{equation}\label{supp:eq:particlecoherent}
 \mathcal V_{n,k}\ket u^{\otimes k}=\ket{u;k},\qquad
 \widehat N_n\ket{u;k}=k\ket{u;k}.
\end{equation}
Every occupation vector in~\eqref{supp:eq:numberexpansion} has total photon number $k$, proving the second equality in~\eqref{supp:eq:particlecoherent} term by term. Thus, the variance of the total photon number is zero, even though photon-number measurement outcomes for individual modes can fluctuate. The mode entanglement of these states is described explicitly by the Schmidt decomposition~\eqref{supp:eq:modeschmidt} below.

Choose an $n\times n$ unitary matrix $U$ whose first column is $u$, and let $\widehat U$ be its passive optical unitary as in \eqref{supp:eq:passiveunitary}. Then
\begin{equation}\label{supp:eq:passivepreparation}
\begin{aligned}
 \widehat U\left(\ket k\otimes\ket0^{\otimes(n-1)}\right)
 &=\frac1{\sqrt{k!}}\left(\widehat U a_1^\dagger\widehat U^\dagger\right)^k
       \widehat U\ket0^{\otimes n}\\
 &=\frac1{\sqrt{k!}}\left(\sum_{i=1}^n u_i a_i^\dagger\right)^k\ket0^{\otimes n}
 = \ket{u;k}.
\end{aligned}
\end{equation}
This is a deterministic state-preparation identity given a $k$-photon input and the chosen interferometer.

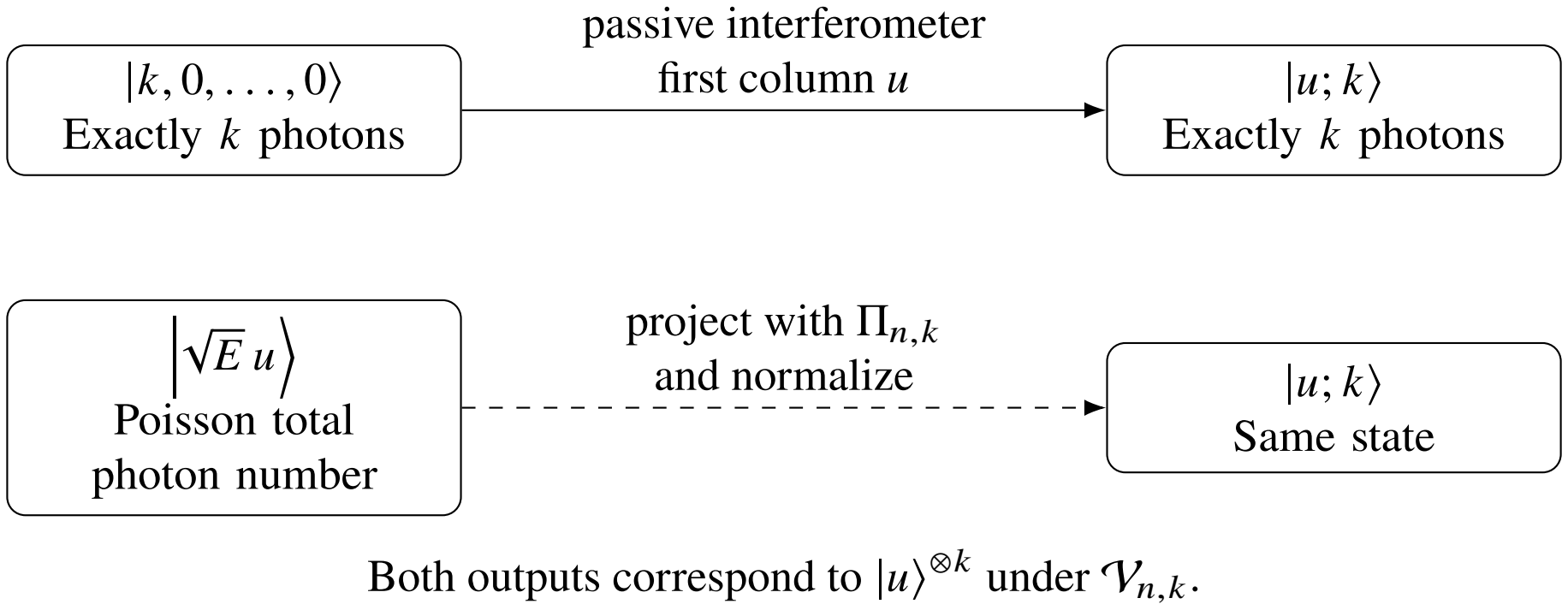
\begin{figure}[!t]
\centering
\begin{tikzpicture}[>=Latex, every node/.style={font=\small},box/.style={draw,rounded corners,align=center,text width=3.25cm,minimum height=1cm}]
\node[box] (fock) at (0,1.5) {$\ket{k,0,\ldots,0}$\\Exactly $k$ photons};
\node[box] (out1) at (8.5,1.5) {$\ket{u;k}$\\Exactly $k$ photons};
\draw[->] (fock)--node[above,align=center]{passive interferometer\\first column $u$} (out1);
\node[box] (coh) at (0,-.8) {$\ket{\sqrt E\,u}$\\Poisson total photon number};
\node[box] (out2) at (8.5,-.8) {$\ket{u;k}$\\Same state};
\draw[->,dashed] (coh)--node[above,align=center]{project with $\Pi_{n,k}$\\and normalize} (out2);
\node[align=center] at (4.25,-2.1) {Both outputs correspond to $\ket u^{\otimes k}$ under $\mathcal V_{n,k}$.};
\end{tikzpicture}
\caption{Passively distributed Fock states. The upper path is the preparation used to specify a codeword. The dashed path gives the alternative characterization as a ``number-projected coherent state''; its probability is \eqref{supp:eq:coherentprojection}, and the coding theorem does not treat that probabilistic operation as free. Mode entanglement is compatible with a definite total photon number.}\label{supp:fig:sectorpreparation}
\end{figure}

An alternative characterization of $\ket{u;k}$ as a ``number-projected coherent state'' follows from an exact expansion. For \(E\geq 0\), substituting the normally ordered form of the displacement operator in \eqref{supp:eq:normalorder} into the coherent-state definition \eqref{supp:eq:coherentthermal} yields 
\begin{equation}\label{supp:eq:cohexpansion}
\begin{aligned}
 \ket{\sqrt E\,u}
 &=e^{-E/2}\exp\!\left(\sqrt E\sum_{i=1}^n u_i a_i^\dagger\right)\ket0^{\otimes n}\\
 &=e^{-E/2}\sum_{k=0}^{\infty}\frac{E^{k/2}}{\sqrt{k!}}\ket{u;k}.
\end{aligned}
\end{equation}
Here the left side is the product of the $n$ coherent states with amplitudes $\sqrt E\,u_i$. Orthogonality of different sectors gives
\begin{equation}\label{supp:eq:coherentprojection}
 \Pi_{n,k}\ket{\sqrt E\,u}=e^{-E/2}\frac{E^{k/2}}{\sqrt{k!}}\ket{u;k},\qquad
 \norm{\Pi_{n,k}\ket{\sqrt E\,u}}^2=e^{-E}\frac{E^k}{k!}.
\end{equation}
When this probability is nonzero, normalization gives \eqref{supp:eq:numbercoherent}. The normalized state no longer depends on $E$. For two modes,
\begin{equation}\label{supp:eq:twomodeexamples}
 \ket{u;1}=u_1\ket{1,0}+u_2\ket{0,1},\qquad
 \ket{u;2}=u_1^2\ket{2,0}+\sqrt2\,u_1u_2\ket{1,1}+u_2^2\ket{0,2}.
\end{equation} Figure~\ref{supp:fig:sectorpreparation} summarizes the two ways of describing these signals.

\paragraph{Entanglement across the physical modes.}
The tensor power in~\eqref{supp:eq:particlecoherent} describes mathematical particle slots. To identify the entanglement of the transmitted optical modes, partition their indices into two nonempty sets $A$ and $B$. Define the fraction of the supermode supported on $A$ as
\begin{equation}\label{supp:eq:modepartitionweight}
 p_A\coloneqq\sum_{i\in A}|u_i|^2.
\end{equation}
When $0<p_A<1$, the normalized mode profiles on the two sets are defined as
\begin{equation}\label{supp:eq:restrictedmodeprofiles}
 u_A\coloneqq(u_i/\sqrt{p_A})_{i\in A},\qquad
 u_B\coloneqq(u_i/\sqrt{1-p_A})_{i\in B}.
\end{equation}
Applying the binomial theorem to the creation operator in~\eqref{supp:eq:numbercoherent} gives
\begin{equation}\label{supp:eq:modeschmidt}
 \ket{u;k}
 =\sum_{\ell=0}^{k}\sqrt{\binom{k}{\ell}p_A^\ell(1-p_A)^{k-\ell}}
       \ket{u_A;\ell}_A\otimes\ket{u_B;k-\ell}_B.
\end{equation}
The states on each side are defined by~\eqref{supp:eq:numbercoherent} using only that side's modes. They are normalized, and terms with different photon numbers are orthogonal. Equation~\eqref{supp:eq:modeschmidt} is therefore a Schmidt decomposition. For $k>0$ and $0<p_A<1$, all $k+1$ coefficients are nonzero, so the signal is entangled across $A:B$. At $p_A=0$ or $p_A=1$, one side is vacuum and the state is a product; $k=0$ also gives a product vacuum. This is entanglement among the transmitted modes, created at the transmitter by passive interferometry, without entanglement shared in advance with the receiver.\cite{Kim2002}


\subsection{The Haar average and its earlier uses}\label{supp:subsec:haar}
The error analysis must compare a correct signal with independently chosen competing signals. We therefore calculate the average of~\eqref{supp:eq:numbercoherent} over its mode direction. Equation~\eqref{supp:eq:twirl} will determine the averaged output~\eqref{supp:eq:averageoutput} and its thermal bound~\eqref{supp:eq:averagedomination}.
Let $du$ be normalized unitary-invariant probability measure on the unit sphere in $\mathbb C^n$. The average signal is
\begin{equation}\label{supp:eq:twirl}
 \int\kb{u;k}\,du=\frac{\Pi_{n,k}}{d_{n,k}}.
\end{equation}
Under the unitary isomorphism in \eqref{supp:eq:sectorisometry}, Equation \eqref{supp:eq:twirl} is equivalent to
\begin{equation}
\int (|u\rangle\langle u|)^{\otimes k}\,du
=\frac{P_{\mathrm{sym}}^{(n,k)}}{d_{n,k}},    
\end{equation}
which gives the standard resolution of the identity on \(\operatorname{Sym}^k(\mathbb C^n)\) \cite[Proposition~6]{Harrow2013}. The states \(|u\rangle^{\otimes k}\) are known as symmetric \(SU(n)\) coherent states in the group-theoretic terminology \cite{Perelomov1972,LiebSolovej2016}. Below we give an alternative, elementary proof so no representation theory is required.

Denote the integral in \eqref{supp:eq:twirl} by $T_k$. It is supported on $\mathcal H_{n,k}$, is positive semidefinite, and has trace one. A passive unitary sends $\ket{u;k}$ to $\ket{Uu;k}$; invariance of $du$ therefore gives $\widehat U T_k\widehat U^\dagger=T_k$. An independent phase shift of each mode multiplies $\ket{\mathbf m}$ by $\exp(i\sum_{i=1}^n m_i\theta_i)$. For distinct occupations $\mathbf m,\mathbf r$, these characters differ for some choice of phases. Invariance forces $\bra{\mathbf m}T_k\ket{\mathbf r}=0$. Thus $T_k$ is diagonal in the Fock basis.

Next, invariance under the one-parameter passive unitaries generated by the Hermitian real and imaginary parts of $a_i^\dagger a_j$ implies $[T_k,a_i^\dagger a_j]=0$ on this finite-dimensional sector. For distinct $i,j\in\{1,\ldots,n\}$ and $m_j>0$,
\begin{equation}\label{supp:eq:occupationtransfer}
 a_i^\dagger a_j\ket{\mathbf m}
 =\sqrt{(m_i+1)m_j}\,\ket{\mathbf m+\mathbf e_i-\mathbf e_j}.
\end{equation}
Taking this matrix element of the commutator shows that the diagonal entries of $T_k$ at $\mathbf m$ and $\mathbf m+\mathbf e_i-\mathbf e_j$ agree. Moving photons one at a time connects every occupation vector in $\mathcal I_{n,k}$ to $(k,0,\ldots,0)$. All diagonal entries therefore agree. Trace one and \eqref{supp:eq:dimension} give \eqref{supp:eq:twirl}. The cases $k=0$ or $n=1$ are immediate. The same argument applies to any operator commuting with all passive unitaries, so its restriction to $\mathcal H_{n,k}$ in~\eqref{supp:eq:sectorprojector} is scalar. This is the property needed for~\eqref{supp:eq:averageoutput}. Here $\mathbf e_i$ in~\eqref{supp:eq:occupationtransfer} is the occupation vector with one in position $i$ and zeros elsewhere.

\subsection{Conditional loss as symmetric-particle reduction}\label{supp:subsec:conditionalloss}
This subsection identifies the operation left after conditioning loss on the number of surviving photons. We prove that it is the particle partial trace, including on off-diagonal input operators. This channel identity, not only the binomial count probabilities, is needed in Theorem~\ref{supp:thm:channeldecomposition}.
For $0\le\ell\le k$, use the photon spaces~\eqref{supp:eq:sectorprojector} and isomorphisms~\eqref{supp:eq:sectorisometry} to define a channel from $\mathcal H_{n,k}$ to $\mathcal H_{n,\ell}$ by
\begin{equation}\label{supp:eq:reductiondefinition}
 \cR_{k\to\ell}(\rho_k)
 \coloneqq\mathcal V_{n,\ell}\,
 \Tr_{\ell+1,\ldots,k}\!\left[
 \mathcal V_{n,k}^\dagger\rho_k\mathcal V_{n,k}\right]
 \mathcal V_{n,\ell}^\dagger,
\end{equation}
where the input state $\rho_k$ satisfies $\rho_k=\Pi_{n,k}\rho_k\Pi_{n,k}$.
The reduced state is supported on $\operatorname{Sym}^{\ell}(\mathbb C^n)$: every permutation of the retained slots acts as the identity on a fully symmetric input vector, and this support property passes to mixtures and partial traces. Thus the two isomorphisms in \eqref{supp:eq:reductiondefinition} have the stated domains. Isometric changes of description and partial trace are completely positive and trace preserving, so their composition is a channel. At $\ell=0$ it outputs vacuum. This channel reduces the number of particles from $k$ to $\ell$; it does \emph{not} discard $k-\ell$ of the $n$ optical modes.

\begin{proposition}[Pure loss as symmetric-particle reduction]\label{supp:prop:lossdecomposition}
Let $n\ge1$, $k\in\mathbb N_0$, and $0\le\eta\le1$. Let $\cL_\eta$ be the pure-loss channel in~\eqref{supp:eq:elementarychar}, and let $\rho_k$ be a density operator supported on $\mathcal H_{n,k}$ in~\eqref{supp:eq:sectorprojector}. With $\cR_{k\to\ell}$ defined in~\eqref{supp:eq:reductiondefinition},
\begin{equation}\label{supp:eq:lossdecomp}
 \cL_\eta^{\otimes n}(\rho_k)
 =\bigoplus_{\ell=0}^k b_{k,\ell}\,\cR_{k\to\ell}(\rho_k),\qquad
 b_{k,\ell}\coloneqq\binom k\ell\eta^\ell(1-\eta)^{k-\ell}.
\end{equation}
The weights are interpreted continuously at $\eta=0,1$. The probability of retaining $\ell$ photons is $b_{k,\ell}$, independently of $\rho_k$; whenever it is positive, the conditional output is $\cR_{k\to\ell}(\rho_k)$.
\end{proposition}
\begin{proof}
We verify both the probability and the conditional channel. The vacuum beam-splitter dilation acts on a Fock basis vector as
\begin{equation}\label{supp:eq:lossdilation}
 \ket{\mathbf m}_A\ket{\mathbf0}_E\longmapsto
 \sum_{\substack{\mathbf r\in\mathbb N_0^n\\0\le r_i\le m_i\ (1\le i\le n)}}
 \left(\prod_{i=1}^n\binom{m_i}{r_i}\right)^{1/2}
 \eta^{(k-|\mathbf r|)/2}(1-\eta)^{|\mathbf r|/2}
 \ket{\mathbf m-\mathbf r}_B\ket{\mathbf r}_E.
\end{equation}
Each $r_i$ counts photons lost from mode $i$; a fixed convention for beam-splitter phases has been absorbed into the environment basis. Tracing the environment removes cross terms with different $\mathbf r$. Conditional on $|\mathbf r|=k-\ell$, the normalized Kraus operators are
\begin{equation}\label{supp:eq:losskraus}
 L_{\mathbf r}\ket{\mathbf m}
 \coloneqq\left(\frac{\prod_{i=1}^n\binom{m_i}{r_i}}{\binom k{k-\ell}}\right)^{1/2}
 \ket{\mathbf m-\mathbf r},\qquad \mathbf r\in\mathcal I_{n,k-\ell},
\end{equation}
where the vector is zero if some $r_i>m_i$. To check normalization, apply the binomial theorem to each factor and compare the coefficients of $z^{k-\ell}$ in
\begin{equation}\label{supp:eq:Vandermonde}
 \prod_{i=1}^n(1+z)^{m_i}=(1+z)^k.
\end{equation}
Indeed, expanding the product gives
\begin{equation}\label{supp:eq:Vandermondeexpansion}
 \prod_{i=1}^n\left(\sum_{r_i=0}^{m_i}\binom{m_i}{r_i}z^{r_i}\right)
 =\sum_{q=0}^{k}\left(\sum_{\substack{0\le r_i\le m_i\ (1\le i\le n)\\\sum_{i=1}^n r_i=q}}
                  \prod_{i=1}^n\binom{m_i}{r_i}\right)z^q.
\end{equation}
The coefficient with $q=k-\ell$ must equal $\binom{k}{k-\ell}$ from the binomial expansion of $(1+z)^k$. Thus $\sum_{\mathbf r\in\mathcal I_{n,k-\ell}}\prod_{i=1}^n\binom{m_i}{r_i}=\binom{k}{k-\ell}$, where a binomial coefficient is zero when its lower argument exceeds the upper one. Since $L_{\mathbf r}^\dagger L_{\mathbf r}$ is diagonal in the Fock basis, this proves
$\sum_{\mathbf r\in\mathcal I_{n,k-\ell}}L_{\mathbf r}^\dagger L_{\mathbf r}=I_{\mathcal H_{n,k}}$.
The corresponding unnormalized Kraus operators in \eqref{supp:eq:lossdilation} are exactly $\sqrt{b_{k,\ell}}L_{\mathbf r}$.

It remains to identify this channel with \eqref{supp:eq:reductiondefinition}, including on off-diagonal operators. A symmetric occupation vector splits between $\ell$ retained and $k-\ell$ discarded particle slots as
\begin{equation}\label{supp:eq:particlesplit}
 \ket{\mathbf m}_{\mathrm{sym}}
 =\sum_{\substack{\mathbf r\in\mathcal I_{n,k-\ell}\\\mathbf r\le\mathbf m}}
 \left(\frac{\prod_{i=1}^n\binom{m_i}{r_i}}{\binom k{k-\ell}}\right)^{1/2}
 \ket{\mathbf m-\mathbf r}_{\mathrm{sym}}\otimes\ket{\mathbf r}_{\mathrm{sym}}.
\end{equation}
The squared coefficient counts the fraction of all arrangements in which the discarded group has occupation $\mathbf r$. Normalization is \eqref{supp:eq:Vandermonde}. Taking the partial trace of $\ket{\mathbf m}_{\mathrm{sym}}\bra{\mathbf m'}_{\mathrm{sym}}$ in \eqref{supp:eq:particlesplit} retains exactly equal discarded occupations on both sides, with the product of the two coefficients in \eqref{supp:eq:losskraus}. This is the Kraus channel, by linearity. Because this conditional channel preserves trace, the trace of the $\ell$-photon output block is exactly $b_{k,\ell}$ from~\eqref{supp:eq:lossdecomp}, independently of the input state within $\mathcal H_{n,k}$. This separates the random number of survivors from the quantum state they carry.
\end{proof}

For the passively distributed Fock state \(|u;k\rangle\), the conditional loss channel takes a particularly simple form:
\begin{equation}\label{supp:eq:reducedcoherent}
 \cR_{k\to\ell}(\kb{u;k})=\kb{u;\ell},
\end{equation}
because tracing $k-\ell$ slots of $\kb u^{\otimes k}$ leaves $\kb u^{\otimes\ell}$. This is the first reason these signals are useful: conditioned on the number of photons lost, their direction $u$ is preserved.

\subsection{Conditional amplification as symmetric cloning}\label{supp:subsec:conditionalamplification}
We next identify the conditional amplifier with a symmetric cloning channel. This supplies the second component of Theorem~\ref{supp:thm:channeldecomposition} and the input to the majorization argument in Section~\ref{supp:sec:maj}. We define the cloning channel, then prove the amplifier decomposition and its normalization.
We use $j$ for a fixed output-sector photon number, consistently with the fixed input and intermediate counts $k$ and $\ell$. Upper-case $J_k$ in~\eqref{supp:eq:Jrepresentation} will instead denote a random photon count.
For $n\ge1$ and integers $0\le\ell\le j$, the symmetric cloning channel \cite{Werner1998,Scarani2005} acts on states $\sigma_\ell$ supported on $\mathcal H_{n,\ell}$. Using~\eqref{supp:eq:sectorisometry}, it is defined as
\begin{equation}\label{supp:eq:cloning}
 \cC_{\ell\to j}(\sigma_\ell)
 \coloneqq\frac{d_{n,\ell}}{d_{n,j}}\,
 \mathcal V_{n,j}P_{\mathrm{sym}}^{(n,j)}
 \left[\left(\mathcal V_{n,\ell}^\dagger\sigma_\ell\mathcal V_{n,\ell}\right)
       \otimes I^{\otimes(j-\ell)}\right]
 P_{\mathrm{sym}}^{(n,j)}\mathcal V_{n,j}^\dagger.
\end{equation}
Here the isomorphisms are those in \eqref{supp:eq:sectorisometry}, extended to be zero on the orthogonal complements when necessary. The factors $I$ act on $\mathbb C^n$, not on optical modes. Thus the middle expression is a particle-space operator, i.e., it acts on \((\mathbb C^n)^{\otimes j}\) and is supported on \(\operatorname{Sym}^j(\mathbb C^n)\). The outer isomorphism returns it to the optical \(j\)-photon sector \(\mathcal H_{n,j}\). 
When computing particle-space matrix elements below, we omit these outer isomorphisms and work directly with the symmetric occupation basis because the corresponding Fock basis has already been identified through \eqref{supp:eq:sectorisometry}. This channel increases the number of particle slots from $\ell$ to $j$ without creating perfect copies of an unknown state.

\begin{proposition}[Amplification as symmetric cloning]\label{supp:prop:amplifierdecomposition}
Let $n\ge1$, $\ell\in\mathbb N_0$, and $1\le G<\infty$. Let $\cA_G$ be the quantum-limited amplifier in~\eqref{supp:eq:elementarychar}, and let $\sigma_\ell$ be a density operator supported on $\mathcal H_{n,\ell}$ in~\eqref{supp:eq:sectorprojector}. For the cloning channels~\eqref{supp:eq:cloning},
\begin{equation}\label{supp:eq:ampdecomp}
 \cA_G^{\otimes n}(\sigma_\ell)
 =\bigoplus_{j=\ell}^\infty a_{\ell,j}\,\cC_{\ell\to j}(\sigma_\ell),\qquad
 a_{\ell,j}\coloneqq\binom{j+n-1}{j-\ell}\frac{(G-1)^{j-\ell}}{G^{j+n}}.
\end{equation}
The sum converges in trace norm. Its weights sum to one and are independent of $\sigma_\ell$. Whenever $a_{\ell,j}>0$, the conditional output at photon number $j$ is $\cC_{\ell\to j}(\sigma_\ell)$. At $G=1$, set $a_{\ell,j}\coloneqq\ind_{j=\ell}$.
\end{proposition}
\begin{proof}
The canonical amplifier couples the input to a vacuum environment by two-mode squeezing. The number-state expansion below is derived in Appendix~A of Nair, Tham, and Gu \cite{NairThamGu2022}. With squeezing parameter $r_{\mathrm{sq}}\ge0$ and $G\coloneqq\cosh^2 r_{\mathrm{sq}}$, its action on a number input has the expansion
\begin{equation}\label{supp:eq:amplifierdilation}
 \ket m_A\ket0_E\longmapsto
 \sum_{s=0}^{\infty}\sqrt{\binom{m+s}{s}}
 \frac{(G-1)^{s/2}}{G^{(m+s+1)/2}}\ket{m+s}_B\ket s_E.
\end{equation}
One obtains this standard dilation by normally ordering the two-mode squeezing unitary: the creation factor $\exp[(\tanh r_{\mathrm{sq}})a^\dagger e^\dagger]$ acts on $(\cosh r_{\mathrm{sq}})^{-(m+1)}\ket{m,0}$. Its $s$th term has coefficient
$(\tanh r_{\mathrm{sq}})^s\sqrt{(m+s)!s!/m!}/s!$.
Using $\tanh r_{\mathrm{sq}}=\sqrt{(G-1)/G}$ gives \eqref{supp:eq:amplifierdilation}; the annihilation factor acts trivially on the vacuum environment. This is the usual vacuum-dilation representation of a quantum-limited amplifier \cite{Serafini2017}.

For $n$ modes and input occupation $\mathbf m\in\mathcal I_{n,\ell}$, multiply the $n$ amplitudes in \eqref{supp:eq:amplifierdilation}. An environment occupation $\mathbf s$ with $|\mathbf s|=j-\ell$ contributes
\begin{equation}\label{supp:eq:ampunconditional}
 \left(\prod_{i=1}^n\binom{m_i+s_i}{s_i}\right)^{1/2}
 \frac{(G-1)^{(j-\ell)/2}}{G^{(j+n)/2}}\ket{\mathbf m+\mathbf s}_B\ket{\mathbf s}_E.
\end{equation}
A direct Fock-space verification uses Kraus operators indexed by $\mathbf s$ with $|\mathbf s|=j-\ell$:
\begin{equation}\label{supp:eq:clonekraus}
 A_{\mathbf s}\ket{\mathbf m}
 \coloneqq\left(\frac{\prod_{i=1}^n\binom{m_i+s_i}{s_i}}{\binom{j+n-1}{j-\ell}}\right)^{1/2}\ket{\mathbf m+\mathbf s}.
\end{equation}
To check that the Kraus operators~\eqref{supp:eq:clonekraus} preserve trace, use the negative-binomial series in each mode:
\begin{equation}\label{supp:eq:clonenormalizationseries}
 \prod_{i=1}^n\sum_{s_i=0}^\infty\binom{m_i+s_i}{s_i}z^{s_i}
 =(1-z)^{-\ell-n}
\end{equation}
The coefficient of $z^{j-\ell}$ in~\eqref{supp:eq:clonenormalizationseries} shows that the sum of the numerator over $|\mathbf s|=j-\ell$ is $\binom{j+n-1}{j-\ell}$. Thus the conditional channel is trace preserving. The coefficient in \eqref{supp:eq:ampunconditional} is $\sqrt{a_{\ell,j}}$ times the normalized coefficient in \eqref{supp:eq:clonekraus}, which proves the weight in \eqref{supp:eq:ampdecomp}. To verify the equality with \eqref{supp:eq:cloning} also for off-diagonal input operators, a normalized occupation vector with total occupation $j$ has the bipartite expansion
\begin{equation}
 \ket{\mathbf r}_{j}=\sum_{\substack{\mathbf m\in\mathcal I_{n,\ell}\\\mathbf m\le\mathbf r}}
 \left(\frac{\prod_{i=1}^n\binom{r_i}{m_i}}{\binom{j}{\ell}}\right)^{1/2}
 \ket{\mathbf m}_{\ell}\otimes\ket{\mathbf r-\mathbf m}_{j-\ell}.
\end{equation}
Consequently the matrix element of the projected operator $\ket{\mathbf m}\bra{\mathbf m'}\otimes I^{\otimes(j-\ell)}$ between $\ket{\mathbf m+\mathbf s}$ and $\ket{\mathbf m'+\mathbf s}$ equals
\begin{equation}
 \frac{\sqrt{\prod_{i=1}^n\binom{m_i+s_i}{s_i}\binom{m_i'+s_i}{s_i}}}{\binom{j}{\ell}}.
\end{equation}
All other matrix elements vanish unless the added occupations agree on the two sides. Since
\begin{equation}
 \frac{d_{n,\ell}}{d_{n,j}\binom{j}{\ell}}
 =\binom{j+n-1}{j-\ell}^{-1},
\end{equation}
these are the matrix elements of the Kraus channel~\eqref{supp:eq:clonekraus}. Linearity identifies it with~\eqref{supp:eq:cloning} on every input operator, proving~\eqref{supp:eq:ampdecomp}.

For $G>1$, the negative-binomial series gives
\begin{equation}\label{supp:eq:ampweightnormalization}
 \sum_{j=\ell}^{\infty}a_{\ell,j}
 =G^{-(\ell+n)}\sum_{s=0}^{\infty}
       \binom{\ell+n+s-1}{s}(1-G^{-1})^s
 =G^{-(\ell+n)}(G^{-1})^{-(\ell+n)}=1.
\end{equation}
Positivity and~\eqref{supp:eq:ampweightnormalization} imply trace-norm convergence: the trace norm of an omitted tail equals the sum of its weights. If $G=1$, the dilation has only $s=0$, and $\cC_{\ell\to\ell}$ is the identity on its input sector. This proves the stated boundary convention as well.
\end{proof}

Combining the conditional loss and amplification channels yields the following photon-sector decomposition, which is used in both the converse and achievability proofs. The following theorem preserves the output photon-number label as well as the conditional state.

\begin{theorem}[Photon-sector decomposition of the channel]\label{supp:thm:channeldecomposition}
Let $n\ge1$ and $k,j\in\mathbb N_0$. Let $\cG_{\kappa,\nu}$ be the channel~\eqref{supp:eq:GaussianWeyl}, with parameters satisfying~\eqref{supp:eq:physical}, and let $G\coloneqq\nu+1$ and $\eta\coloneqq\kappa/(\nu+1)$ as in~\eqref{supp:eq:decomposition}. For every density operator $\rho_k=\Pi_{n,k}\rho_k\Pi_{n,k}$ supported on the sector~\eqref{supp:eq:sectorprojector},
\begin{equation}\label{supp:eq:generalblock}
 \Pi_{n,j}\cG_{\kappa,\nu}^{\otimes n}(\rho_k)\Pi_{n,j}
 =\sum_{\ell=0}^{\min\{k,j\}}b_{k,\ell}a_{\ell,j}
     \cC_{\ell\to j}\bigl(\cR_{k\to\ell}(\rho_k)\bigr),
\end{equation}
where $b_{k,\ell}$ and $a_{\ell,j}$ are defined in~\eqref{supp:eq:lossdecomp} and~\eqref{supp:eq:ampdecomp}, and the conditional channels are defined in~\eqref{supp:eq:reductiondefinition} and~\eqref{supp:eq:cloning}. In particular, the probability of output photon number $j$ is
\begin{equation}\label{supp:eq:transition}
 p_{j|k}\coloneqq\sum_{\ell=0}^{\min\{k,j\}}b_{k,\ell}a_{\ell,j}
 =\Tr\!\left[\Pi_{n,j}\cG_{\kappa,\nu}^{\otimes n}(\rho_k)\right],
\end{equation}
independently of the choice of $\rho_k$ within its input sector.
\end{theorem}
\begin{proof}
Apply Proposition~\ref{supp:prop:lossdecomposition} first, as required by~\eqref{supp:eq:decomposition}. For each surviving count $\ell$, apply Proposition~\ref{supp:prop:amplifierdecomposition} to $\cR_{k\to\ell}(\rho_k)$. Projection onto output sector $j$ retains only $\ell\le j$, proving~\eqref{supp:eq:generalblock}. Each composed conditional channel has a trace-one output, so taking the trace gives~\eqref{supp:eq:transition}. Its weights depend on $n,k,j,\kappa,\nu$, not on $\rho_k$. They sum to one over $j\in\mathbb N_0$, because both constituent channels preserve trace. When $p_{j|k}>0$, dividing~\eqref{supp:eq:generalblock} by it gives the normalized conditional output.
\end{proof}
The transition probabilities~\eqref{supp:eq:transition} determine the averaged competitor state in~\eqref{supp:eq:averageoutput}. The conditional states in~\eqref{supp:eq:generalblock} permit the converse comparison in Theorem~\ref{supp:thm:sectormaj}. 

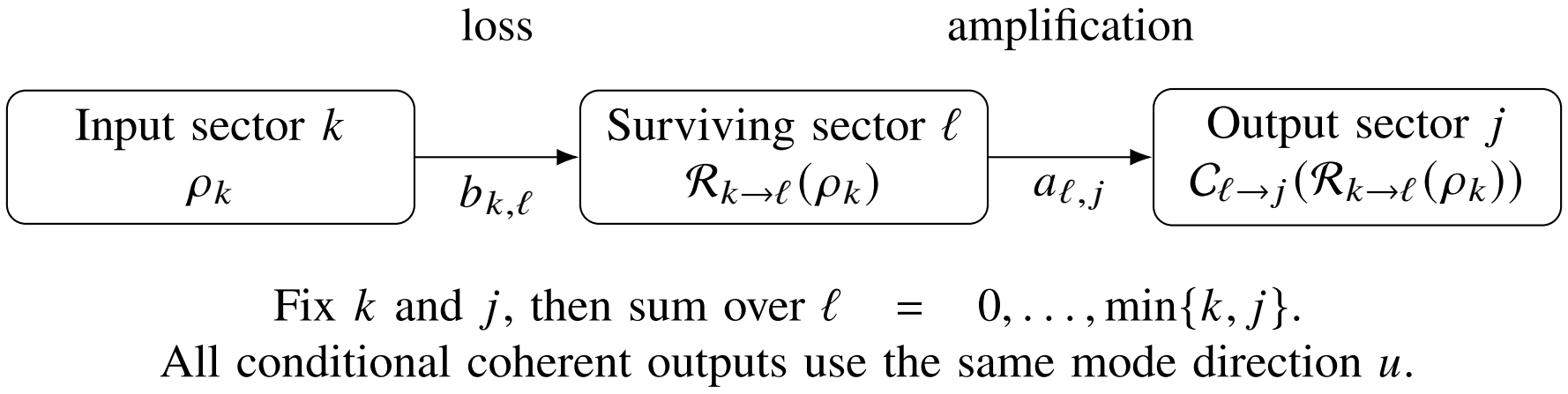
\begin{figure}[!t]
\centering
\begin{tikzpicture}[>=Latex,every node/.style={font=\small},box/.style={draw,rounded corners,align=center,text width=2.8cm,minimum height=1cm}]
\node[box] (input) at (0,0) {Input sector $k$\\$\rho_k$};
\node[box] (mid) at (4.3,0) {Surviving sector $\ell$\\$\cR_{k\to\ell}(\rho_k)$};
\node[box] (output) at (8.6,0) {Output sector $j$\\$\cC_{\ell\to j}(\cR_{k\to\ell}(\rho_k))$};
\draw[->] (input)--node[above=7mm,text height=1.5ex,text depth=.25ex]{loss}node[below]{$b_{k,\ell}$} (mid);
\draw[->] (mid)--node[above=7mm,text height=1.5ex,text depth=.25ex]{amplification}node[below]{$a_{\ell,j}$} (output);
\node[align=center,text width=12cm] at (4.3,-1.35) {Fix $k$ and $j$, then sum over $\ell=0,\ldots,\min\{k,j\}$.\\All conditional coherent outputs use the same mode direction $u$.};
\end{tikzpicture}
\caption{The photon-sector decomposition \eqref{supp:eq:generalblock}. The probabilities are independent of the particular input state inside its sector. The conditional loss channel reduces the particle number; the conditional amplifier is a universal cloning channel. The converse in Section~\ref{supp:sec:conv} will compare the spectra of these conditional amplifier outputs. Combining those comparisons requires the common eigenvalue ordering proved there; the decomposition itself does not assume majorization.}\label{supp:fig:lossamplifier}
\end{figure}

\subsection{A thermal reference and a representative signal output}\label{supp:subsec:referencepair}
Both converse and achievability will use the same pair of states: a received fixed-number signal and a thermal reference. Passive covariance reduces every signal direction to one representative while keeping the reference unchanged. This reduction is why a single likelihood distribution can be used throughout the proof. Define
\begin{equation}\label{supp:eq:omegadef}
 \omega_{n,k}\coloneqq\cG_{\kappa,\nu}^{\otimes n}
 (\kb k\otimes\kb0^{\otimes(n-1)}),\qquad
 \sigma_n\coloneqq\tau_{\kappa N+\nu}^{\otimes n}.
\end{equation}
Here $\omega_{n,k}$ is a received signal, whereas $\sigma_n$ is a common testing reference, not a codebook average. To see why one representative suffices, choose $U\in U(n)$ with first column $u$, and let $\widehat U$ be its passive optical unitary from~\eqref{supp:eq:passiveunitary}. The preparation identity~\eqref{supp:eq:passivepreparation} and covariance~\eqref{supp:eq:passivecov} give
\begin{equation}\label{supp:eq:representativerotation}
\begin{aligned}
 \cG_{\kappa,\nu}^{\otimes n}(\kb{u;k})
 &=\cG_{\kappa,\nu}^{\otimes n}
       (\widehat U\kb{k,0,\ldots,0}\widehat U^\dagger)
 =\widehat U\omega_{n,k}\widehat U^\dagger,\\
 \widehat U^\dagger\cG_{\kappa,\nu}^{\otimes n}(\kb{u;k})\widehat U
 &=\omega_{n,k}.
\end{aligned}
\end{equation}
Thus a passive interferometer at the output rotates the signal from direction $u$ into the first mode. This rotation is used for analysis separately for each candidate message; the decoding receiver is not assumed to know $u$ in advance.

The thermal state is unchanged by that rotation. Indeed, for $x>0$, the product thermal state in~\eqref{supp:eq:coherentthermal} can be written as a function of total photon number:
\begin{equation}\label{supp:eq:passivethermal}
 \tau_x^{\otimes n}=(x+1)^{-n}2^{-\beta_x\widehat N_n},\qquad
 \widehat U\tau_x^{\otimes n}\widehat U^\dagger=\tau_x^{\otimes n},
 \qquad
 \sigma_n\Pi_{n,j}=s_{n,j}\Pi_{n,j},\quad
 s_{n,j}\coloneqq\frac{(\kappa N+\nu)^j}{(\kappa N+\nu+1)^{n+j}}.
\end{equation}
The middle identity follows because passive interferometers conserve $\widehat N_n$; the vacuum case $x=0$ follows separately from~\eqref{supp:eq:passiveunitary}. Substituting the thermal characteristic function~\eqref{supp:eq:statecharacteristics} with $x=N$ into~\eqref{supp:eq:GaussianWeyl} gives $\cG_{\kappa,\nu}(\tau_N)=\tau_{\kappa N+\nu}$, so $\sigma_n$ is the output of the product thermal input.

Equations~\eqref{supp:eq:representativerotation}--\eqref{supp:eq:passivethermal} rotate the received state without changing the reference. They justify the common likelihood in~\eqref{supp:eq:likelihood}, the direction-independent binary cost in~\eqref{supp:eq:conditionalPGM}, and the replacement of a direction-$u$ output by $\omega_{n,k}$ in the converse comparison~\eqref{supp:eq:hockeymajor}. The last identity in~\eqref{supp:eq:passivethermal} is essential for that comparison: within each photon sector, subtracting a multiple of $\sigma_n$ subtracts the same scalar from every eigenvalue. It does not imply that $\sigma_n$ commutes with outputs having coherence between distinct photon sectors.
\subsection{The common likelihood: purpose and notation}\label{supp:sec:spectrum}
The reference pair~\eqref{supp:eq:omegadef} is diagonal in the Fock basis, so its likelihood can be analyzed by classical probability even though outputs for distinct messages need not commute. We derive the count distribution~\eqref{supp:eq:pgf}, the likelihood~\eqref{supp:eq:likelihood}, and its quantitative bounds~\eqref{supp:eq:quantitativecentral}--\eqref{supp:eq:quantitativeglobal}. Section~\ref{supp:sec:conv} then justifies this comparison for arbitrary codewords, and Section~\ref{supp:sec:ach} constructs codes using the signals $\ket{u;k}$.
\subsubsection{Exact photon-count representation}\label{supp:subsubsec:countrepresentation}
To calculate the likelihood of the reference pair~\eqref{supp:eq:omegadef}, we first determine the photon-number statistics of the first mode of \(\omega_{n,k}\). We obtain the explicit mass function $q_k$, derive its probability generating function, and express the count as an independent sum. The last representation supplies the moments required by Lemma~\ref{supp:lem:CLT}.
The one-mode output photon probability mass function is defined as
\begin{equation}\label{supp:eq:explicitq}
 \begin{aligned}
 q_k(j)&\coloneqq\bra j\cG_{\kappa,\nu}(\kb k)\ket j\\
 &=\sum_{\ell=0}^{\min\{k,j\}}
   \binom{k}{\ell}\eta^\ell(1-\eta)^{k-\ell}
   \binom{j}{\ell}\frac{(G-1)^{j-\ell}}{G^{j+1}},
       \qquad j\in\mathbb N_0.
 \end{aligned}
\end{equation}
This is the $n=1$ specialization of Theorem~\ref{supp:thm:channeldecomposition}, with $G=\nu+1$ and $\eta=\kappa/(\nu+1)$ from~\eqref{supp:eq:decomposition}: loss leaves $\ell$ photons, and amplification adds $j-\ell$. For an $n$-mode block, $q_k(j)$ describes only the first output mode of $\omega_{n,k}$; it is different from the total-output-count probability $p_{j|k}$ in~\eqref{supp:eq:transition}. The formula \eqref{supp:eq:explicitq} uses the weights in~\eqref{supp:eq:lossdecomp} and~\eqref{supp:eq:ampdecomp}. When $G=1$, interpret the amplifier factor as $\ind_{j=\ell}$, giving the binomial distribution of pure loss without an ambiguous zero power.

For $\nu>0$ and $|z|\le1$, its probability generating function~\eqref{supp:eq:PGFdefinition} is
\begin{equation}\label{supp:eq:pgf}
 \sum_{j=0}^\infty q_k(j)z^j
 =\frac1{1+\nu(1-z)}
  \left(\frac{1+(\nu-\kappa)(1-z)}{1+\nu(1-z)}\right)^k.
\end{equation}
To derive it, let $L\sim\Bin(k,\eta)$ count the photons surviving the initial loss. Conditional on $L=\ell$, let $T$ count the photons added by amplification, so the total one-mode output count is $J=\ell+T$. Equation~\eqref{supp:eq:ampdecomp}, with $n=1$ and $j=\ell+t$, gives
\begin{equation}\label{supp:eq:conditionaladdedcount}
 \Prb\{T=t\mid L=\ell\}
 =\binom{\ell+t}{t}G^{-(\ell+1)}(1-G^{-1})^t,
 \qquad t\in\mathbb N_0.
\end{equation}
The binomial-series identity $\sum_{t=0}^{\infty}\binom{\ell+t}{t}y^t=(1-y)^{-(\ell+1)}$, for $|y|<1$, yields
\begin{equation}\label{supp:eq:conditionalcountPGF}
 \begin{aligned}
 \E[z^J\mid L=\ell]
 &=\frac{z^\ell}{G^{\ell+1}}\sum_{t=0}^{\infty}
       \binom{\ell+t}{t}\bigl[(1-G^{-1})z\bigr]^t\\
 &=\frac{z^\ell}{[G-(G-1)z]^{\ell+1}}.
 \end{aligned}
\end{equation}
Here $|(1-G^{-1})z|<1$ on the stated domain. Averaging over the surviving count and applying the binomial theorem gives
\begin{equation}\label{supp:eq:unconditionalcountPGF}
 \begin{aligned}
 \E[z^J]
 &=\sum_{\ell=0}^k\binom{k}{\ell}\eta^\ell(1-\eta)^{k-\ell}
       \frac{z^\ell}{[G-(G-1)z]^{\ell+1}}\\
 &=\frac1{G-(G-1)z}
       \left(1-\eta+\frac{\eta z}{G-(G-1)z}\right)^k\\
 &=\frac1{1+\nu(1-z)}
       \left(1-\frac{\kappa(1-z)}{1+\nu(1-z)}\right)^k.
 \end{aligned}
\end{equation}
For the last equality, use $G-(G-1)z=1+\nu(1-z)$ and
$\eta[G-(G-1)z-z]=\eta G(1-z)=\kappa(1-z)$.
Writing the last parenthesis over its common denominator proves~\eqref{supp:eq:pgf}.

The factorization in~\eqref{supp:eq:pgf} also gives an independent-sum representation. A product of probability generating functions corresponds to a sum of independent counts, and equality of their coefficients identifies the distribution. Define
\begin{equation}\label{supp:eq:Jrepresentation}
 J_k\coloneqq G_0+\sum_{i=1}^k Z_i,
\end{equation}
where all the random variables are independent, $G_0$ has the geometric distribution on $\{0,1,\ldots\}$ with mean $\nu$, and $Z_i$ is zero with probability $1-\eta$ and otherwise is a positive geometric variable with mean $G=\nu+1$. Explicitly, $\Prb\{G_0=j\}=\nu^j/(\nu+1)^{j+1}$ for $j\ge0$ and $\Prb\{Z_i=t\}=\eta G^{-1}(1-G^{-1})^{t-1}$ for integers $t\ge1$, with $\Prb\{Z_i=0\}=1-\eta$. The generating function of $Z_i$ is the parenthesized factor in~\eqref{supp:eq:pgf}. This independent-sum description reproduces the photon-count distribution; it does not label or track distinguishable photons through the physical channel. Consequently,
\begin{equation}\label{supp:eq:Zmoments}
\begin{aligned}
 \E Z_i&=\eta G=\kappa,\qquad
 \Var(Z_i)=\kappa(2\nu+1)-\kappa^2=\kappa(2\nu+1-\kappa),\\
 \E G_0&=\nu,\qquad \Var(G_0)=\nu(\nu+1).
\end{aligned}
\end{equation}
For the positive geometric count, the mean and variance are $G$ and $G(G-1)$, so its second moment is $G(G-1)+G^2=G(2G-1)$. Including the zero outcome gives $\E Z_i^2=\eta G(2G-1)=\kappa(2\nu+1)$; subtracting $(\E Z_i)^2=\kappa^2$ proves the variance in~\eqref{supp:eq:Zmoments}. Independence in~\eqref{supp:eq:Jrepresentation} therefore gives
\begin{equation}\label{supp:eq:Jmoments}
 \E J_k=\kappa k+\nu,\qquad \Var(J_k)=\kappa(2\nu+1-\kappa)k+\nu(\nu+1).
\end{equation}
The geometric tails imply finite third absolute moments: for each fixed $0\le a<1$, the series $\sum_{j=0}^{\infty}j^3a^j$ converges. These are the moments required by the Berry--Esseen estimate~\eqref{supp:eq:BE} in Step~1 of Lemma~\ref{supp:lem:CLT}, which proves~\eqref{supp:eq:quantitativecentral}--\eqref{supp:eq:quantitativeglobal}. For $\nu=0$, the representation reduces to $J_k\sim\Bin(k,\kappa)$. We have thus obtained the first-mode probabilities and moments; the remaining output modes are thermal, so the full eigenvalue distribution can now be written explicitly.

\subsubsection{The likelihood random variable}\label{supp:subsubsec:likelihood}
We now turn the count distribution~\eqref{supp:eq:explicitq} into the information variable used by both converse and achievability. The common eigenbasis of the states in~\eqref{supp:eq:omegadef} lets us calculate an ordinary log-likelihood, then separate its linear count fluctuation from a smaller self-information correction.
For $\nu>0$, the representative output in~\eqref{supp:eq:omegadef} has the diagonal form
\begin{equation}\label{supp:eq:representativediagonal}
 \omega_{n,k}=\left(\sum_{j=0}^{\infty}q_k(j)\kb j\right)
                  \otimes\tau_\nu^{\otimes(n-1)}.
\end{equation}
It commutes with the thermal reference $\sigma_n$ defined in~\eqref{supp:eq:omegadef}, since both are diagonal in the Fock basis. Index that basis by $\mathbf x=(x_1,\ldots,x_n)\in\mathbb N_0^n$, and define $r_\perp(\mathbf x)\coloneqq\sum_{i=2}^n x_i$, with the empty sum equal to zero for $n=1$. Their eigenvalues are
\begin{equation}\label{supp:eq:likelihoodeigenvalues}
\begin{aligned}
 w_{\mathbf x}&\coloneqq\bra{\mathbf x}\omega_{n,k}\ket{\mathbf x}
 =q_k(x_1)(\nu+1)^{-(n-1)}
       \left(\frac{\nu}{\nu+1}\right)^{r_\perp(\mathbf x)},\\
 s_{\mathbf x}&\coloneqq\bra{\mathbf x}\sigma_n\ket{\mathbf x}
 =(\kappa N+\nu+1)^{-n}
       \left(\frac{\kappa N+\nu}{\kappa N+\nu+1}\right)^{x_1+r_\perp(\mathbf x)}.
\end{aligned}
\end{equation}
The numbers $(w_{\mathbf x})_{\mathbf x\in\mathbb N_0^n}$ form a probability distribution. Sample a random occupation vector $\mathbf X \in\mathbb N_0^n$ from that distribution and define
\begin{equation}\label{supp:eq:loglikelihooddefinition}
 L_{n,k}(\mathbf x)\coloneqq\log_2\frac{w_{\mathbf x}}{s_{\mathbf x}}
 \quad(w_{\mathbf x}>0),\qquad
 J_k\coloneqq X_1,\qquad R_n\coloneqq\sum_{i=2}^n X_i.
\end{equation}
Here $J_k=X_1$ has the same distribution $q_k$ as the independent-sum count in~\eqref{supp:eq:Jrepresentation}; we use that representation when calculating its moments. The remaining $n-1$ counts are independent geometric variables of mean $\nu$, independent of $J_k$. Thus $R_n$ is the random total count in the other modes; $r_\perp(\mathbf x)$ is its value on a specified occupation vector $\mathbf x$. 

Taking logarithms in~\eqref{supp:eq:likelihoodeigenvalues}, with the thermal coefficient $\beta_x$ from~\eqref{supp:eq:capacitydefs} and $\log_2[\nu/(\nu+1)]=-\beta_\nu$, gives
\begin{equation}\label{supp:eq:likelihoodlogs}
\begin{aligned}
 \log_2 w_{\mathbf x}
 &=\log_2q_k(x_1)-(n-1)\log_2(\nu+1)-\beta_\nu r_\perp(\mathbf x),\\
 \log_2 s_{\mathbf x}
 &=-n\log_2(\kappa N+\nu+1)
   -\beta_{\kappa N+\nu}\bigl(x_1+r_\perp(\mathbf x)\bigr).
\end{aligned}
\end{equation}
Subtracting the second line from the first and sampling $\mathbf x=\mathbf X$ proves
\begin{equation}\label{supp:eq:likelihood}
\begin{aligned}
 L_{n,k}={}&n\log_2(\kappa N+\nu+1)-(n-1)\log_2(\nu+1)\\
 &+\beta_{\kappa N+\nu}J_k+(\beta_{\kappa N+\nu}-\beta_\nu)R_n
   +\log_2q_k(J_k).
\end{aligned}
\end{equation}
The probability in~\eqref{supp:eq:likelihood} is sampled under $\omega_{n,k}$; commutativity is needed only for this reference pair, not for different messages.

Define the centered \emph{linear count term} $Y_{n,k}$, using $\E J_k=\kappa k+\nu$ from~\eqref{supp:eq:Jmoments} and $\E R_n=(n-1)\nu$:
\begin{equation}\label{supp:eq:centeredY}
 Y_{n,k}\coloneqq\beta_{\kappa N+\nu}(J_k-\kappa k-\nu)
 +(\beta_{\kappa N+\nu}-\beta_\nu)(R_n-(n-1)\nu).
\end{equation}
Thus $\E Y_{n,k}=0$. However, $Y_{n,k}$ is \emph{not} the full centered likelihood: $L_{n,k}$ also contains the random term $\log_2q_k(J_k)$. After establishing integrability below, equation~\eqref{supp:eq:fullcenteredlikelihood} gives the exact relation to $L_{n,k}-\E L_{n,k}$. Keeping the independent-sum term $Y_{n,k}$ separate is what allows the Berry--Esseen estimate~\eqref{supp:eq:BE} to be applied.

For clarity, the deterministic terms in \eqref{supp:eq:likelihood} have the following value before the $\log_2 q_k(J_k)$ correction is included:
\begin{equation}\label{supp:eq:centeringalgebra}
\begin{aligned}
 &n\log_2(\kappa N+\nu+1)-(n-1)\log_2(\nu+1)
   +\beta_{\kappa N+\nu}(\kappa k+\nu)
   +(\beta_{\kappa N+\nu}-\beta_\nu)(n-1)\nu\\
 &=n\left[\log_2(\kappa N+\nu+1)
       +(\kappa N+\nu)\beta_{\kappa N+\nu}\right]
   -(n-1)\left[\log_2(\nu+1)+\nu\beta_\nu\right]
   +\kappa\beta_{\kappa N+\nu}(k-nN)\\
 &=nC(N)+\lambda(k-nN)+g(\nu).
\end{aligned}
\end{equation}
The first equality adds and subtracts $n\kappa N\beta_{\kappa N+\nu}$; the second uses $g(x)=\log_2(x+1)+x\beta_x$, $C(N)$ from~\eqref{supp:eq:capacitydefs}, and $\lambda=\kappa\beta_{\kappa N+\nu}$ from~\eqref{supp:eq:capacityslope}. Subtracting the means from the random counts therefore gives the exact identity
\begin{equation}\label{supp:eq:likelihoodcentered}
 L_{n,k}=nC(N)+\lambda(k-nN)+Y_{n,k}
 +g(\nu)+\log_2q_k(J_k).
\end{equation}
Independence of $J_k$ and $R_n$, together with $\Var(R_n)=(n-1)\nu(\nu+1)$ and~\eqref{supp:eq:Jmoments}, gives
\begin{equation}\label{supp:eq:Yvariance}
 \Var(Y_{n,k})=\beta_{\kappa N+\nu}^2[\kappa(2\nu+1-\kappa)k+\nu(\nu+1)]
 +(\beta_{\kappa N+\nu}-\beta_\nu)^2(n-1)\nu(\nu+1).
\end{equation}
For $k/n\to N$, we have that $\Var(Y_{n,k})/n \to \vph(N)$ as defined in \eqref{supp:eq:dispersion}.

For $\nu=0$ and $0<\kappa<1$, the corresponding formulas are
\begin{equation}\label{supp:eq:purelikelihood}
\begin{aligned}
 L_{n,k}&=n\log_2(\kappa N+\nu+1)+\beta_{\kappa N+\nu}J_k+\log_2q_k(J_k),\\
 Y_{n,k}&=\beta_{\kappa N+\nu}(J_k-\kappa k),
\end{aligned}
\end{equation}
with $q_k$ binomial. Equation~\eqref{supp:eq:likelihoodcentered} remains valid with $g(0)=0$, and \eqref{supp:eq:Yvariance} becomes $\beta_{\kappa N+\nu}^2\kappa(1-\kappa)k$.

\subsubsection{Controlling the logarithmic correction}\label{supp:subsubsec:logcorrection}
The decomposition~\eqref{supp:eq:likelihoodcentered} separates the independent-sum term $Y_{n,k}$ from $\log_2q_k(J_k)$. We need to justify the exact mean of $L_{n,k}$ and control this remaining random term finely enough to prove the $O(\log n)$ coding remainder in~\eqref{supp:eq:ratetheorem}. An entropy bound gives its expectation, while the tail estimate~\eqref{supp:eq:selfinformationtail} will control how much it shifts a decoding probability in Lemma~\ref{supp:lem:CLT}.
The self-information $-\log_2q_k(J_k)$ is nonnegative. Its expectation is the Shannon entropy, defined as
\begin{equation}\label{supp:eq:Shannoncountentropy}
 H(q_k)\coloneqq-\sum_{\substack{j\in\mathbb N_0\\q_k(j)>0}}q_k(j)\log_2q_k(j)
 =\E[-\log_2q_k(J_k)].
\end{equation}
For a probability distribution $q$ on $\mathbb N_0$ with finite positive mean $m$, comparison with the geometric distribution $p_m(j)\coloneqq(m+1)^{-1}[m/(m+1)]^j$ gives
\begin{equation}\label{supp:eq:entropycrosscalculation}
\begin{aligned}
 -\sum_{j=0}^\infty q(j)\log_2p_m(j)
 &=\log_2(m+1)+m\log_2(1+1/m)=g(m),\\
 0\le D(q\Vert p_m)&=g(m)-H(q).
\end{aligned}
\end{equation}
Finiteness of $H(q)$ follows independently from~\eqref{supp:eq:selfinformationsecondmoment} below, so the relative-entropy calculation does not assume the entropy bound it proves. If $m=0$, the distribution is concentrated at zero and its entropy is zero. Since $m\log_2(1+1/m)\le\log_2 e$, applying~\eqref{supp:eq:entropycrosscalculation} with $m=\kappa k+\nu$ gives
\begin{equation}\label{supp:eq:entropycorrection}
 0\le H(q_k)\le g(\kappa k+\nu)
 \le\log_2(\kappa k+\nu+1)+\log_2 e=O(\log n)
 \quad(k=O(n)).
\end{equation}

To obtain the $O(\log n)$ code-size remainder in~\eqref{supp:eq:ratetheorem}, we need a tail estimate for $-\log_2q_k(J_k)$ in addition to its expectation bound~\eqref{supp:eq:entropycorrection}. Let $X$ be nonnegative integer valued with probability mass function $q$ and finite mean $m$. Fix $t\ge0$ and split the event $-\log_2q(X)>t$ at $X=2^{t/2}$. A cutoff $A$ would give a Markov term $m/A$ and at most $(A+1)2^{-t}$ from small-probability outcomes. Taking $A=2^{t/2}$ makes both decay with the same exponential scale. On the complementary event there are at most $\lfloor2^{t/2}\rfloor+1$ possible outcomes, each having probability smaller than $2^{-t}$. Markov's inequality bounds the first event; counting the second gives
\begin{equation}\label{supp:eq:selfinformationtail}
\begin{aligned}
 \Prb\{-\log_2q(X)>t\}
 &\le\Prb\{X>2^{t/2}\}
       +\sum_{j=0}^{\lfloor2^{t/2}\rfloor}q(j)\ind_{q(j)<2^{-t}}\\
 &\le m2^{-t/2}+(2^{t/2}+1)2^{-t}
 \le(m+2)2^{-t/2}.
\end{aligned}
\end{equation}
Zero-probability outcomes never occur and contribute zero to the sum. For the final inequality, use $2^{-t}\le2^{-t/2}$ for $t\ge0$. No special shape of $q$ is assumed.

To integrate the tail bound~\eqref{supp:eq:selfinformationtail}, define $I_q\coloneqq-\log_2q(X)$, $t_0\coloneqq2\log_2(m+2)$, and $a_0\coloneqq(\ln2)/2$. The choice of $t_0$ is the point where $(m+2)2^{-t/2}$ equals one: below it use the trivial probability bound, and above it use the decaying bound. Tonelli's theorem applied to $I_q^2=\int_0^{I_q}2t\,dt$, followed by~\eqref{supp:eq:selfinformationtail}, gives
\begin{equation}\label{supp:eq:selfinformationsecondmoment}
\begin{aligned}
 \E[I_q^2]
 &=\int_0^\infty2t\Prb\{I_q>t\}\,dt\\
 &\le t_0^2+2\int_{t_0}^{\infty}t e^{-a_0(t-t_0)}\,dt
 =t_0^2+\frac{2t_0}{a_0}+\frac{2}{a_0^2}
 =O\!\left(1+\log_2^2(m+2)\right).
\end{aligned}
\end{equation}
The estimate~\eqref{supp:eq:selfinformationsecondmoment} holds for any finite mean $m$. In the coding application we assume $k=k_n=O(n)$, with $\kappa$ and $\nu$ fixed, so $m=\kappa k+\nu=O(n)$. Under this growth condition it gives $\E[(-\log_2q_k(J_k))^2]=O(\log^2 n)$. The exact likelihood identities below do not require $k=O(n)$; their asymptotic bounds do.

We can now calculate the mean of the likelihood $L_{n,k}$. Taking expectations in~\eqref{supp:eq:likelihoodcentered}, using $\E Y_{n,k}=0$ and $\E\log_2q_k(J_k)=-H(q_k)$, gives
\begin{equation}\label{supp:eq:likelihoodmoments}
\begin{aligned}
 \mu_{n,k}\coloneqq\E L_{n,k}
 &=\sum_{\mathbf x:w_{\mathbf x}>0}w_{\mathbf x}
      \log_2\frac{w_{\mathbf x}}{s_{\mathbf x}}
 =D(\omega_{n,k}\Vert\sigma_n)\\
 &=nC(N)+\lambda(k-nN)+g(\nu)-H(q_k),\\
 \frac1n\Var(L_{n,k})&\longrightarrow\vph(N)
 \qquad(k/n\to N).
\end{aligned}
\end{equation}
The relative-entropy identity uses the common eigenbasis and~\eqref{supp:eq:relativeentropy}; the distributions $w_{\mathbf x}$ and $s_{\mathbf x}$ are those in~\eqref{supp:eq:likelihoodeigenvalues}.

To justify the variance assertion in \eqref{supp:eq:likelihoodmoments} and distinguish the two centerings, define
\begin{equation}\label{supp:eq:fullcenteredlikelihood}
 Q_{n,k}\coloneqq\log_2q_k(J_k)+H(q_k),\qquad
 L_{n,k}-\mu_{n,k}=Y_{n,k}+Q_{n,k},\qquad
 \E Q_{n,k}=0.
\end{equation}
The correction $Q_{n,k}$ is generally correlated with $Y_{n,k}$, since both depend on $J_k$. For $k=O(n)$, Equation~\eqref{supp:eq:selfinformationsecondmoment} gives $\Var(Q_{n,k})=O(\log^2 n)$ and~\eqref{supp:eq:Yvariance} gives $\Var(Y_{n,k})=O(n)$. Cauchy--Schwarz therefore gives
\begin{equation}\label{supp:eq:varianceperturbation}
 \left|\Var(L_{n,k})-\Var(Y_{n,k})\right|
 \le\Var(Q_{n,k})+2\sqrt{\Var(Y_{n,k})\Var(Q_{n,k})}
 =O(\sqrt n\log n+\log^2 n).
\end{equation}
Dividing by $n$ and using~\eqref{supp:eq:Yvariance} obtains the last line of~\eqref{supp:eq:likelihoodmoments}. Lemma~\ref{supp:lem:CLT} uses the stronger tail estimate~\eqref{supp:eq:selfinformationtail} to bound decoding probabilities at the precision required for~\eqref{supp:eq:ratetheorem}; convergence of the variance alone is insufficient.

\subsubsection{A quantitative normal approximation at the coding threshold}\label{supp:sec:quantitativeCLT}
We now compare the exact likelihood probabilities with a Gaussian to the accuracy needed for both conclusions of Theorem~\ref{supp:thm:main}. An $O((\log n)/\sqrt n)$ probability error becomes an $O(\log n)$ change in the number of bits when the scalar error function has a positive local slope. We first retain the actual variance of $Y_{n,k}$ in~\eqref{supp:eq:Yvariance}, control the correction in~\eqref{supp:eq:likelihoodcentered}, and only then replace that variance at the moving coding threshold. Gaussian tail decay makes this last replacement sharper than an approximation uniform over all thresholds. The two-sided estimate is used for the constructed code; the global one-sided estimate is used for arbitrary codewords.

The cumulative distribution function $F_{n,k}$ and its Gaussian reference are defined as functions of the same threshold $t$, measured in bits:
\begin{equation}\label{supp:eq:thresholdCDF}
\begin{aligned}
 F_{n,k}(t)&\coloneqq\Prb\{L_{n,k}\le t\},\\
 \widehat F_{n,k}(t)&\coloneqq
 \Phi\!\left(\frac{t-nC(N)-\lambda(k-nN)}{\sqrt{n\vph(N)}}\right),\qquad
 t_n(r)\coloneqq nC(N)+r\sqrt n.
\end{aligned}
\end{equation}
The probability in $F_{n,k}$ is evaluated under the eigenvalue distribution $w_{\mathbf x}$ of $\omega_{n,k}$ specified in~\eqref{supp:eq:likelihoodeigenvalues}. Evaluating its Gaussian reference at the coding threshold $t_n(r)$ gives
\begin{equation}\label{supp:eq:normalizedthreshold}
 \widehat F_{n,k}(t_n(r))
 =\Phi\!\left(\frac{r\sqrt n-\lambda(k-nN)}{\sqrt{n\vph(N)}}\right)
 =\Phi\!\left(\frac{r-\lambda(k-nN)/\sqrt n}{\sqrt{\vph(N)}}\right).
\end{equation}
The reference in~\eqref{supp:eq:thresholdCDF} uses the leading center $nC(N)+\lambda(k-nN)$. Its difference from the exact mean~\eqref{supp:eq:likelihoodmoments} is $g(\nu)-H(q_k)=O(\log n)$ when $k=O(n)$, and is included in the error bound of Lemma~\ref{supp:lem:CLT}.

\begin{lemma}[Quantitative likelihood comparison]\label{supp:lem:CLT}
Fix the nondegenerate parameters $N>0$, $\kappa>0$, $\nu\ge\max\{0,\kappa-1\}$, and $(\kappa,\nu)\ne(1,0)$. Use $C(N)$, $\lambda$, and $\vph(N)$ from~\eqref{supp:eq:capacitydefs}, \eqref{supp:eq:capacityslope}, and~\eqref{supp:eq:dispersion}, and the likelihood and cumulative distributions in~\eqref{supp:eq:likelihoodcentered} and~\eqref{supp:eq:thresholdCDF}. For every fixed $R>0$, there are finite constants $B_R,n_R$ such that for all $n\ge n_R$ and $|r|\le R$,
\begin{equation}\label{supp:eq:quantitativecentral}
 \left|F_{n,k}(nC(N)+r\sqrt n)-\widehat F_{n,k}(t_n(r))\right|
 \le B_R\frac{\log_2 n}{\sqrt n}
 \quad\text{if }\frac{nN}{2}\le k\le\frac{3nN}{2},
\end{equation}
and the one-sided bound
\begin{equation}\label{supp:eq:quantitativeglobal}
 F_{n,k}(nC(N)+r\sqrt n)\ge
 \widehat F_{n,k}(t_n(r))-B_R\frac{\log_2 n}{\sqrt n}
 \quad\text{holds for every }k\in\mathbb N_0.
\end{equation}
The following standardized normal limit also holds:
\begin{equation}\label{supp:eq:uniformCLT}
 \sup_{\substack{k\in\mathbb N_0:\,|k-nN|\le n^{3/4}}}\sup_{x\in\mathbb R}
 \left|\Prb\!\left\{\frac{L_{n,k}-nC(N)-\lambda(k-nN)}{\sqrt{n\vph(N)}}\le x\right\}
 -\Phi(x)\right|\longrightarrow0.
\end{equation}
The same limit holds with $\mu_{n,k}=\E L_{n,k}$ from~\eqref{supp:eq:likelihoodmoments} in place of $nC(N)+\lambda(k-nN)$: the difference of the two centers is uniformly $O(\log n)=o(\sqrt n)$ on this band. The stronger bounds~\eqref{supp:eq:quantitativecentral}--\eqref{supp:eq:quantitativeglobal} concern moving coding thresholds; they do not assert an $O((\log n)/\sqrt n)$ all-threshold approximation with the limiting variance over this wider band.
The constants $B_R,n_R$ may depend on $\kappa,\nu,N,R$ and need not remain bounded as $\vph(N)\downarrow0$.
\end{lemma}
\begin{proof}
\par\medskip\noindent\textbf{Step 1: retain the actual variance.}\quad
Define the photon-number band and the actual fluctuation scale as
\begin{equation}\label{supp:eq:bandandscale}
 \mathcal B_n\coloneqq\left\{k\in\mathbb N_0:\frac{nN}{2}\le k\le\frac{3nN}{2}\right\},
 \qquad s_{n,k}\coloneqq\sqrt{\frac{\Var(Y_{n,k})}{n}}.
\end{equation}
The band $\mathcal B_n$ keeps $k/n$ between two fixed positive numbers, so the signal variance remains proportional to $n$ while all third-moment sums remain $O(n)$. Its factors $1/2$ and $3/2$ are convenient, not intrinsic; the photon numbers outside this band are handled separately in Step~4. Here $Y_{n,k}$ is the centered linear count term~\eqref{supp:eq:centeredY}. Its variance~\eqref{supp:eq:Yvariance} has the affine form
\begin{equation}\label{supp:eq:affineYvariance}
 \Var(Y_{n,k})=n\vph(N)+\alpha_Y(k-nN)+\delta_Y,
 \qquad
 \alpha_Y\coloneqq\kappa(2\nu+1-\kappa)\beta_{\kappa N+\nu}^{\,2}>0,
\end{equation}
The constant correction is defined as
\begin{equation}\label{supp:eq:deltaY}
 \delta_Y\coloneqq
 \begin{cases}
 \nu(\nu+1)\bigl[\beta_{\kappa N+\nu}^{\,2}-(\beta_{\kappa N+\nu}-\beta_\nu)^2\bigr],&\nu>0,\\
 0,&\nu=0.
 \end{cases}
\end{equation} It follows that fixed numbers $0<s_-<s_+<\infty$ bound both $s_{n,k}$ and $\sqrt{\vph(N)}$ for $k\in\mathcal B_n$ and sufficiently large $n$. Indeed, the positive signal contribution is at least $\alpha_YN/2$ per use, and the thermal contribution is nonnegative, up to the constant correction divided by $n$.

Substituting $J_k$ from~\eqref{supp:eq:Jrepresentation}
and $R_n$ from~\eqref{supp:eq:loglikelihooddefinition}
into~\eqref{supp:eq:centeredY} expresses $Y_{n,k}$ as $k$ centered signal summands, one centered thermal summand, and $n-1$ centered background summands: 
\begin{equation}
\begin{aligned}
Y_{n,k}
={}&\beta_{\kappa N+\nu}\sum_{i=1}^k(Z_i-\kappa)\\
&+\beta_{\kappa N+\nu}(G_0-\nu)\\
&+(\beta_{\kappa N+\nu}-\beta_\nu)
  \sum_{i=2}^n(X_i-\nu).
\end{aligned}
\end{equation}
Here $G_0,Z_1,\ldots,Z_k,X_2,\ldots,X_n$ can be taken to be
mutually independent. All have channel-dependent finite third absolute moments. The Berry--Esseen theorem states that independent centered variables $X_1,\ldots,X_d$, with $s^2\coloneqq\sum_{i=1}^d\E X_i^2>0$, obey
\begin{equation}\label{supp:eq:BE}
 \sup_{x\in\mathbb R}\left|\Prb\!\left\{\frac{\sum_{i=1}^dX_i}{s}\le x\right\}-\Phi(x)\right|
 \le C_{\rm BE}\frac{\sum_{i=1}^d\E|X_i|^3}{s^3},
\end{equation}
where $C_{\rm BE}$ is universal \cite[Chapter~V]{Petrov1975}. There are $O(n)$ summands for $k\in\mathcal B_n$, and the variance is bounded below by a positive constant times $n$. Thus
\begin{equation}\label{supp:eq:actualvarianceBE}
 \sup_{k\in\mathcal B_n}\sup_{x\in\mathbb R}
 \left|\Prb\{Y_{n,k}/\sqrt n\le x\}-\Phi(x/s_{n,k})\right|=O(n^{-1/2}).
\end{equation}
For pure loss, the same proof uses centered Bernoulli summands and omits the thermal variables.

\par\medskip\noindent\textbf{Step 2: bound the self-information on a logarithmic scale.}\quad
Recall from~\eqref{supp:eq:likelihoodcentered} that
\begin{equation}\label{supp:eq:thresholddecomposition}
 T_{n,k}\coloneqq g(\nu)+\log_2q_k(J_k),\qquad
 L_{n,k}-nC(N)-\lambda(k-nN)=Y_{n,k}+T_{n,k}.
\end{equation}
Define $h_n\coloneqq g(\nu)+4\log_2n$. The coefficient four is chosen so that $2^{-(4\log_2n)/2}=n^{-2}$ in~\eqref{supp:eq:selfinformationtail}. Since the mean of $J_k$ is $O(n)$ on $\mathcal B_n$ from~\eqref{supp:eq:bandandscale}, the exceptional probability is then $O(n^{-1})$, smaller than the target $(\log n)/\sqrt n$ error. Applying~\eqref{supp:eq:selfinformationtail} with $t=4\log_2 n$ gives
\begin{equation}\label{supp:eq:logcorrectiontail}
 \sup_{k\in\mathcal B_n}\Prb\{|T_{n,k}|>h_n\}
 \le\sup_{k\in\mathcal B_n}(\kappa k+\nu+2)n^{-2}=O(n^{-1}).
\end{equation}
By~\eqref{supp:eq:thresholddecomposition}, bounding the magnitude of \(T_{n,k}\) allows us to approximate the distribution of \(L_{n,k}-nC(N)-\lambda(k-nN)\) by that of \(Y_{n,k}\). No independence of $T_{n,k}$ and $Y_{n,k}$ is needed. Define $\delta_{n,k}\coloneqq\Prb\{|T_{n,k}|>h_n\}$. Intersecting events with $|T_{n,k}|\le h_n$ gives
\begin{equation}\label{supp:eq:logshiftCDFsandwich}
\begin{aligned}
 \Prb\{Y_{n,k}/\sqrt n\le x-h_n/\sqrt n\}-\delta_{n,k}
 &\le\Prb\{(Y_{n,k}+T_{n,k})/\sqrt n\le x\}\\
 &\le\Prb\{Y_{n,k}/\sqrt n\le x+h_n/\sqrt n\}+\delta_{n,k}.
\end{aligned}
\end{equation}
The normal cumulative distribution functions have derivatives at most $1/(s_-\sqrt{2\pi})$. Their threshold shift therefore costs at most $h_n/(s_-\sqrt{2\pi n})$. Together with the $O(n^{-1/2})$ Berry--Esseen error in~\eqref{supp:eq:actualvarianceBE} and the $O(n^{-1})$ exceptional probability in~\eqref{supp:eq:logcorrectiontail}, this proves
\begin{equation}\label{supp:eq:movingvarianceCDF}
 \sup_{k\in\mathcal B_n}\sup_{x\in\mathbb R}
 \left|\Prb\!\left\{\frac{L_{n,k}-nC(N)-\lambda(k-nN)}{\sqrt n}\le x\right\}
 -\Phi(x/s_{n,k})\right|=O\!\left(\frac{\log n}{\sqrt n}\right).
\end{equation}
The window $|k-nN|\le n^{3/4}$ in~\eqref{supp:eq:uniformCLT} contains the $O(\sqrt n)$ offsets while keeping $k/n\to N$ uniformly. Any fixed exponent strictly between $1/2$ and $1$ would serve for this qualitative limit; the stronger threshold bounds use $\mathcal B_n$ instead. On this window,~\eqref{supp:eq:affineYvariance} gives $s_{n,k}-\sqrt{\vph(N)}=O(n^{-1/4})$. The identity
$|\frac{\partial}{\partial s}\Phi(x/s)|=|x|\varphi(x/s)/s^2$ is uniformly bounded over $x\in\mathbb R$ and $s\in[s_-,s_+]$. Substitute $x\sqrt{\vph(N)}$ for the threshold variable in~\eqref{supp:eq:movingvarianceCDF} to obtain the standardized form~\eqref{supp:eq:uniformCLT}. The shift from the leading center to $\mu_{n,k}$ changes that cumulative distribution function by $o(1)$ uniformly, by~\eqref{supp:eq:entropycorrection} and the bounded normal density.

\par\medskip\noindent\textbf{Step 3: exploit the location of the coding threshold.}\quad
For~\eqref{supp:eq:quantitativecentral}, keep the fixed offset bound $R>0$ from Lemma~\ref{supp:lem:CLT}, so $|r|\le R$, and define
$x\coloneqq r-\lambda(k-nN)/\sqrt n$ and $s_0\coloneqq\sqrt{\vph(N)}$.
The threshold coordinate $x$ and photon offset are linked by $k-nN=(r-x)\sqrt n/\lambda$. Dividing \eqref{supp:eq:affineYvariance} by \(n\) and using the definitions of \(s_{n,k}\) and \(s_0\), we can rewrite \eqref{supp:eq:affineYvariance} as 
\begin{equation}
s_{n,k}^2-s_0^2=\alpha_Y\frac{k-nN}{n}+\frac{\delta_Y}{n}.
\end{equation}
Then factoring $|s_{n,k}^2-s_0^2|=|s_{n,k}-s_0|(s_{n,k}+s_0)$, and using the positive lower bound on both scales, gives
\begin{equation}\label{supp:eq:thresholdscaledifference}
 |s_{n,k}-s_0|
 \le c_1\left(\frac{|k-nN|}{n}+\frac1n\right)
 \le\frac{c_2(|x|+R+1)}{\sqrt n}.
\end{equation}
Here $c_1,c_2$ are finite constants and $\lambda>0$. For any scale $s\in[s_-,s_+]$,
\begin{equation}\label{supp:eq:Gaussianweight}
 \left|\frac{\partial}{\partial s}\Phi(x/s)\right|
 =\frac{|x|}{s^2}\varphi(x/s)
 \le\frac{|x|}{s_-^2\sqrt{2\pi}}e^{-x^2/(2s_+^2)}.
\end{equation}
The product $(|x|+R+1)|x|e^{-x^2/(2s_+^2)}$ is bounded explicitly by $2s_+^2/e+(R+1)s_+/\sqrt e$, since $\sup_x x^2e^{-x^2/(2s_+^2)}=2s_+^2/e$ and $\sup_x|x|e^{-x^2/(2s_+^2)}=s_+/\sqrt e$. The mean-value theorem and~\eqref{supp:eq:thresholdscaledifference}--\eqref{supp:eq:Gaussianweight} consequently give
$|\Phi(x/s_{n,k})-\Phi(x/s_0)|=O_R(n^{-1/2})$.
Combining with~\eqref{supp:eq:movingvarianceCDF} proves~\eqref{supp:eq:quantitativecentral}. The Gaussian tail factor is essential: discarding it would give only a much weaker uniform estimate.

\par\medskip\noindent\textbf{Step 4: cover all remaining input photon numbers in the direction needed by the converse.}\quad
If $k<nN/2$ and $|r|\le R$, then, since $\log_2q_k(J_k)\le0$,
\begin{equation}\label{supp:eq:lowsector}
 \begin{aligned}
 1-F_{n,k}(nC(N)+r\sqrt n)
 &\le\Prb\{Y_{n,k}>\lambda(nN-k)+r\sqrt n-g(\nu)\}\\
 &\le\Prb\{Y_{n,k}>\lambda nN/4\}=O(n^{-1}).
 \end{aligned}
\end{equation}
The last step uses $\Var(Y_{n,k})=O(n)$ uniformly for $k<nN/2$ and Chebyshev's inequality; the threshold comparison holds for sufficiently large $n$. Since $\widehat F_{n,k}(t_n(r))\le1$, this is the required lower bound. If $k>3nN/2$, then $\widehat F_{n,k}(t_n(r))\le\Phi(-c\sqrt n)$ for some $c>0$ and sufficiently large $n$. This is exponentially small, whereas $F_{n,k}\ge0$, so the desired one-sided bound is immediate. No upper bound on $F_{n,k}$, or moment bound on a distribution of such high sectors, is required in this step. Together with Step 3, these two cases prove~\eqref{supp:eq:quantitativeglobal}.
\end{proof}

\section{Converse for arbitrary input states}\label{supp:sec:conv}
We prove the lower bound on decoding error in~\eqref{supp:eq:errorlimit} and the upper bound on code size in~\eqref{supp:eq:ratetheorem} for arbitrary input codeword states, including those exhibiting entanglement across optical modes and coherence between distinct photon-number sectors. First, Section~\ref{supp:sec:maj} compares fixed-number outputs by majorization. The cutoff~\eqref{supp:eq:truncate} then preserves the constraints while changing the error negligibly. A spectral threshold controls the original decoder, including its cross terms, through~\eqref{supp:eq:pinching-success}. Finally, the uniform lower likelihood bound~\eqref{supp:eq:quantitativeglobal} yields the rate converse. 

\subsection{Sector-resolved majorization}\label{supp:sec:maj}
The likelihood calculation in Section~\ref{supp:sec:spectrum} concerns the special state $\omega_{n,k}$ from~\eqref{supp:eq:omegadef}. A converse must justify using it for every state in $\mathcal H_{n,k}$ from~\eqref{supp:eq:sectorprojector}. We first compare output eigenvalues at each fixed output count, then translate that comparison into the testing inequality~\eqref{supp:eq:hockeymajor}. The photon label must be retained because $\sigma_n$ has a different scalar weight in each sector, as in~\eqref{supp:eq:passivethermal}.

For positive semidefinite matrices $X$ and $Y$ of equal trace and dimension $d$, write $X\prec Y$ when
\begin{equation}\label{supp:eq:majorizationdefinition}
 \sum_{i=1}^q\lambda_i^{\downarrow}(X)
 \le\sum_{i=1}^q\lambda_i^{\downarrow}(Y)
 \quad(1\le q\le d),
\end{equation}
with equality at $q=d$. Thus $Y$ has the more concentrated spectrum. The notation also applies to unnormalized output blocks, provided that their traces agree. Majorization of each conditional output separately does not generally imply majorization of their mixtures. The common eigenvalue ordering proved below is the additional fact that makes the mixture step valid here; the same elementary principle appears in \cite[Lemma~4.4]{LiebSolovej2016}. Figure~\ref{supp:fig:lossamplifier} illustrates the mixture over intermediate photon numbers.

\begin{lemma}[Established cloning majorization]\label{supp:lem:LS}
Let $n\ge1$ and $0\le\ell\le j$ be integers. For every density operator $\sigma_\ell$ supported on $\mathcal H_{n,\ell}$ in \eqref{supp:eq:sectorprojector}, the channel in \eqref{supp:eq:cloning} and the passively distributed Fock state in \eqref{supp:eq:numbercoherent} obey $\cC_{\ell\to j}(\sigma_\ell)\prec\cC_{\ell\to j}(\kb{u;\ell})$, where $\prec$ is defined in \eqref{supp:eq:majorizationdefinition} and $\ket u$ is an arbitrary unit vector.
\end{lemma}
This is Theorem 4.2 of Lieb and Solovej \cite{LiebSolovej2016}, after the trace-preserving normalization in \eqref{supp:eq:cloning}. For $\ell=0$ it is immediate, and for $j=\ell$ it is the statement that a pure state majorizes an arbitrary state. For $n=1$, every sector is one dimensional and the statement is also immediate. This established result is the substantive external majorization input for proving the next theorem.  

\begin{theorem}[Photon-sector majorization]\label{supp:thm:sectormaj}
Let $n\ge1$ and $k,j\in\mathbb N_0$, let $\cG_{\kappa,\nu}$ satisfy \eqref{supp:eq:physical} and \eqref{supp:eq:GaussianWeyl}, and let $\rho_k=\Pi_{n,k}\rho_k\Pi_{n,k}$ be a density operator, with \eqref{supp:eq:sectorprojector} defining the projector. For the state $\ket{u;k}$ in \eqref{supp:eq:numbercoherent} and the majorization relation in \eqref{supp:eq:majorizationdefinition}, the unnormalized block
\begin{equation}
 \Pi_{n,j}\cG_{\kappa,\nu}^{\otimes n}(\rho_k)\Pi_{n,j}
\end{equation}
is majorized by
\begin{equation}
 \Pi_{n,j}\cG_{\kappa,\nu}^{\otimes n}(\kb{u;k})\Pi_{n,j}.
\end{equation}
The two blocks have equal trace $p_{j|k}$ as defined in \eqref{supp:eq:transition}.
\end{theorem}
\begin{proof}
Choose a mode basis, i.e., an orthonormal basis of \(\mathbb C^n\), whose first vector is $\ket u$. Let \(r\) denote the photon number in the first mode when the total photon number across all \(n\) modes is \(j\). Equation~\eqref{supp:eq:cloning} gives the eigenvalue
\begin{equation}\label{supp:eq:cloneeigenvalue}
 c_{\ell,j}(r)\coloneqq\frac{d_{n,\ell}}{d_{n,j}}\frac{\binom{r}{\ell}}{\binom{j}{\ell}}
 =\frac{\binom{r}{\ell}}{\binom{j+n-1}{j-\ell}}
\end{equation}
for $\cC_{\ell\to j}(\kb{u;\ell})$ on the subspace spanned by occupation vectors with \(r\) photons in the first mode, with the convention $\binom{r}{\ell}=0$ when $r<\ell$. To verify the first equality, use the particle representation~\eqref{supp:eq:cloning}. The input is $|u\rangle\langle u|^{\otimes\ell}$, and the output commutes with every phase shift in the chosen mode basis, so it is diagonal in its occupation basis. In a symmetric occupation vector with $r$ particles in mode $u$, the squared norm after projecting the first $\ell$ slots onto $|u\rangle^{\otimes\ell}$ is
\begin{equation}\label{supp:eq:clonehypergeometric}
 \norm{(\langle u|^{\otimes\ell}\otimes I)|\mathbf m\rangle_{\rm sym}}^2
 =\frac{r(r-1)\cdots(r-\ell+1)}{j(j-1)\cdots(j-\ell+1)}
 =\frac{\binom r\ell}{\binom j\ell}.
\end{equation}
The ratio is one for $\ell=0$ and zero for $r<\ell$. Multiplying by $d_{n,\ell}/d_{n,j}$ gives the first expression in~\eqref{supp:eq:cloneeigenvalue}. For the second expression, the dimension formula~\eqref{supp:eq:dimension} gives
\begin{equation}\label{supp:eq:clonenormalizationratio}
 \frac{d_{n,\ell}}{d_{n,j}\binom j\ell}
 =\frac{(n+\ell-1)!\,(j-\ell)!}{(n+j-1)!}
 =\binom{j+n-1}{j-\ell}^{-1}.
\end{equation}

For each $\ell$, the eigenvalue~\eqref{supp:eq:cloneeigenvalue} is nondecreasing in $r$: Pascal's identity gives $\binom{r+1}{\ell}-\binom r\ell=\binom r{\ell-1}\ge0$ when $\ell\ge1$, and the eigenvalue is constant when $\ell=0$. Order the common occupation basis by decreasing $r$, using the same order within every degeneracy. The projector onto its first $q$ vectors then selects the $q$ largest eigenvalues of every optimizing output simultaneously.

For the loss and amplifier weights in~\eqref{supp:eq:lossdecomp} and~\eqref{supp:eq:ampdecomp}, define $w_\ell\coloneqq b_{k,\ell}a_{\ell,j}$, $X_\ell\coloneqq\cC_{\ell\to j}(\cR_{k\to\ell}(\rho_k))$, and $Y_\ell\coloneqq\cC_{\ell\to j}(\kb{u;\ell})$. These are precisely the terms of the channel mixture~\eqref{supp:eq:generalblock}. Lemma~\ref{supp:lem:LS} gives $X_\ell\prec Y_\ell$. For an operator on the $d_{n,j}$-dimensional output sector, define $s_q(X)\coloneqq\sum_{i=1}^q\lambda_i^{\downarrow}(X)$. Its variational characterization is $s_q(X)=\max_{P}\Tr[PX]$, where the maximum is over rank-$q$ projectors: in an eigenbasis, the diagonal entries of $P$ lie in $[0,1]$ and sum to $q$, so this trace is largest on the $q$ largest eigenvalues. Therefore,
\begin{equation}\label{supp:eq:mixtureKyFan}
\begin{aligned}
 s_q\!\left(\sum_{\ell=0}^{\min\{k,j\}}w_\ell X_\ell\right)
 &=\max_{\substack{P=P^2=P^\dagger\\\rank P=q}}\sum_{\ell=0}^{\min\{k,j\}}w_\ell\Tr[PX_\ell]\\
 &\le\sum_{\ell=0}^{\min\{k,j\}}w_\ell s_q(X_\ell)
 \le\sum_{\ell=0}^{\min\{k,j\}}w_\ell s_q(Y_\ell)
 =s_q\!\left(\sum_{\ell=0}^{\min\{k,j\}}w_\ell Y_\ell\right).
\end{aligned}
\end{equation}
The first inequality in~\eqref{supp:eq:mixtureKyFan} allows a different maximizing projector for each $X_\ell$; the second uses $X_\ell\prec Y_\ell$ and $w_\ell\ge0$. The last equality is stronger than convexity: the single projector just constructed maximizes every $Y_\ell$, hence also their positive weighted sum. At $q=d_{n,j}$, both sums have trace $\sum_{\ell=0}^{\min\{k,j\}}w_\ell=p_{j|k}$ by~\eqref{supp:eq:transition}. Finally,~\eqref{supp:eq:reducedcoherent} and~\eqref{supp:eq:generalblock} identify the two mixtures with the output blocks in the theorem.
\end{proof}

\begin{corollary}[A comparison for a thermal reference]\label{supp:cor:hockey}
Let $n\ge1$, $k\in\mathbb N_0$, and $N>0$. Consider the channel \eqref{supp:eq:GaussianWeyl} with physical parameters \eqref{supp:eq:physical}. Use the reference states $\omega_{n,k}$ and $\sigma_n$ defined in~\eqref{supp:eq:omegadef}.
For every $t\ge0$ and every state $\rho_k=\Pi_{n,k}\rho_k\Pi_{n,k}$, with the projector in \eqref{supp:eq:sectorprojector} and the thermal state in \eqref{supp:eq:coherentthermal},
\begin{equation}\label{supp:eq:hockeymajor}
 \Tr\pos{\cG_{\kappa,\nu}^{\otimes n}(\rho_k)-t\sigma_n}
 \le\Tr\pos{\omega_{n,k}-t\sigma_n}.
\end{equation}
\end{corollary}
\begin{proof}
We first check that the sector comparison can be applied to a direct sum, and then remove the dependence on the direction $u$. If $\rho_k=\Pi_{n,k}\rho_k\Pi_{n,k}$, then
$e^{-i\theta\widehat N_n}\rho_k e^{i\theta\widehat N_n}=\rho_k$ for every $\theta$, because the two phase factors cancel on its support. Covariance~\eqref{supp:eq:passivecov} gives the same invariance for its output. An output matrix element between sectors $j$ and $h$ acquires the factor $e^{-i\theta(j-h)}$ and therefore vanishes when $j\ne h$. Thus the output is block diagonal.

Define $X_j\coloneqq\Pi_{n,j}\cG_{\kappa,\nu}^{\otimes n}(\rho_k)\Pi_{n,j}$ and $Y_j\coloneqq\Pi_{n,j}\cG_{\kappa,\nu}^{\otimes n}(\kb{u;k})\Pi_{n,j}$. Theorem~\ref{supp:thm:sectormaj} gives $X_j\prec Y_j$. The thermal reference~\eqref{supp:eq:omegadef} obeys $\sigma_n|_{\cH_{n,j}}=s_{n,j}I_{\cH_{n,j}}$ by~\eqref{supp:eq:passivethermal}. For a positive matrix $X$ with decreasing eigenvalues $x_1,\ldots,x_d$ and $c\ge0$,
\begin{equation}\label{supp:eq:positivepartKyFan}
 \Tr(X-cI)_+=\sum_{i=1}^d(x_i-c)_+
 =\max_{0\le q\le d}\left\{\sum_{i=1}^q x_i-qc\right\}.
\end{equation}
The maximum includes the eigenvalues above $c$; adding any smaller eigenvalue cannot increase it. The $q=0$ term is zero. Majorization compares every partial sum in this maximum, so for every $j$,
\begin{equation}\label{supp:eq:sectorpositivecomparison}
 \Tr(X_j-ts_{n,j}I)_+\le\Tr(Y_j-ts_{n,j}I)_+.
\end{equation}
Positive parts respect orthogonal direct sums. Their traces add, and each term in~\eqref{supp:eq:sectorpositivecomparison} lies between zero and the trace $p_{j|k}$ of its block. Since $\sum_{j=0}^{\infty}p_{j|k}=1$, summing the inequalities is justified by monotone convergence.

Finally, the representative rotation and thermal invariance in~\eqref{supp:eq:representativerotation}--\eqref{supp:eq:passivethermal} imply
\begin{equation}\label{supp:eq:rotatedtestingpair}
 \cG_{\kappa,\nu}^{\otimes n}(\kb{u;k})-t\sigma_n
 =\widehat U(\omega_{n,k}-t\sigma_n)\widehat U^\dagger.
\end{equation}
For a Hermitian trace-class operator $X$, unitary functional calculus gives $(\widehat U X\widehat U^\dagger)_+=\widehat U X_+\widehat U^\dagger$. The two sides of~\eqref{supp:eq:rotatedtestingpair} therefore have the same positive-part trace. Combined with the summed sector inequalities, this proves~\eqref{supp:eq:hockeymajor}.
\end{proof}

\subsection{A finite input cutoff preserving the moment bounds}\label{supp:subsec:cutoff}
The fixed-number comparison~\eqref{supp:eq:hockeymajor} must be extended to arbitrary inputs. We first replace a remote photon tail by vacuum, preserving the constraints~\eqref{supp:eq:constraints} and changing decoding error by $O(n^{-1/2})$. Retaining polynomially many sectors also controls the subsequent pinching factor.
For a code satisfying \eqref{supp:eq:constraints}, let $\mathsf K$ be the random outcome of measuring total photon number on its average input state, and write $\mu\coloneqq\E\mathsf K\le nN$. Lower-case $k$ denotes a fixed value of this random sector label. Define
\begin{equation}\label{supp:eq:inputcutoff}
 k_{\max}\coloneqq\left\lceil n^2+2nN\right\rceil,\qquad
 P\coloneqq\sum_{k=0}^{k_{\max}}\Pi_{n,k}.
\end{equation}
The $n^2$ term makes the discarded probability $O(n^{-1})$ using only $\E\mathsf K\le nN$; its square root then gives the required error disturbance. There are still only $O(n^2)$ retained sectors, costing $O(\log n)$ in the testing threshold~\eqref{supp:eq:convCDF}. The additional $2nN$ ensures that replacing the tail by vacuum cannot increase the variance. Replace each input state by
\begin{equation}\label{supp:eq:truncate}
 \rho_m'\coloneqq P\rho_mP+q_m\kb{0}^{\otimes n},\qquad
 q_m\coloneqq\Tr[(I-P)\rho_m].
\end{equation}
For the average input in~\eqref{supp:eq:codeerror}, the mean discarded probability is
\begin{equation}\label{supp:eq:discardedprobability}
 \begin{aligned}
 \overline q&\coloneqq\frac1M\sum_{m=1}^M q_m
 =\Tr[(I-P)\overline\rho]
 =\Prb\{\mathsf K>k_{\max}\}\\
 &\le\frac{\E\mathsf K}{k_{\max}+1}
 \le\frac{nN}{k_{\max}+1}=O(n^{-1}).
 \end{aligned}
\end{equation}
The first inequality is Markov's inequality: the integer-valued count satisfies
$\mathsf K\ge(k_{\max}+1)\ind_{\mathsf K>k_{\max}}$, and taking expectations gives the bound.
Here is a direct estimate of the disturbance. Choose a purification $\ket{\psi_m}$ of $\rho_m$ and set $\ket{\phi_m}\coloneqq(P\otimes I)\ket{\psi_m}$. Then $\norm{\ket{\psi_m}-\ket{\phi_m}}=\sqrt{q_m}$ and $\norm{\ket{\phi_m}}\le1$. The identity
\begin{equation}
 \kb{\psi_m}-\kb{\phi_m}
 =\bigl(\ket{\psi_m}-\ket{\phi_m}\bigr)\bra{\psi_m}
  +\ket{\phi_m}\bigl(\bra{\psi_m}-\bra{\phi_m}\bigr)
\end{equation}
and $\norm{\ket x\bra y}_1=\norm{\ket x}\norm{\ket y}$ imply
$\norm{\kb{\psi_m}-\kb{\phi_m}}_1\le2\sqrt{q_m}$.
Partial trace cannot increase the trace norm of this Hermitian difference, so
$\norm{\rho_m-P\rho_mP}_1\le2\sqrt{q_m}$.
Adding the vacuum replacement has trace norm $q_m$. The triangle inequality therefore gives
\begin{equation}\label{supp:eq:cutoffdistance}
 \Delta(\rho_m,\rho_m')\le\sqrt{q_m}+q_m/2.
\end{equation}
Keeping the original decoding effects $(\Lambda_m)_{m=1}^M$ from~\eqref{supp:eq:codeerror}, we define the truncated code's error by
\begin{equation}\label{supp:eq:truncatederror}
 \varepsilon_n'\coloneqq1-\frac1M\sum_{m=1}^M
 \Tr[\Lambda_m\cG_{\kappa,\nu}^{\otimes n}(\rho_m')],\qquad
 |\varepsilon_n'-\varepsilon_n|
 \le\sqrt{\overline q}+\frac{\overline q}{2}=O(n^{-1/2}).
\end{equation}
For the inequality, a channel and a measurement cannot increase normalized trace distance. Average~\eqref{supp:eq:cutoffdistance} over messages and use $M^{-1}\sum_{m=1}^M\sqrt{q_m}\le\sqrt{\overline q}$, which is Cauchy--Schwarz.

The photon count after truncation is defined as
\begin{equation}\label{supp:eq:truncatedcount}
 \mathsf K'\coloneqq\mathsf K\ind_{\mathsf K\le k_{\max}}.
\end{equation}
Its distribution is the photon-number distribution of $M^{-1}\sum_{m=1}^M\rho_m'$. Its mean is no larger than $\mu$. Set $a\coloneqq\E[\mathsf K\ind_{\mathsf K>k_{\max}}]$ and $b_2\coloneqq\E[\mathsf K^2\ind_{\mathsf K>k_{\max}}]$. Then
\begin{equation}
 \Var(\mathsf K')=\Var(\mathsf K)-b_2+2\mu a-a^2\le\Var(\mathsf K),
\end{equation}
because $\mathsf K>k_{\max}\ge2\mu$ on the discarded event, so $b_2\ge2\mu a$. Thus both constraints are preserved. It suffices to prove the converse for the modified code, retaining the explicit $O(n^{-1/2})$ error from the trace-distance estimate when returning to the original code. This rate, rather than an unspecified $o(1)$, is needed in~\eqref{supp:eq:logconverseerror}.

\subsection{Pinching without losing the decoding probability}\label{supp:subsec:pinching}
We next compare the success of the original decoder on each truncated output with a photon-sector-dephased operator used only for analysis. The cross-term estimate~\eqref{supp:eq:pinching-success} keeps the cost of input coherence polynomial in the testing threshold, rather than multiplying the error by the number of sectors.
Let $\mathsf L_n\coloneqq k_{\max}+1$, with $k_{\max}$ from~\eqref{supp:eq:inputcutoff}, be the number of retained input sectors. The dimensions of individual sectors can be exponential in $n$, but only the polynomial count $\mathsf L_n=O(n^2)$ will enter the threshold loss. Define 
\begin{equation}\label{supp:eq:pinchedoutputs}
 \cP(X)\coloneqq\sum_{k=0}^{k_{\max}}\Pi_{n,k}X\Pi_{n,k},\quad
 A_m\coloneqq\cG_{\kappa,\nu}^{\otimes n}(\rho_m'),\quad
 B_m\coloneqq\cG_{\kappa,\nu}^{\otimes n}(\cP(\rho_m')).
\end{equation}
The pinching inequality gives $\rho_m'\le \mathsf L_n\cP(\rho_m')$, and hence $A_m\le \mathsf L_n B_m$. To see the pinching inequality directly, for a vector $\ket v$ in the truncated input space,
\begin{equation}
 \bra v\rho_m'\ket v
 =\norm{(\rho_m')^{1/2}\sum_{k=0}^{k_{\max}}\Pi_{n,k}\ket v}^2
 \le \mathsf L_n\sum_{k=0}^{k_{\max}}\norm{(\rho_m')^{1/2}\Pi_{n,k}\ket v}^2
 =\mathsf L_n\bra v\cP(\rho_m')\ket v.
\end{equation}
By \eqref{supp:eq:passivecov}, $B_m$ is the global-phase dephasing of $A_m$. More explicitly, the dephasing is the average of $e^{-i\theta\widehat N_n}(\cdot)e^{i\theta\widehat N_n}$ over $\theta\in[0,2\pi)$; averaging removes exactly the matrix elements connecting distinct total photon numbers. Covariance allows this average to pass through the channel. The output $B_m$ therefore commutes with the thermal reference $\sigma_n$ from~\eqref{supp:eq:omegadef}, whose scalar sector values are given in~\eqref{supp:eq:passivethermal}. This argument identifies $B_m$ for analysis; it does not replace the actually transmitted output $A_m$ by $B_m$.

The next split separates directions where the dephased signal is distinguishable from the reference from directions where it is bounded by that reference. Fix $t>0$ and define $Q_m\coloneqq\{B_m>t\sigma_n\}$ and $P_m\coloneqq I-Q_m$, where braces denote the positive spectral projector of $B_m-t\sigma_n$. Both projectors are invariant under global phase rotations, and therefore
\begin{equation}\label{supp:eq:acceptedmass}
 p_m\coloneqq\Tr[Q_mA_m]=\Tr[Q_mB_m].
\end{equation}
Here $\Lambda_m$ is the original decoder effect for message $m$ in~\eqref{supp:eq:codeerror}, also used in the truncated error~\eqref{supp:eq:truncatederror}. It need not preserve photon sectors. Define $\beta_m\coloneqq\Tr[\Lambda_m\sigma_n]$. Since $P_mB_mP_m\le t\sigma_n$,
\begin{equation}\label{supp:eq:diagonalsuccessbounds}
 \Tr[\Lambda_mP_mA_mP_m]\le \mathsf L_n t\beta_m,
 \qquad
 \Tr[\Lambda_mQ_mA_mQ_m]\le p_m.
\end{equation}
The two cross terms obey the Cauchy--Schwarz bound
\begin{equation}\label{supp:eq:crosssuccessbound}
 |\Tr[\Lambda_mP_mA_mQ_m]|
 \le\sqrt{\Tr[\Lambda_mP_mA_mP_m]\Tr[\Lambda_mQ_mA_mQ_m]}.
\end{equation}
This follows by taking Hilbert--Schmidt inner products of $\Lambda_m^{1/2}P_mA_m^{1/2}$ and $\Lambda_m^{1/2}Q_mA_m^{1/2}$. Expanding $A_m=(P_m+Q_m)A_m(P_m+Q_m)$ gives
\begin{equation}\label{supp:eq:messagesuccessbound}
 \Tr[\Lambda_mA_m]\le\left(\sqrt{\mathsf L_n t\beta_m}+\sqrt{p_m}\right)^2.
\end{equation}
Set $\overline p\coloneqq M^{-1}\sum_{m=1}^M p_m$. Because the decoding effects sum to the identity, $\sum_{m=1}^M\beta_m=\Tr\sigma_n=1$. Cauchy--Schwarz also gives
\begin{equation}\label{supp:eq:averagedcrossbound}
 \frac1M\sum_{m=1}^M\sqrt{\beta_m p_m}
 \le\sqrt{\left(\frac1M\sum_{m=1}^M\beta_m\right)
              \left(\frac1M\sum_{m=1}^M p_m\right)}
 =\sqrt{\overline p/M}\le M^{-1/2}.
\end{equation}
Averaging~\eqref{supp:eq:messagesuccessbound}, expanding the square, and applying~\eqref{supp:eq:averagedcrossbound} yields
\begin{equation}\label{supp:eq:pinching-success}
 P_{\rm succ}\coloneqq1-\varepsilon_n'
 \le\overline p+2\sqrt{\mathsf L_n t/M}+\mathsf L_n t/M,
 \qquad 0\le\overline p\le1.
\end{equation}
This is why the pinching factor changes the testing threshold by $\log_2\mathsf L_n$ instead of multiplying the allowed error by $\mathsf L_n$.

The accepted mass $p_m$ in~\eqref{supp:eq:acceptedmass} is not itself a convex function of $B_m$. To apply the sector mixture, we replace it by a positive-part trace, whose convexity is used in~\eqref{supp:eq:convexsectorcomparison}. A slightly lower threshold supplies the needed comparison: for $0<\delta<1$, simultaneous diagonalization of $B_m$ and $\sigma_n$ implies
\begin{equation}\label{supp:eq:acceptedpositivepart}
 p_m\le\frac1{1-\delta}\Tr\pos{B_m-\delta t\sigma_n}.
\end{equation}
On a common eigendirection, let $b\ge0$ be the eigenvalue of $B_m$ and $s\ge0$ that of $\sigma_n$. The projector $Q_m$ selects $b>ts$, where $b-\delta ts\ge(1-\delta)b>0$. Sum this inequality on the selected directions and include the nonnegative contributions on the other directions to obtain~\eqref{supp:eq:acceptedpositivepart}.

Write
\begin{equation}\label{supp:eq:conditionalinputsectors}
 \cP(\rho_m')=\sum_{k=0}^{k_{\max}}p_{m,k}\rho_{m,k},
\end{equation}
where $p_{m,k}\coloneqq\Tr[\Pi_{n,k}\rho_m']$ and $\rho_{m,k}\coloneqq\Pi_{n,k}\rho_m'\Pi_{n,k}/p_{m,k}$ whenever $p_{m,k}>0$. At zero probability the normalized state can be chosen arbitrarily in that sector, since its contribution vanishes. In particular, $\sum_{k=0}^{k_{\max}}p_{m,k}=1$, which permits writing $B_m-\delta t\sigma_n$ as the convex combination $\sum_{k=0}^{k_{\max}}p_{m,k}[\cG_{\kappa,\nu}^{\otimes n}(\rho_{m,k})-\delta t\sigma_n]$. The variational formula $\Tr X_+=\max_{0\le T\le I}\Tr TX$ implies convexity. Applying it, and then Corollary~\ref{supp:cor:hockey}, gives
\begin{equation}\label{supp:eq:convexsectorcomparison}
\begin{aligned}
 \Tr\pos{B_m-\delta t\sigma_n}
 &\le\sum_{k=0}^{k_{\max}}p_{m,k}\Tr\pos{\cG_{\kappa,\nu}^{\otimes n}(\rho_{m,k})-\delta t\sigma_n}\\
 &\le\sum_{k=0}^{k_{\max}}p_{m,k}\Tr\pos{\omega_{n,k}-\delta t\sigma_n}.
\end{aligned}
\end{equation}
For the commuting pair $\omega_{n,k},\sigma_n$ in~\eqref{supp:eq:omegadef}, let $w_{\mathbf x},s_{\mathbf x}$ be the common eigenvalues~\eqref{supp:eq:likelihoodeigenvalues}. On directions with $w_{\mathbf x}>0$, factor
$(w_{\mathbf x}-\delta t s_{\mathbf x})_+=w_{\mathbf x}(1-\delta t\,2^{-L_{n,k}(\mathbf x)})_+$.
Directions with $w_{\mathbf x}=0$ contribute zero. Hence
\begin{equation}\label{supp:eq:positivepartlikelihood}
 \begin{aligned}
 \Tr\pos{\omega_{n,k}-\delta t\sigma_n}
 &=\E_{\omega_{n,k}}\!\left[(1-\delta t\,2^{-L_{n,k}})_+\right]\\
 &\le\Prb_{\omega_{n,k}}\{L_{n,k}>\log_2(\delta t)\}
 =1-F_{n,k}(\log_2(\delta t)).
 \end{aligned}
\end{equation}
The expectation uses the eigenvalue distribution of $\omega_{n,k}$ from~\eqref{supp:eq:loglikelihooddefinition}. The inequality follows from $(1-a2^{-x})_+\le\ind_{x>\log_2a}$ for $a>0$; $F_{n,k}$ is defined in~\eqref{supp:eq:thresholdCDF}.

Define $p_k\coloneqq M^{-1}\sum_{m=1}^M p_{m,k}=\Prb\{\mathsf K'=k\}$, the truncated photon-number distribution in~\eqref{supp:eq:truncatedcount}. Set $S_F\coloneqq\sum_{k=0}^{k_{\max}}p_k F_{n,k}(\log_2(\delta t))$. Equations~\eqref{supp:eq:acceptedpositivepart}, \eqref{supp:eq:convexsectorcomparison}, and~\eqref{supp:eq:positivepartlikelihood} give $\overline p\le(1-S_F)/(1-\delta)$. Substituting into~\eqref{supp:eq:pinching-success} and using $\varepsilon_n'=1-P_{\rm succ}$ yields
$1-\overline p\ge(S_F-\delta)/(1-\delta)\ge S_F-\delta/(1-\delta)$, and therefore
\begin{equation}\label{supp:eq:oneshotconverse}
 \varepsilon_n'\ge\sum_{k=0}^{k_{\max}}p_kF_{n,k}(\log_2(\delta t))
 -\frac\delta{1-\delta}-2\sqrt{\mathsf L_n t/M}-\mathsf L_n t/M.
\end{equation}
We choose $\delta\coloneqq1/n$ and $t\coloneqq M/(\mathsf L_n n^4)$ for $n\ge2$ so that the three correction terms in~\eqref{supp:eq:oneshotconverse} become $1/(n-1)$, $2/n^2$, and $1/n^4$. At the same time, $\log_2(\delta t)$ differs from $\log_2M$ only by logarithms. Thus the polynomial choices make the testing error negligible without changing the second-order term; no optimization of these powers is required. Substitution gives
\begin{equation}\label{supp:eq:convCDF}
 \varepsilon_n'\ge\sum_{k=0}^{k_{\max}}p_kF_{n,k}(a_n)-\frac1{n-1}-\frac2{n^2}-\frac1{n^4},\qquad
 a_n\coloneqq\log_2M-\log_2\mathsf L_n-5\log_2n.
\end{equation}
Since $\mathsf L_n=O(n^2)$, the threshold loss is only $O(\log n)$.

\subsection{Averaging the quantitative bound and completing the converse}\label{supp:sec:logconverse}
The one-shot inequality~\eqref{supp:eq:convCDF} still depends on a code through its photon-number distribution. The global lower bound~\eqref{supp:eq:quantitativeglobal} removes that dependence after averaging, because every truncated distribution obeys the same moment constraints. This gives the lower error bound~\eqref{supp:eq:quantitativeconverseerror}. We then use the local slope~\eqref{supp:eq:localerrorslope} to turn it into the code-size upper bound~\eqref{supp:eq:logconverserate}.

Set $r_n\coloneqq(a_n-nC(N))/\sqrt n$, with $a_n$ defined in~\eqref{supp:eq:convCDF}, and first suppose $r_n$ stays in a fixed compact interval. For the truncated photon count $\mathsf K'$ defined in~\eqref{supp:eq:truncatedcount}, set $S_n\coloneqq(\mathsf K'-nN)/\sqrt n$. Its constraints are exactly $\E S_n\le0$ and $\Var(S_n)\le V$. Thus~\eqref{supp:eq:quantitativeglobal} gives
\begin{equation}\label{supp:eq:quantitativeconverseaverage}
 \begin{aligned}
 \sum_{k=0}^{k_{\max}}p_kF_{n,k}(a_n)
 &\ge\E\Phi\!\left(\frac{r_n-\lambda S_n}{\sqrt{\vph(N)}}\right)
       -B_R\frac{\log_2 n}{\sqrt n}\\
 &\ge\mathcal E(r_n;N,V)-B_R\frac{\log_2 n}{\sqrt n}.
 \end{aligned}
\end{equation}
The second inequality follows from~\eqref{supp:eq:Edef}: the particular random variable $S_n$ is feasible, so its objective is at least the infimum $\mathcal E(r_n;N,V)$. The constant $B_R$ is the code-independent likelihood constant from Lemma~\ref{supp:lem:CLT}; no limiting distribution of a code's photon counts is required. The explicit errors in~\eqref{supp:eq:convCDF} are $O(n^{-1})$, and replacing the truncated code by the original code changes error by $O(n^{-1/2})$. Since $\log_2\mathsf L_n+5\log_2n=O(\log n)$, local Lipschitz continuity of $\mathcal E$ proves, whenever $\log_2M=nC(N)+r\sqrt n+O(1)$ with fixed $r$,
\begin{equation}\label{supp:eq:quantitativeconverseerror}
 \varepsilon_n\ge\mathcal E(r;N,V)-O\!\left(\frac{\log n}{\sqrt n}\right).
\end{equation}
All remainder constants in~\eqref{supp:eq:quantitativeconverseerror} are independent of the particular feasible code. Taking the infimum over codes at $M_n$ in Theorem~\ref{supp:thm:main} therefore gives its quantitative lower bound on $\varepsilon^*$. For offsets $r_n\to r$, the same argument gives a remainder $O((\log n)/\sqrt n)$ relative to $\mathcal E(r_n;N,V)$ and convergence to $\mathcal E(r;N,V)$ by continuity. It does not give that quantitative rate relative to $\mathcal E(r;N,V)$ unless $|r_n-r|$ is controlled. Section~\ref{supp:sec:coherent} needs only the converging-offset conclusion.

To obtain a rate upper bound, we need more than strict monotonicity: a positive local lower slope converts an error estimate into a threshold estimate. Equation~\eqref{supp:eq:localerrorslope} provides exactly this. Fix $r_*\coloneqq r_\varepsilon(N,V)$, the unique root in~\eqref{supp:eq:rroot}, and use the lower-slope constant $c_I>0$ from~\eqref{supp:eq:localerrorslope} on $I\coloneqq[r_*-1,r_*+1]$. Let $A_+>8$ be a fixed coefficient of an excess logarithmic number of bits, to be chosen below. Suppose a feasible code has
\begin{equation}\label{supp:eq:excesscodeassumption}
 \log_2M\ge nC(N)+r_*\sqrt n+A_+\log_2 n.
\end{equation}
For large $n$, $\log_2\mathsf L_n+5\log_2n\le8\log_2n$. Monotonicity of every $F_{n,k}$ permits replacing the actual threshold $a_n$ by the possibly smaller value
$nC(N)+r_*\sqrt n+(A_+-8)\log_2n$.
This comparison covers arbitrarily large actual code sizes in~\eqref{supp:eq:excesscodeassumption}, because only the smaller comparison offset must lie in $I$. Let $B_+<\infty$ bound, in units of $(\log_2n)/\sqrt n$, the likelihood error in~\eqref{supp:eq:quantitativeconverseaverage}, the explicit testing errors in~\eqref{supp:eq:convCDF}, and the disturbance~\eqref{supp:eq:truncatederror}. The constants can be fixed on $I$ before choosing $A_+$; only the sufficiently large starting blocklength depends on that choice. Applying~\eqref{supp:eq:quantitativeconverseaverage} at the comparison threshold gives
\begin{equation}\label{supp:eq:logconverseerror}
 \begin{aligned}
 \varepsilon_n
 &\ge\mathcal E\!\left(r_*+(A_+-8)\frac{\log_2 n}{\sqrt n};N,V\right)
        -B_+\frac{\log_2 n}{\sqrt n}\\
 &\ge\varepsilon+[c_I(A_+-8)-B_+]\frac{\log_2 n}{\sqrt n}.
 \end{aligned}
\end{equation}
Choose $A_+>8+B_+/c_I$. The right side exceeds $\varepsilon$ for all sufficiently large $n$, contradicting feasibility. Hence the converse gives
\begin{equation}\label{supp:eq:logconverserate}
 \log_2M^*(n,\varepsilon,N,V)
 \le nC(N)+\sqrt n\,r_\varepsilon(N,V)+A_+\log_2n
 \qquad(n\ge n_+)
\end{equation}
for some finite $n_+$.  Section~\ref{supp:sec:logach} supplies the corresponding lower bound and combines them into~\eqref{supp:eq:logremainderbound}.

\section{Achievability by a state-based pretty-good measurement}\label{supp:sec:ach}
Having bounded every allowed code in Section~\ref{supp:sec:conv}, we now construct codes matching that bound. The construction uses the shared spectral calculation in Section~\ref{supp:sec:spectrum}. The photon number assigned to each message is fixed in advance, while its direction $\ket u$ is randomized. This separation preserves the constraints in every realization of the codebook. The receiver uses the PGM of the actual output states. Binary tests are used only to bound its error; they are not substituted for those output states in the measurement. The proof first identifies the averaged output of each prescribed photon-number sector, then applies Cheng's trace inequality to a fixed codebook, and finally averages the competing states while holding the correct state fixed. This order is useful because different messages may have different photon numbers.

\subsection{The exact averaged output and thermal domination}\label{supp:subsec:averagedoutputs}

To account for competing codewords in the error analysis, we need their output averaged over a random direction. We first calculate that average exactly. A comparison with the common thermal reference then reduces all competitors to one testing problem and will make its threshold cost only logarithmic in $n$.
Passive covariance~\eqref{supp:eq:passivecov}, the Haar average~\eqref{supp:eq:twirl}, and the transition probabilities~\eqref{supp:eq:transition} give the averaged output
\begin{equation}\label{supp:eq:averageoutput}
 \overline\omega_{n,k}\coloneqq\int\cG_{\kappa,\nu}^{\otimes n}(\kb{u;k})\,du
 =\cG_{\kappa,\nu}^{\otimes n}\!\left(\frac{\Pi_{n,k}}{d_{n,k}}\right)
 =\bigoplus_{j=0}^\infty p_{j|k}\frac{\Pi_{n,j}}{d_{n,j}}.
\end{equation}
For the final equality, the input is invariant under every passive interferometer. Its output has the same invariance by \eqref{supp:eq:passivecov}. The occupation-basis argument after \eqref{supp:eq:twirl} shows that each output block is scalar. Its trace is $p_{j|k}$, defined in~\eqref{supp:eq:transition} and justified by Theorem~\ref{supp:thm:channeldecomposition}, fixing the scalar. Equation~\eqref{supp:eq:averageoutput} will give the sharpest finite-block bound used here.

To upper-bound the averaged output in terms of \(\sigma_n\), consider the decomposition of \(\tau_N^{\otimes n}\):
\begin{equation}\label{supp:eq:thermaldecomp}
 \tau_N^{\otimes n}=\sum_{k=0}^\infty\pi_n(k)\frac{\Pi_{n,k}}{d_{n,k}},\qquad
 \pi_n(k)\coloneqq d_{n,k}\frac{N^k}{(N+1)^{n+k}}.
\end{equation}
The equality follows directly in the occupation basis: every vector with total occupation $k$ has thermal eigenvalue $N^k/(N+1)^{n+k}$, and there are $d_{n,k}$ such vectors. Every summand is positive semidefinite, so retaining a single summand gives
$\tau_N^{\otimes n}\ge\pi_n(k)\Pi_{n,k}/d_{n,k}$.
A positive channel preserves this order. Applying the channel and using $\cG_{\kappa,\nu}(\tau_N)=\tau_{\kappa N+\nu}$ proves
\begin{equation}\label{supp:eq:averagedomination}
 \overline\omega_{n,k}\le\pi_n(k)^{-1}\sigma_n.
\end{equation}
The state $\sigma_n=\tau_{\kappa N+\nu}^{\otimes n}$ is defined in~\eqref{supp:eq:omegadef}. The domination~\eqref{supp:eq:averagedomination} provides one reference for all competitors; it does not identify $\sigma_n$ with a finite codebook average or with the average of one sector.

For $k=nN+s\sqrt n+O(1)$ with $s$ in a fixed bounded interval, Stirling's formula gives
\begin{equation}\label{supp:eq:localthermal}
 \pi_n(k)=\frac{1+o(1)}{\sqrt{2\pi nN(N+1)}}
 \exp\!\left(-\frac{s^2}{2N(N+1)}\right),
\end{equation}
uniformly in that interval. Its role is to bound the comparison factor $\pi_n(k)^{-1}$ in~\eqref{supp:eq:averagedomination} by $O(\sqrt n)$. Taking a logarithm then costs only $\tfrac12\log_2n+O(1)$, which is part of the decoding threshold~\eqref{supp:eq:PGMthreshold}. To verify the local expansion, set $x\coloneqq k/n$ and $h(x)\coloneqq(1+x)\ln(1+x)-x\ln x$. Since
$d_{n,k}=\frac{n}{n+k}\binom{n+k}{k}$, applying
$m!=\sqrt{2\pi m}(m/e)^m(1+O(m^{-1}))$ to the three factorials yields, uniformly for $x$ near $N>0$,
\begin{equation}
 \pi_n(k)=\frac{1+O(n^{-1})}{\sqrt{2\pi n x(1+x)}}
 \exp\!\left[n\left(h(x)+x\ln N-(1+x)\ln(N+1)\right)\right].
\end{equation}
The function in parentheses has value and first derivative zero at $x=N$, and second derivative $-1/[N(N+1)]$ there. Its third derivative is bounded on a neighborhood of $N$. Substituting $x=N+s/\sqrt n+O(n^{-1})$ gives the exponent in \eqref{supp:eq:localthermal} with an $O(n^{-1/2})$ remainder, and the prefactor converges uniformly to the displayed one. In particular, $\pi_n(k)^{-1}=O(\sqrt n)$ on the finitely many nearby sectors used in the coding construction.

\subsection{Binary testing and Cheng's trace inequality}\label{supp:subsec:binarytesting}
The decoder must distinguish among several possible messages. Cheng's trace inequality reduces the analysis of its error to a weighted binary testing problem. We define that testing cost, record the properties used when averaging competitors, and justify the extension to the optical direct sum.
For positive semidefinite trace-class operators $A,B$, define the binary testing cost
\begin{equation}\label{supp:eq:binarycost}
\begin{aligned}
 \mathsf e(A,B)
 &\coloneqq\inf_{0\le T\le I}\left\{\Tr[(I-T)A]+\Tr[TB]\right\}\\
 &=\frac{\Tr A+\Tr B-\norm{A-B}_1}{2}.
\end{aligned}
\end{equation}
The effect $T$ accepts $A$. This is a weighted cost; $A$ and $B$ need not each have trace one. For completeness, set $W\coloneqq A-B$. The objective equals $\Tr A-\Tr[TW]$. The spectral projector onto the positive part of $W$ maximizes $\Tr[TW]$, with maximum $\Tr W_+$. Substituting $2\Tr W_+=\Tr W+\norm{W}_1$ proves \eqref{supp:eq:binarycost}. This is the binary discrimination formula associated with Helstrom and Holevo \cite{Helstrom1967,Holevo1973}.

Three properties follow directly from the optimization. The cost is nondecreasing in its second argument in the positive semidefinite order. It is concave in that argument, because an infimum of affine functions is concave. Explicitly, for a random $B$,
\begin{equation}\label{supp:eq:binaryconcavity}
 \E\mathsf e(A,B)
 \le\inf_{0\le T\le I}\E\bigl(\Tr[(I-T)A]+\Tr[TB]\bigr)
=\mathsf e(A,\E B).
\end{equation}
Finally, if $A$ and $B$ commute, it is the sum of the smaller eigenvalue in each common eigendirection.

\begin{lemma}[Cheng's trace inequality]\label{supp:lem:Cheng}
For the binary testing cost $\mathsf e$ defined in \eqref{supp:eq:binarycost}, let $A,B$ be positive semidefinite matrices, set $Z\coloneqq A+B$, and interpret inverse powers on the support of $Z$. If $s\coloneqq\Tr Z>0$, then
\begin{equation}\label{supp:eq:Cheng}
 \Tr[AZ^{-1/2}BZ^{-1/2}]
 \le\mathsf e(A,B)\left(1-\frac{\mathsf e(A,B)}s\right)
 \le\mathsf e(A,B).
\end{equation}
Consequently, for every effect $T$,
\begin{equation}\label{supp:eq:Chengtest}
 \Tr[AZ^{-1/2}BZ^{-1/2}]
 \le\Tr[(I-T)A]+\Tr[TB].
\end{equation}
When $A+B=0$, both sides are zero. These inequalities also hold for trace-class operators that are a common countable direct sum of finite-dimensional blocks, with the inverse expressions defined blockwise.
\end{lemma}
The finite-dimensional inequality, including the first bound in~\eqref{supp:eq:Cheng}, is established by Cheng \cite[Appendix~A, Lemma~1]{Cheng2023}; see also \cite[Section~2.4]{Wilde2026Simultaneous}. We use that result without repeating its proof. The following extension explains how the finite-dimensional statement applies to the countably many photon-number sectors of the optical output.

\subsubsection{Extension to countably many finite-dimensional blocks}\label{supp:sec:Chengextension}
The received states can occupy infinitely many photon sectors, although each sector is finite dimensional. This extension sums the established matrix inequality while controlling every trace and avoiding a global inverse on Fock space. It supplies the form used in~\eqref{supp:eq:PGMerror}.
Suppose $A=\bigoplus_{j=0}^{\infty}A_j$ and $B=\bigoplus_{j=0}^{\infty}B_j$ are positive semidefinite trace-class operators with common finite-dimensional blocks. For each $j\in\mathbb N_0$, define
\begin{equation}\label{supp:eq:Chengblockquantities}
 \begin{aligned}
 Z_j&\coloneqq A_j+B_j,\qquad s_j\coloneqq\Tr Z_j,
 \qquad e_j\coloneqq\mathsf e(A_j,B_j),\\
 q_j&\coloneqq\Tr[A_jZ_j^{-1/2}B_jZ_j^{-1/2}].
 \end{aligned}
\end{equation}
The inverse is taken on the support of $Z_j$, and $q_j\coloneqq0$ when $s_j=0$. Thus $q_j$ is the trace expression on the left side of~\eqref{supp:eq:Cheng}, restricted to block $j$. It is nonnegative, since it is the trace of a product of positive semidefinite operators. Define the total weights and trace expression as
\begin{equation}\label{supp:eq:Chengblocktotals}
 s\coloneqq\sum_{j=0}^{\infty}s_j=\Tr(A+B),\qquad
 e\coloneqq\mathsf e(A,B)=\sum_{j=0}^{\infty}e_j,\qquad
 q\coloneqq\sum_{j=0}^{\infty}q_j.
\end{equation}
The equality for $e$ follows from~\eqref{supp:eq:binarycost} and additivity of the trace norm on direct sums. The finite-dimensional inequality gives $0\le q_j\le e_j\le s_j/2$, so all three sums are finite. If $s=0$ the result is immediate; otherwise sum~\eqref{supp:eq:Cheng} over blocks to obtain
\begin{equation}\label{supp:eq:Chengblocksum}
 q\le e-\sum_{\substack{j\ge0\\s_j>0}}\frac{e_j^2}{s_j}.
\end{equation}
For a finite set $F$ of indices with $s_j>0$, Cauchy--Schwarz gives
$\bigl(\sum_{j\in F}e_j\bigr)^2\le\bigl(\sum_{j\in F}s_j\bigr)\bigl(\sum_{j\in F}e_j^2/s_j\bigr)$.
Letting these sets increase to all such indices, monotone convergence yields
\begin{equation}\label{supp:eq:ChengblockCS}
 e^2\le s\sum_{\substack{j\ge0\\s_j>0}}\frac{e_j^2}{s_j}.
\end{equation}
The sum is finite because $e_j^2/s_j\le s_j/4$. Equations~\eqref{supp:eq:Chengblocksum}--\eqref{supp:eq:ChengblockCS} prove $q\le e(1-e/s)$, the first bound in~\eqref{supp:eq:Cheng}. Finally, for any effect $T$, its diagonal blocks satisfy $0\le T_j\le I_j$ and determine the testing cost against block-diagonal $A,B$. Summing the finite-dimensional test bounds therefore proves~\eqref{supp:eq:Chengtest}. Only bounded blockwise measurements and convergent nonnegative sums are used; a bounded inverse on the full Fock space is unnecessary.

\subsection{The decoder and the exact finite-block coding bound}\label{supp:subsec:decoder}
We construct one measurement for the entire codebook, including messages assigned different photon numbers. Its random-code average will prove the existence of a deterministic code with the prescribed moments. We distinguish the completed POVM from its support-restricted formula before bounding its error.
Fix $n\ge1$, $N>0$, and a list of nonnegative integers $k_1,\ldots,k_M$, such that $M\ge2$. Independently choose Haar-distributed unit vectors $\ket{u_m}$ and transmit $\ket{u_m;k_m}$. The received states and their sum are defined as
\begin{equation}\label{supp:eq:receivedcodebook}
 W_m\coloneqq\cG_{\kappa,\nu}^{\otimes n}(\kb{u_m;k_m}),\qquad Z\coloneqq\sum_{m=1}^M W_m.
\end{equation}
The receiver knows the codebook but not the transmitted message or its assigned $k_m$. One PGM decodes all messages. The $W_m$ need not commute with one another, but each is block diagonal in total photon number by the phase-invariance argument in Corollary~\ref{supp:cor:hockey}. Write $W_{m,j}\coloneqq\Pi_{n,j}W_m\Pi_{n,j}$ and $Z_j\coloneqq\sum_{m=1}^M W_{m,j}$. Each block acts on a finite-dimensional space. On that space define
\begin{equation}\label{supp:eq:PGMblock}
 \Lambda_{m,j}^{\circ}\coloneqq Z_j^{-1/2}W_{m,j}Z_j^{-1/2},\qquad
 \sum_{m=1}^M\Lambda_{m,j}^{\circ}=\Pi_{\operatorname{supp}Z_j}.
\end{equation}
The inverse is zero on the kernel. Since $W_{m,j}\le Z_j$, each effect lies between zero and the identity. The bounded direct sums
\begin{equation}\label{supp:eq:actualPGM}
 \Lambda_m^{\circ}\coloneqq\bigoplus_{j=0}^\infty\Lambda_{m,j}^{\circ}
\end{equation}
therefore exist. Define the completed decoding measurement by
\begin{equation}\label{supp:eq:completedPGM}
 P_Z\coloneqq\bigoplus_{j=0}^{\infty}\Pi_{\operatorname{supp}Z_j},\qquad
 \Lambda_m\coloneqq\Lambda_m^{\circ}+\ind_{m=1}(I-P_Z),
 \qquad \sum_{m=1}^M\Lambda_m=I.
\end{equation}
Every $W_m$ is supported on $P_Z$, so $\Tr[\Lambda_mW_m]=\Tr[\Lambda_m^{\circ}W_m]$. The circle denotes the support-restricted effects; its absence denotes the completed POVM. The blockwise construction~\eqref{supp:eq:PGMblock}--\eqref{supp:eq:completedPGM} never requires a bounded inverse on the full Fock space.

For a fixed realized codebook, set
\begin{equation}
R_m\coloneqq\sum_{\substack{\ell=1\\\ell\ne m}}^MW_\ell.    
\end{equation}
The support property and \eqref{supp:eq:PGMblock} give
\begin{equation}\label{supp:eq:PGMerror}
\begin{aligned}
 e_m&\coloneqq1-\Tr[\Lambda_mW_m]\\
 &=\sum_{j=0}^\infty\Tr\!\left[W_{m,j}Z_j^{-1/2}(Z_j-W_{m,j})Z_j^{-1/2}\right]\\
 &\le\mathsf e(W_m,R_m)\le\Tr[(I-T_m)W_m]+\sum_{\substack{\ell=1\\\ell\ne m}}^M\Tr[T_mW_\ell]
\end{aligned}
\end{equation}
Here $\mathsf e$ is the binary cost~\eqref{supp:eq:binarycost}. The equality uses the support identity in~\eqref{supp:eq:PGMblock}; the first inequality is Lemma~\ref{supp:lem:Cheng}. The last inequality holds for \emph{every} effect $T_m$, by the infimum defining $\mathsf e$. There is no need to assume that $T_m$ is block diagonal. In fact, for any positive trace-class $X=\bigoplus_{j=0}^{\infty}X_j$,
\begin{equation}\label{supp:eq:testdiagonalblocks}
 \Tr[T_mX]=\sum_{j=0}^{\infty}\Tr[T_{m,j}X_j],\qquad
 T_{m,j}\coloneqq\Pi_{n,j}T_m\Pi_{n,j},\qquad 0\le T_{m,j}\le I_j.
\end{equation}
This follows by summing diagonal matrix elements in the occupation basis; the sum converges because it is bounded by $\Tr X$. Apply it to $W_m$ and $R_m$. Off-diagonal blocks of $T_m$ contribute no trace, and the different tests $T_m$ need not form a POVM.

Define the exact averaged competing operator and its testing cost by
\begin{equation}\label{supp:eq:competingaverage}
 \overline R_m\coloneqq\sum_{\substack{\ell=1\\\ell\ne m}}^M\overline\omega_{n,k_\ell},\qquad
 a_m\coloneqq\mathsf e(\omega_{n,k_m},\overline R_m),\qquad
 \overline a\coloneqq\frac1M\sum_{m=1}^M a_m.
\end{equation}
These quantities depend only on the photon-number list and the channel, not on a realized random codebook.

\begin{theorem}[PGM coding with prescribed photon numbers]\label{supp:thm:PGMcode}
Let $n\ge1$, $M\ge2$, and $k_1,\ldots,k_M\in\mathbb N_0$. For the channel in \eqref{supp:eq:GaussianWeyl}, the signals in \eqref{supp:eq:numbercoherent}, and the costs $a_m,\overline a$ in \eqref{supp:eq:competingaverage}, there exists a code in the sense of \eqref{supp:eq:codeerror}, with the prescribed photon-number list $k_1,\ldots,k_M$ and completed decoder~\eqref{supp:eq:completedPGM}, such that
\begin{equation}\label{supp:eq:exactPGM}
 \varepsilon_n\le\frac1M\sum_{m=1}^M a_m\left(1-\frac{a_m}{M}\right)
 \le\overline a\left(1-\frac{\overline a}{M}\right)\le\overline a.
\end{equation}
In particular, the same code can be chosen to satisfy every weaker bound obtained below from the right side of \eqref{supp:eq:exactPGM}. Its mean and variance of total input photon number are exactly the mean and variance of the uniform distribution on $k_1,\ldots,k_M$.
\end{theorem}
\begin{proof}
Let $\mathsf U\coloneqq(u_1,\ldots,u_M)$ denote the independently drawn code directions. In this proof $\E_{\mathsf U}$ averages over this random codebook, while $M^{-1}\sum_{m=1}^M$ averages over the uniformly distributed message. Conditional on $u_m$, only the other directions remain random. Independence and~\eqref{supp:eq:averageoutput} give
\begin{equation}\label{supp:eq:conditionalcompetitor}
 \E_{\mathsf U}[R_m\mid u_m]=\overline R_m.
\end{equation}
Combining \eqref{supp:eq:PGMerror} with \eqref{supp:eq:binaryconcavity} gives
\begin{equation}\label{supp:eq:conditionalPGM}
 \E_{\mathsf U}[e_m\mid u_m]\le\mathsf e(W_m,\overline R_m).
\end{equation}
The right side equals $a_m$. Choose a mode matrix $U_m$ with first column $u_m$ and its Fock-space unitary $\widehat U_m$ from~\eqref{supp:eq:passiveunitary}. Equation~\eqref{supp:eq:representativerotation} gives $W_m=\widehat U_m\omega_{n,k_m}\widehat U_m^\dagger$, while~\eqref{supp:eq:averageoutput} gives $\widehat U_m^\dagger\overline R_m\widehat U_m=\overline R_m$. Unitary invariance of the binary cost~\eqref{supp:eq:binarycost} therefore proves the assertion. Taking expectation over $u_m$ as well, and then averaging over the message index, gives $\E_{\mathsf U}\varepsilon_n\le\overline a$.

For the stronger first inequality in \eqref{supp:eq:exactPGM}, use the first bound in \eqref{supp:eq:Cheng}. Here $\Tr(W_m+R_m)=M$. Also
$0\le\mathsf e(W_m,R_m)\le\min\{1,M-1\}=1$ by the tests $T=0$ and $T=I$. The function $f_M(x)\coloneqq x(1-x/M)$ is concave and nondecreasing on $[0,1]$ for $M\ge2$, because its first and second derivatives are $1-2x/M\ge0$ and $-2/M<0$. Conditional Jensen, \eqref{supp:eq:binaryconcavity}, and monotonicity therefore give
\begin{equation}
\begin{aligned}
 \E_{\mathsf U}[e_m\mid u_m]
 &\le\E_{\mathsf U}\!\left[f_M(\mathsf e(W_m,R_m))\mid u_m\right]\\
 &\le f_M\!\left(\E_{\mathsf U}[\mathsf e(W_m,R_m)\mid u_m]\right)
 \le f_M(a_m).
\end{aligned}
\end{equation}
Average this inequality over $m$. Another application of Jensen gives
$M^{-1}\sum_{m=1}^M f_M(a_m)\le f_M(\overline a)$.
The expectation is over $\mathsf U$. If every realized codebook had larger error than this bound, its expectation would also be larger. Therefore at least one deterministic realization attains~\eqref{supp:eq:exactPGM}.

Finally, every transmitted state in message position $m$ is an eigenstate of $\widehat N_n$ with eigenvalue $k_m$. Consequently every realization has first moment $M^{-1}\sum_{m=1}^M k_m$ and second moment $M^{-1}\sum_{m=1}^M k_m^2$. This proves the exact moment statement and avoids any need for expurgation.
\end{proof}

\subsection{Unit-coefficient information-spectrum bounds}\label{supp:subsec:thresholdbounds}
Theorem~\ref{supp:thm:PGMcode} already supplies a deterministic code, but its bound involves the exact competing operator $\overline R_m$ from~\eqref{supp:eq:competingaverage}. We now use thermal domination~\eqref{supp:eq:averagedomination} to express that bound through the common likelihood $L_{n,k}$ and its cumulative distribution~\eqref{supp:eq:thresholdCDF}. This yields~\eqref{supp:eq:randomcoding}, which is the form to which Lemma~\ref{supp:lem:CLT} applies. The exact cost is retained for numerical bounds in Section~\ref{supp:app:finite}. Define
\begin{equation}\label{supp:eq:zetadef}
 \zeta_{n,m}\coloneqq\sum_{\substack{\ell=1\\\ell\ne m}}^M\pi_n(k_\ell)^{-1},\qquad
 c_n\coloneqq\max_{1\le m\le M}\pi_n(k_m)^{-1},\qquad
 \zeta_n\coloneqq(M-1)c_n.
\end{equation}
Thermal domination~\eqref{supp:eq:averagedomination}, summed over the competitors in~\eqref{supp:eq:competingaverage}, gives $\overline R_m\le\zeta_{n,m}\sigma_n\le\zeta_n\sigma_n$. Monotonicity of the binary cost and commutativity of $\omega_{n,k_m}$ with $\sigma_n$ give
\begin{equation}\label{supp:eq:clippedPGM}
\begin{aligned}
 a_m
 &\le\mathsf e(\omega_{n,k_m},\zeta_{n,m}\sigma_n)\\
 &=\E\!\left[\min\{1,\zeta_{n,m}2^{-L_{n,k_m}}\}\right]
 \le\E\!\left[\min\{1,\zeta_n2^{-L_{n,k_m}}\}\right].
\end{aligned}
\end{equation}
The expectations in~\eqref{supp:eq:clippedPGM} are with respect to the eigenvalue distribution of $\omega_{n,k_m}$ from~\eqref{supp:eq:loglikelihooddefinition}; the codebook has already been averaged out. To verify the equality, on a common eigendirection with eigenvalues $w>0$ and $s>0$, its contribution is $\min\{w,\zeta s\}=w\min\{1,\zeta2^{-\log_2(w/s)}\}$. Directions with $w=0$ contribute zero. Summing proves the formula. Thus the clipped likelihood expression is an exact binary cost after the thermal comparison, not merely a Gaussian approximation.

For arbitrary real thresholds $\gamma_m$, split the expectation in~\eqref{supp:eq:clippedPGM} into the events $L_{n,k_m}\le\gamma_m$ and $L_{n,k_m}>\gamma_m$. The integrand is at most one on the first event. On the second, it is at most $\zeta_{n,m}2^{-\gamma_m}$. Therefore
\begin{equation}\label{supp:eq:thresholdcost}
 \begin{aligned}
 a_m&\le F_{n,k_m}(\gamma_m)
 +\zeta_{n,m}2^{-\gamma_m}\Prb_{\omega_{n,k_m}}\{L_{n,k_m}>\gamma_m\}\\
 &\le F_{n,k_m}(\gamma_m)+\zeta_{n,m}2^{-\gamma_m},
 \end{aligned}
\end{equation}
where $F_{n,k_m}$ is defined in~\eqref{supp:eq:thresholdCDF}. The deterministic code supplied by Theorem~\ref{supp:thm:PGMcode} has error $\varepsilon_n\le\overline a=M^{-1}\sum_{m=1}^M a_m$ by~\eqref{supp:eq:exactPGM}. Averaging~\eqref{supp:eq:thresholdcost} over messages thus yields
\begin{equation}\label{supp:eq:individualthresholds}
 \varepsilon_n\le\frac1M\sum_{m=1}^M
 \left[F_{n,k_m}(\gamma_m)+\zeta_{n,m}2^{-\gamma_m}\right].
\end{equation}
In particular, a common threshold gives the simpler one-shot bound
\begin{equation}\label{supp:eq:randomcoding}
 \varepsilon_n\le\frac1M\sum_{m=1}^M F_{n,k_m}(\gamma)
 +(M-1)c_n2^{-\gamma}.
\end{equation}
The sharper right sides in \eqref{supp:eq:exactPGM} and \eqref{supp:eq:clippedPGM} can always be retained instead. For $M=1$ the single decoding effect $I$ has zero error; the logarithmic thresholds below are only used for $M\ge2$.

The binary analysis tests corresponding to \eqref{supp:eq:randomcoding} are
\begin{equation}\label{supp:eq:PGManalysistests}
 T_m\coloneqq\{W_m>2^\gamma\sigma_n\},\qquad
 \Tr[(I-T_m)W_m]=F_{n,k_m}(\gamma),\qquad
 \Tr[T_m\sigma_n]\le2^{-\gamma}.
\end{equation}
Here $F_{n,k_m}(\gamma)=\Prb_{\omega_{n,k_m}}\{L_{n,k_m}\le\gamma\}$ is the cumulative distribution function~\eqref{supp:eq:thresholdCDF}; the representative rotation~\eqref{supp:eq:representativerotation} preserves it. The false-acceptance term against each independent competitor is bounded by averaging that competitor and applying~\eqref{supp:eq:averagedomination}; this is the same comparison already used in~\eqref{supp:eq:clippedPGM}--\eqref{supp:eq:thresholdcost}. The tests analyze the PGM but are not its effects.

The factor $c_n\coloneqq\max_{1\le m\le M}\pi_n(k_m)^{-1}$ in~\eqref{supp:eq:zetadef} bounds every averaged competitor by the thermal reference. Equation~\eqref{supp:eq:localthermal} gives $c_n=O(\sqrt n)$ when the scaled offsets $(k_m-nN)/\sqrt n$ lie in a fixed bounded set. To make the interference term in~\eqref{supp:eq:randomcoding} at most $1/n$, choose, for $n\ge2$,
\begin{equation}\label{supp:eq:PGMthreshold}
 \gamma_n\coloneqq\log_2\bigl((M_n-1)c_n\bigr)+\log_2n
 =\log_2 M_n+\tfrac32\log_2n+O(1).
\end{equation}
The last equality uses \eqref{supp:eq:localthermal} for a fixed finite set of scaled photon numbers. Equation~\eqref{supp:eq:randomcoding} then becomes
\begin{equation}
 \varepsilon_n\le\frac1{M_n}\sum_{m=1}^{M_n} F_{n,k_m}(\gamma_n)+\frac1n.
\end{equation}
The spectral error and interference term both have coefficient one. Because $\gamma_n-\log_2M_n=o(\sqrt n)$, the first- and second-order coefficients are unchanged. An $O(\log n)$ threshold cost alone would not prove an $O(\log n)$ coding remainder: the probability approximation and exact enforcement of moments must have matching accuracy. Lemma~\ref{supp:lem:CLT} and Sections~\ref{supp:sec:quantitativerounding}--\ref{supp:sec:logach} provide those estimates. The coefficient of the logarithmic term remains undetermined.

\subsection{Enforcing the mean--variance constraints with a quantitative rounding estimate}\label{supp:sec:quantitativerounding}
Lemma~\ref{supp:lem:scalar} specifies real offsets and probabilities. A code needs integer photon numbers and an integer number of messages at each setting. We round the number of messages first, then choose the two photon totals for those actual proportions. This order enforces both bounds in~\eqref{supp:eq:constraints} while changing each target by only $O(1)$ photons.

For $V>0$, let $p\in(0,1)$ be the optimal probability on the higher offset and let $D\coloneqq\sqrt{V/[p(1-p)]}$ be the separation between offsets. The zero mean and variance $V$ give $s_-\coloneqq-pD$ and $s_+\coloneqq(1-p)D$. Of the $M_n$ messages assign $m_n\coloneqq\lfloor pM_n\rfloor$ to the higher photon total, a fraction $p_n\coloneqq m_n/M_n$. Under Theorem~\ref{supp:thm:main}, $C(N)>0$, so the code sizes used in~\eqref{supp:eq:errorlimit} and~\eqref{supp:eq:logMchoice} grow exponentially. In particular $0<p_n<1$ for all sufficiently large $n$. Define the integer separation and the two photon totals by
\begin{equation}\label{supp:eq:quantitativerounding}
 D_n\coloneqq\left\lfloor\sqrt{\frac{nV}{p_n(1-p_n)}}\right\rfloor,\qquad
 k_{n,-}\coloneqq\lfloor nN-p_nD_n\rfloor,\qquad
 k_{n,+}\coloneqq k_{n,-}+D_n .
\end{equation}
The separation sets the variance, and translating both totals by the same amount sets the mean. Indeed, the photon count $K_n$ of a uniformly chosen message obeys
\begin{equation}\label{supp:eq:roundingvariance}
 \E K_n=k_{n,-}+p_nD_n\le nN,\qquad
 \Var(K_n)=p_n(1-p_n)D_n^2\le nV .
\end{equation}
Since $|p_n-p|\le M_n^{-1}$ and the function $u\mapsto\sqrt{V/[u(1-u)]}$ has bounded derivative near the fixed $p$, we have $D_n=\sqrt n\,D+O(1+\sqrt n/M_n)$. Since $D>0$ and $N>0$, the two totals are distinct and nonnegative for all sufficiently large $n$. Both totals obey
\begin{equation}\label{supp:eq:offsetrounding}
 (k_{n,\pm}-nN)/\sqrt n=s_\pm+O(n^{-1/2}).
\end{equation}
For $V=0$, setting $k_n\coloneqq\lfloor nN\rfloor$ for every message gives zero variance and the same offset accuracy with $s=0$. Below, $(s_j,p_j)_{j=1}^d$ denotes these offsets and probabilities, with $d=2$ for $V>0$ and $d=1$ for $V=0$.

For a fixed $r\in\mathbb R$, choose an attaining probability distribution for $\mathcal E(r;N,V)$ using Lemma~\ref{supp:lem:scalar}, and set $M_n\coloneqq\lceil2^{nC(N)+r\sqrt n}\rceil$. Apply the PGM bound~\eqref{supp:eq:randomcoding} with threshold~\eqref{supp:eq:PGMthreshold}. The threshold equals $nC(N)+r\sqrt n+O(\log n)$, so its normalized offset differs from $r$ by $O((\log n)/\sqrt n)$ and remains in a fixed compact interval. The photon numbers~\eqref{supp:eq:quantitativerounding} lie in $\mathcal B_n$ from~\eqref{supp:eq:bandandscale} for large $n$. Equation~\eqref{supp:eq:quantitativecentral}, the bounded derivative of $\Phi$, and~\eqref{supp:eq:offsetrounding} give
\begin{equation}\label{supp:eq:quantitativeacherror}
 \varepsilon^*(n,M_n,N,V)
 \le\sum_{j=1}^d p_j\Phi\!\left(\frac{r-\lambda s_j}{\sqrt{\vph(N)}}\right)
       +O\!\left(\frac{\log n}{\sqrt n}\right)
 =\mathcal E(r;N,V)+O\!\left(\frac{\log n}{\sqrt n}\right).
\end{equation}
The interference term $1/n$ and the exponentially small message-count error are included in the remainder. For fixed $r$, choose one minimizing distribution once and keep its finite support fixed as $n$ grows. Its support size and locations may affect the constants but introduce no further $n$ dependence. Combining~\eqref{supp:eq:quantitativeacherror} with the infimum-over-codes version of~\eqref{supp:eq:quantitativeconverseerror} gives
\begin{equation}\label{supp:eq:optimalerrorbound}
 \left|\varepsilon^*(n,M_n,N,V)-\mathcal E(r;N,V)\right|
 \le D_r\frac{\log_2n}{\sqrt n}\qquad(n\ge n_r).
\end{equation}
This proves the quantitative error statement~\eqref{supp:eq:errorlimit}. The constants are allowed to depend on the fixed channel, $N,V$, and $r$; they are not evaluated finite-block error bars.

\subsection{A logarithmic backoff achieves the prescribed error}\label{supp:sec:logach}
To prove the achievable side of the $O(\log n)$ code-size expansion~\eqref{supp:eq:ratetheorem}, fix the root $r_*\coloneqq r_\varepsilon(N,V)$ defined by~\eqref{supp:eq:rroot}. Choose one centered finite-support distribution attaining $\mathcal E(r_*;N,V)$ in~\eqref{supp:eq:Edef}, as given by Lemma~\ref{supp:lem:scalar}. With its probabilities and offsets, define
\begin{equation}\label{supp:eq:fixedoptimizerprofile}
 H_*(r)\coloneqq\sum_{j=1}^d p_j\Phi\!\left(\frac{r-\lambda s_j}{\sqrt{\vph(N)}}\right),\qquad
 H_*(r_*)=\varepsilon.
\end{equation}
Its derivative is the positive finite sum
$\frac{\partial}{\partial r}H_*(r)=\sum_{j=1}^d p_j\varphi((r-\lambda s_j)/\sqrt{\vph(N)})/\sqrt{\vph(N)}$.
It has a positive minimum $c_*$ on $[r_*-1,r_*+1]$. We keep this optimizer fixed as $n$ changes; no continuity of optimizing support points is required.

The error of a code at the limiting root need not already be at most $\varepsilon$ at finite $n$. We lower its information threshold by $A_-\log_2n$ bits, with a fixed $A_->2$ chosen after the approximation constants have been bounded. Define
\begin{equation}\label{supp:eq:logMchoice}
 M_n\coloneqq\left\lfloor2^{nC(N)+r_*\sqrt n-A_-\log_2 n}\right\rfloor.
\end{equation}
Use the moment construction~\eqref{supp:eq:quantitativerounding}. The factor $c_n$ defined in~\eqref{supp:eq:zetadef} is $O(\sqrt n)$ by~\eqref{supp:eq:localthermal}, because~\eqref{supp:eq:offsetrounding} keeps every scaled photon-number offset in one fixed bounded interval. Hence the PGM threshold obeys, for sufficiently large $n$,
\begin{equation}\label{supp:eq:logachthreshold}
 \gamma_n=\log_2((M_n-1)c_n)+\log_2 n
 \le nC(N)+r_*\sqrt n-(A_--2)\log_2 n.
\end{equation}
The choice of $2$ absorbs the $\tfrac32\log_2n+O(1)$ threshold cost. The same quantitative likelihood and rounding estimates as in~\eqref{supp:eq:quantitativeacherror} give, with a constant $B_*$ independent of $A_-$,
\begin{equation}\label{supp:eq:logacherror}
 \begin{aligned}
 \varepsilon_n
 &\le H_*\!\left(r_*-(A_--2)\frac{\log_2 n}{\sqrt n}\right)
       +B_*\frac{\log_2 n}{\sqrt n}\\
 &\le\varepsilon-[c_*(A_--2)-B_*]\frac{\log_2 n}{\sqrt n}.
 \end{aligned}
\end{equation}
For any fixed $A_-$ the argument of $H_*$ eventually lies in the specified compact interval, so the constants in Lemma~\ref{supp:lem:CLT} can be fixed before choosing $A_-$. Likewise $M_n\ge2^{nC(N)/2}$ eventually, so the message-count rounding errors can be bounded independently of $A_-$; only the starting blocklength may depend on the chosen backoff. Taking $A_->2+B_*/c_*$ proves $\varepsilon_n\le\varepsilon$ for all sufficiently large $n$. Finally, $\log_2\lfloor2^x\rfloor\ge x-1$ for $x\ge1$, so~\eqref{supp:eq:logMchoice} proves
\begin{equation}\label{supp:eq:logachrate}
 \log_2M^*(n,\varepsilon,N,V)
 \ge nC(N)+r_\varepsilon(N,V)\sqrt n-A_-\log_2 n-1.
\end{equation}
This argument also covers $V=0$ with its single offset. It proves a logarithmic backoff, not a claim that the limiting root alone is a finite-block achievable rate.

\paragraph{Completion of the coding theorem.}
The limiting-error upper bound~\eqref{supp:eq:quantitativeacherror} and converse~\eqref{supp:eq:quantitativeconverseerror} prove~\eqref{supp:eq:errorlimit}. Separately, combining the quantitative rate bounds~\eqref{supp:eq:logconverserate} and~\eqref{supp:eq:logachrate} gives
\begin{equation}\label{supp:eq:logremainderbound}
 \left|\log_2M^*(n,\varepsilon,N,V)
       -nC(N)-\sqrt n\,r_\varepsilon(N,V)\right|
 \le B\log_2 n\qquad(n\ge n_0),
\end{equation}
for finite $B,n_0$ depending on the fixed $\kappa,\nu,N,V,\varepsilon$. For example, after increasing $n_0$ to at least two, take $B\ge\max\{A_+,A_-+1\}$ to absorb the one-bit integer-rounding cost. This proves the strengthened rate statement~\eqref{supp:eq:ratetheorem}.

The estimates leading to~\eqref{supp:eq:logremainderbound} have compatible precision: the likelihood approximation costs $O((\log n)/\sqrt n)$ by~\eqref{supp:eq:quantitativecentral}--\eqref{supp:eq:quantitativeglobal}; the construction changes the scaled offsets by $O(n^{-1/2})$ in~\eqref{supp:eq:offsetrounding}; the PGM interference is $1/n$ at~\eqref{supp:eq:PGMthreshold}; and input truncation and the explicit testing terms in~\eqref{supp:eq:convCDF} cost $O(n^{-1/2})$ and $O(n^{-1})$, respectively. The positive slopes in~\eqref{supp:eq:fixedoptimizerprofile} and~\eqref{supp:eq:localerrorslope} convert these probability errors into logarithmic rate corrections. The result does not identify a coefficient of $\log n$, an $O(1)$ remainder, or constants uniform near a degenerate channel. It is not a numerically calibrated error bar for the rate plots.

\subsection{Several populated Fock-state inputs}\label{supp:subsec:multimodefock}
The construction above places every photon of a codeword in one input mode before passive interferometry. We now show that this concentration is unnecessary for attaining the first two terms in~\eqref{supp:eq:ratetheorem}. Each selected total photon number can be divided arbitrarily among a fixed number of input modes. The average encoded state remains unchanged. A coupling of output photon counts changes the information threshold by only $O(\log n)$ outside an event of probability $O(n^{-1})$. These two facts let us reuse the decoder, moment rounding, and logarithmic backoff of Sections~\ref{supp:subsec:decoder}--\ref{supp:sec:logach}.

\begin{proposition}[Arbitrary photon allocation among finitely many input modes]\label{supp:prop:multimodefock}
Fix $\kappa>0$, $\nu\ge\max\{0,\kappa-1\}$, $N>0$, $0\le V<\infty$, and $0<\varepsilon<1$, with $(\kappa,\nu)\ne(1,0)$. Consider $n$ independent uses of the bosonic Gaussian channel~\eqref{supp:eq:GaussianWeyl}, with the code definition~\eqref{supp:eq:codeerror} and moment constraints~\eqref{supp:eq:constraints}. Let $d_{\mathrm{in}}\ge1$ be a fixed integer independent of $n$. With $C(N)$ from~\eqref{supp:eq:capacitydefs} and $r_\varepsilon(N,V)$ from~\eqref{supp:eq:rroot}, there are constants $B>0$ and $n_0\ge\max\{2,d_{\mathrm{in}}\}$, depending only on these fixed parameters, such that the message count
\begin{equation}\label{supp:eq:multimodefocksize}
 M_n\coloneqq\left\lfloor
   2^{nC(N)+\sqrt n\,r_\varepsilon(N,V)-B\log_2n}
 \right\rfloor
\end{equation}
is achievable for every $n\ge n_0$ as follows. Assign the two photon totals in~\eqref{supp:eq:quantitativerounding} to the $M_n$ messages when $V>0$, using the optimizing probability at $r_\varepsilon(N,V)$; when $V=0$, assign $\lfloor nN\rfloor$ to every message. Denote the total assigned to message $m$ by $k_m$. For every choice of nonnegative integers $k_{m,1},\ldots,k_{m,d_{\mathrm{in}}}$ satisfying $\sum_{i=1}^{d_{\mathrm{in}}}k_{m,i}=k_m$, there are passive interferometers $\widehat U_m$ and a collective decoding POVM with average error at most $\varepsilon$ for the signals
\begin{equation}\label{supp:eq:multimodefocksignals}
 \ket{\psi_m}\coloneqq
 \widehat U_m\ket{k_{m,1},\ldots,k_{m,d_{\mathrm{in}}},0,\ldots,0}.
\end{equation}
The constants $B,n_0$ are uniform over all these photon allocations. Zero occupations are permitted, so $d_{\mathrm{in}}$ bounds the number of populated inputs.
\end{proposition}

\begin{proof}
\emph{Step 1: the averaged output and the moments.}
Fix one allocation $\boldsymbol k=(k_1,\ldots,k_{d_{\mathrm{in}}},0,\ldots,0)$ of total $k$. Its average under normalized Haar measure on $U(n)$ is
\begin{equation}\label{supp:eq:multimodefocktwirl}
 \int_{U(n)}\widehat U\kb{\boldsymbol k}\widehat U^\dagger\,dU
 =\frac{\Pi_{n,k}}{d_{n,k}}.
\end{equation}
Indeed, the integral has trace one, is supported on $\mathcal H_{n,k}$, and commutes with every passive unitary. The occupation-transfer argument following~\eqref{supp:eq:occupationtransfer} therefore makes it scalar on this sector. Consequently, the averaged channel output and its thermal domination are exactly~\eqref{supp:eq:averageoutput} and~\eqref{supp:eq:averagedomination}. Draw the interferometers independently for different messages. Passive unitaries preserve total photon number, so every resulting codebook has the same photon moments~\eqref{supp:eq:roundingvariance} as the original construction.

\emph{Step 2: a coupling of the likelihoods.}
We compare the divided-input output with $\omega_{n,k}$ from~\eqref{supp:eq:omegadef}. Let $p_\nu\coloneqq q_0$ be the thermal count distribution, where $q_k$ is defined in~\eqref{supp:eq:explicitq}; at $\nu=0$, $p_0$ is concentrated at zero. The output from $\ket{\boldsymbol k}$ is diagonal, with probability mass function
\begin{equation}\label{supp:eq:multimodefockprobabilities}
 Q_{n,\boldsymbol k}(\boldsymbol j)\coloneqq
 \prod_{i=1}^{d_{\mathrm{in}}}q_{k_i}(j_i)
 \prod_{i=d_{\mathrm{in}}+1}^{n}p_\nu(j_i),
 \qquad \boldsymbol j\in\mathbb N_0^n.
\end{equation}
Using the thermal-reference eigenvalues $s_{\boldsymbol j}$ in~\eqref{supp:eq:likelihoodeigenvalues}, define its log-likelihood by
\begin{equation}\label{supp:eq:multimodefocklikelihood}
 L_{n,\boldsymbol k}(\boldsymbol j)\coloneqq
 \log_2\frac{Q_{n,\boldsymbol k}(\boldsymbol j)}{s_{\boldsymbol j}}
 \quad\bigl(Q_{n,\boldsymbol k}(\boldsymbol j)>0\bigr),
 \qquad \Prb\{\boldsymbol J=\boldsymbol j\}=Q_{n,\boldsymbol k}(\boldsymbol j).
\end{equation}
Passive covariance~\eqref{supp:eq:passivecov} and thermal invariance~\eqref{supp:eq:passivethermal} preserve this likelihood distribution when the seed is rotated by $\widehat U$.

Take mutually independent thermal counts $B_1,\ldots,B_n$ with distribution $p_\nu$, and jumps $Z_1,\ldots,Z_k$ with the distribution in~\eqref{supp:eq:Jrepresentation}. Partition $\{1,\ldots,k\}$ into disjoint sets $I_1,\ldots,I_{d_{\mathrm{in}}}$ of sizes $k_1,\ldots,k_{d_{\mathrm{in}}}$, and define
\begin{equation}\label{supp:eq:multimodefockcoupling}
 J_{\mathrm s}\coloneqq B_1+\sum_{a=1}^k Z_a,
 \qquad
 J_i\coloneqq B_i+\sum_{a\in I_i}Z_a
 \quad(1\le i\le d_{\mathrm{in}}).
\end{equation}
The vectors $(J_{\mathrm s},B_2,\ldots,B_n)$ and $(J_1,\ldots,J_{d_{\mathrm{in}}},B_{d_{\mathrm{in}}+1},\ldots,B_n)$ have the correct single-input and divided-input distributions by~\eqref{supp:eq:Jrepresentation}. Their total counts agree exactly:
\begin{equation}\label{supp:eq:multimodefocktotal}
 J_{\mathrm s}+\sum_{i=2}^{n}B_i
 =\sum_{i=1}^{d_{\mathrm{in}}}J_i+\sum_{i=d_{\mathrm{in}}+1}^{n}B_i.
\end{equation}
The eigenvalue of $\sigma_n$ depends only on this total by~\eqref{supp:eq:passivethermal}, so its logarithm cancels in the coupled likelihood difference. Evaluating each likelihood on its own coupled count vector gives
\begin{equation}\label{supp:eq:multimodefockdifference}
 L_{n,\boldsymbol k}-L_{n,k}
 =\sum_{i=1}^{d_{\mathrm{in}}}\log_2q_{k_i}(J_i)
  -\log_2q_k(J_{\mathrm s})
  -\sum_{i=2}^{d_{\mathrm{in}}}\log_2p_\nu(B_i).
\end{equation}
All logarithms are evaluated on sampled supports; the last sum vanishes for $\nu=0$. There are $2d_{\mathrm{in}}$ self-information terms in~\eqref{supp:eq:multimodefockdifference}. Their count means sum to $2\kappa k+2d_{\mathrm{in}}\nu$ by~\eqref{supp:eq:Jmoments}. Applying~\eqref{supp:eq:selfinformationtail} with $t=4\log_2n$ to each term, then taking a union bound, proves
\begin{equation}\label{supp:eq:multimodefocktail}
 \Prb\!\left\{|L_{n,\boldsymbol k}-L_{n,k}|>8d_{\mathrm{in}}\log_2n\right\}
 \le\delta_{n,k}^{\mathrm{in}}
 \coloneqq\frac{2\kappa k+2d_{\mathrm{in}}\nu+4d_{\mathrm{in}}}{n^2}.
\end{equation}
No independence between the self-information terms is needed. For $k=O(n)$, the bound is $O(n^{-1})$ uniformly over its allocations. Recalling $F_{n,k}$ from~\eqref{supp:eq:thresholdCDF}, the same coupling gives, for every $t\in\mathbb R$,
\begin{equation}\label{supp:eq:multimodefockCDF}
 \Prb\{L_{n,\boldsymbol k}\le t\}
 \le F_{n,k}(t+8d_{\mathrm{in}}\log_2n)+\delta_{n,k}^{\mathrm{in}}.
\end{equation}

\emph{Step 3: transfer to the coding bound.}
The derivation of~\eqref{supp:eq:randomcoding} uses independent interferometers, the averaged-output bound, and the correct signal's likelihood. Step~1 preserves the first two inputs to that argument, and~\eqref{supp:eq:multimodefocklikelihood} supplies the third. For the signals~\eqref{supp:eq:multimodefocksignals}, define the received states as
\begin{equation}\label{supp:eq:multimodefockoutputs}
 W_m\coloneqq\cG_{\kappa,\nu}^{\otimes n}(\kb{\psi_m}).
\end{equation}
Each $W_m$ is block diagonal in total photon number, while the thermal reference $\sigma_n$ in~\eqref{supp:eq:omegadef} is scalar on each sector. Hence $[W_m,\sigma_n]=0$, and the likelihood threshold test in~\eqref{supp:eq:PGManalysistests} applies to these received states. Let $\mathsf U\coloneqq(U_1,\ldots,U_{M_n})$ denote the independent Haar-distributed interferometer matrices. The completed PGM~\eqref{supp:eq:completedPGM}, the same thermal domination factor $c_n$ from~\eqref{supp:eq:zetadef}, and the argument in~\eqref{supp:eq:randomcoding} give
\begin{equation}\label{supp:eq:multimodefockrandomcoding}
 \E_{\mathsf U}\varepsilon_n
 \le\frac1{M_n}\sum_{m=1}^{M_n}
 \Prb\{L_{n,\boldsymbol k_m}\le\gamma_n\}
 +(M_n-1)c_n2^{-\gamma_n}.
\end{equation}
Here $\boldsymbol k_m$ is the allocation assigned to message $m$, and $\gamma_n$ is the threshold in~\eqref{supp:eq:PGMthreshold}, for which the last term is $1/n$. Apply~\eqref{supp:eq:multimodefockCDF} to every summand and choose an interferometer realization with error no larger than its expectation. This gives a deterministic code obeying
\begin{equation}\label{supp:eq:multimodefockPGM}
 \varepsilon_n\le\frac1{M_n}\sum_{m=1}^{M_n}
 F_{n,k_m}(\gamma_n+8d_{\mathrm{in}}\log_2n)
 +\max_m\delta_{n,k_m}^{\mathrm{in}}+\frac1n.
\end{equation}
Keep the optimizing profile $H_*$ in~\eqref{supp:eq:fixedoptimizerprofile} fixed, and choose $B>2+8d_{\mathrm{in}}$. The threshold~\eqref{supp:eq:PGMthreshold} and the message size~\eqref{supp:eq:multimodefocksize} give
\begin{equation}\label{supp:eq:multimodefockthreshold}
 \gamma_n+8d_{\mathrm{in}}\log_2n
 \le nC(N)+r_\varepsilon(N,V)\sqrt n
       -(B-2-8d_{\mathrm{in}})\log_2n.
\end{equation}
Define the resulting reduction of the normalized rate offset as
\begin{equation}\label{supp:eq:multimodefockoffset}
 \Delta_n\coloneqq(B-2-8d_{\mathrm{in}})\frac{\log_2n}{\sqrt n}.
\end{equation}
Applying the same rounding and uniform normal-approximation estimates as in~\eqref{supp:eq:logacherror} to~\eqref{supp:eq:multimodefockPGM} yields
\begin{equation}\label{supp:eq:multimodefockprofile}
 \varepsilon_n\le
 H_*\!\left(r_\varepsilon(N,V)-\Delta_n\right)
 +B_{\mathrm{in}}\frac{\log_2n}{\sqrt n}.
\end{equation}
The constant $0<B_{\mathrm{in}}<\infty$ includes the $O(n^{-1})$ coupling error in~\eqref{supp:eq:multimodefocktail} and is uniform over photon allocations. Since $H_*(r_\varepsilon(N,V))=\varepsilon$ and its derivative is at least $c_*>0$ on the interval specified in Section~\ref{supp:sec:logach}, the mean value theorem gives, for all sufficiently large $n$,
\begin{equation}\label{supp:eq:multimodefockerror}
 \varepsilon_n
 \le\varepsilon-
 \left[c_*(B-2-8d_{\mathrm{in}})-B_{\mathrm{in}}\right]
 \frac{\log_2n}{\sqrt n}.
\end{equation}
As in Section~\ref{supp:sec:logach}, $B_{\mathrm{in}}$ can be fixed independently of $B$; only the starting blocklength changes when $B$ is chosen. Take $B>2+8d_{\mathrm{in}}+B_{\mathrm{in}}/c_*$. Then~\eqref{supp:eq:multimodefockerror} is at most $\varepsilon$ for all sufficiently large $n$, uniformly over the allocations. The exact photon moments are preserved by Step~1, completing the proof.
\end{proof}

The conclusion concerns the first two coding terms and a logarithmic remainder. It does not require the additional seeds to saturate the exact majorization comparison of Theorem~\ref{supp:thm:sectormaj}. For example, under pure loss with $0<\eta<1$, the input $\ket{1,1}$ conditioned on one surviving photon gives $(\kb{1,0}+\kb{0,1})/2$, whereas~\eqref{supp:eq:reducedcoherent} gives a pure conditional output for $\ket{u;2}$. The coupling bound~\eqref{supp:eq:multimodefocktail} shows why the extra mixing of finitely many occupied inputs does not change the optimal $\sqrt n$ coefficient. The phase-conjugating correspondence~\eqref{supp:eq:conjugatingreduction} also preserves this family: global transposition replaces $U_m$ by $\overline U_m$ and leaves every Fock seed and photon moment unchanged.

The fixed value of $d_{\mathrm{in}}$ is a substantive assumption. For pure loss, the output entropy of a product Fock seed is at most $\sum_i\log_2(k_i+1)=O(\log n)$ when $d_{\mathrm{in}}$ is fixed and $k=O(n)$. By contrast, $k\le n$ separate single-photon inputs have output entropy $k h_2(\eta)$, where $h_2(t)\coloneqq-t\log_2t-(1-t)\log_2(1-t)$ is the binary entropy. Both statements follow from the independent binomial output counts in~\eqref{supp:eq:explicitq} at $\nu=0$, and passive covariance~\eqref{supp:eq:passivecov} preserves these entropies after interferometry. When $k$ grows proportionally to $n$ and $0<\eta<1$, this distinction is of order $n$. A growing number of populated inputs therefore requires a separate analysis; it is not covered by Proposition~\ref{supp:prop:multimodefock}.


\subsection{Experimental preparation and its relation to boson sampling}\label{supp:subsec:experimentalpreparation}
Proposition~\ref{supp:prop:multimodefock} shows that the photons need not enter the encoder through a single mode. This freedom connects the communication signals~\eqref{supp:eq:multimodefocksignals} to preparations already studied in multiphoton interference and boson-sampling experiments. Table~\ref{supp:tab:experimentalplatforms} identifies the demonstrated capabilities that are relevant to preparing and testing these signals.

\begin{table}[!t]
\centering
\small
\caption{\textbf{Experimental capabilities relevant to passively distributed Fock states.} The cited demonstrations establish source, interferometer, and detection techniques; the communication theorem specifies how they would be combined with photon-number control and a collective receiver.}
\label{supp:tab:experimentalplatforms}
\begin{tabular}{@{}>{\raggedright\arraybackslash}p{0.19\linewidth}>{\raggedright\arraybackslash}p{0.39\linewidth}>{\raggedright\arraybackslash}p{0.36\linewidth}@{}}
\toprule
Capability & Experimental demonstrations & Connection to the encoding \\
\midrule
Fock-input interference
& Hong--Ou--Mandel interference,\cite{HongOuMandel1987} early boson sampling,\cite{Spring2013,Broome2013,Tillmann2013,Crespi2013} and validation of multiphoton interference.\cite{Spagnolo2014}
& Passive mixing of indistinguishable photons and measurement of the resulting output correlations. \\
\addlinespace
Reconfigurable interferometry
& Universal linear-optical circuits\cite{Carolan2015} and an integrated processor combining a single-photon source with a programmable interferometer.\cite{Maring2024}
& Message-dependent transformations of the optical modes. \\
\addlinespace
Photon sources and collection
& Heralded scattershot inputs,\cite{Bentivegna2015} quantum-dot single-photon sources,\cite{Loredo2017,Wang2017} and a 20-input-photon, 60-mode experiment.\cite{Wang2019}
& Source synchronization, indistinguishability, collection efficiency, and transmission through large optical networks. \\
\addlinespace
Higher-order Fock inputs
& Heralded preparation of number states\cite{Tiedau2019} and interference between pairs of multiphoton Fock states.\cite{Sturges2021}
& Direct preparation geometry for a fixed number of occupied inputs in Proposition~\ref{supp:prop:multimodefock}. \\
\addlinespace
Gaussian boson-sampling platforms
& Large interferometers with squeezed inputs\cite{Zhong2020} and programmable temporal-mode processing with photon-number-resolving detection.\cite{Madsen2022}
& Phase control, mode processing, and detection; preparing the fixed-number inputs requires an additional source or heralding step. \\
\bottomrule
\end{tabular}
\end{table}

The scaling in Proposition~\ref{supp:prop:multimodefock} is part of the experimental requirement: the number $d_{\mathrm{in}}$ of potentially occupied inputs remains fixed as the total photon number grows. A balanced allocation therefore requires approximately $k/d_{\mathrm{in}}$ photons per populated input. A sequence with an increasing number of single-photon inputs, common in boson sampling, is not covered by this proposition. The higher-order Fock-state experiments in Table~\ref{supp:tab:experimentalplatforms} are particularly relevant because they address occupation of individual modes by several photons.

Source preparation and decoding are separate requirements. Photon counting can characterize the prepared states and their interference, but it does not implement the collective pretty-good measurement~\eqref{supp:eq:actualPGM}. A practical communication experiment must also account for preparation probability, optical loss, mode mismatch, and repetition rate when translating the message count guaranteed by~\eqref{supp:eq:multimodefocksize} into delivered information per unit time.

\section{Boundary channels and the meaning of the information variance}\label{supp:sec:special}
Theorem~\ref{supp:thm:main} assumes positive information variance $\vph(N) > 0$. We first interpret this variance in familiar channel models, then treat the identity, replacer, and zero-energy cases directly. The final correspondence includes phase-conjugating channels without changing the mean--variance constraint \eqref{supp:eq:constraints}.

\subsection{Pure loss and the physical meaning of the dispersion}\label{supp:subsec:dispersioninterpretation}
The formula $\vph(N)$ in~\eqref{supp:eq:dispersion} contains both background-noise and signal-count terms. For pure loss ($\nu=0$), the background term vanishes, leaving the binomial survivor variance from~\eqref{supp:eq:Jmoments}, multiplied by $\beta_{\kappa N}^2$. The worked bounds in Section~\ref{supp:subsec:finitepureloss} give a complementary interpretation: surviving photons determine the dimension available to distinguish messages. Here we also record the amplifier and additive-noise substitutions for comparison.

For a quantum-limited amplifier, the vacuum environment gives \(\nu=\kappa-1\), so the signal-count variance coefficient \(\kappa N(2\nu+1-\kappa)\) in \eqref{supp:eq:dispersion} reduces to \(\kappa(\kappa-1)N\). For additive noise, \(\kappa=1\) and it reduces to \(2\nu N\). These substitutions provide simple checks of the general formula.

\subsection{Why ordinary coherent states are not generally optimal}\label{supp:subsec:coherentvariance}
The fixed-number coefficient~\eqref{supp:eq:dispersion} omits fluctuations of the transmitted photon count. We calculate the additional fluctuation for ordinary coherent inputs~\eqref{supp:eq:nmodecoherentstatedef}; Section~\ref{supp:sec:coherent} then turns this comparison into an optimal restricted coding theorem.
For the coherent-state classical--quantum channel $\alpha\mapsto\cG_{\kappa,\nu}(\kb\alpha)$, the conditional quantum relative-entropy variance averaged over an input modulation of mean energy $N$ is
\begin{equation}\label{supp:eq:cohvariance}
 \vcoh(N)\coloneqq\nu(\nu+1)(\beta_{\kappa N+\nu}-\beta_\nu)^2
 +\kappa N(2\nu+1)\beta_{\kappa N+\nu}^2.
\end{equation}
For $\nu>0$, set $d_\alpha\coloneqq\sqrt\kappa\,\alpha$ and $\rho_\alpha\coloneqq D(d_\alpha)\tau_\nu D(d_\alpha)^\dagger$, the received state in~\eqref{supp:eq:displacementcov}. The comparison state is the one-mode thermal state $\tau_{\kappa N+\nu}$, not the actual received state of every message. Using $D(d_\alpha)^\dagger aD(d_\alpha)=a+d_\alpha I$ and the logarithm of~\eqref{supp:eq:thermalbeta}, conjugation into the thermal frame gives
\begin{equation}\label{supp:eq:coherentlogdifference}
 \begin{aligned}
 D(d_\alpha)^\dagger(\log_2\rho_\alpha-\log_2\tau_{\kappa N+\nu})D(d_\alpha)
 &=c_\alpha I+(\beta_{\kappa N+\nu}-\beta_\nu)a^\dagger a
       +\beta_{\kappa N+\nu}(d_\alpha a^\dagger+\overline d_\alpha a),\\
 c_\alpha&\coloneqq\log_2\frac{\kappa N+\nu+1}{\nu+1}
                   +\beta_{\kappa N+\nu}|d_\alpha|^2.
 \end{aligned}
\end{equation}
Only products with equal numbers of creation and annihilation operators have a nonzero expectation in the number-diagonal state $\tau_\nu$. Hence
\begin{equation}\label{supp:eq:thermalquadraturemoments}
 \begin{aligned}
 \Tr[\tau_\nu a]&=\Tr[\tau_\nu a^2]=0,\qquad
 \Tr[\tau_\nu a^\dagger a]=\nu,\qquad \Tr[\tau_\nu aa^\dagger]=\nu+1,\\
 \Tr[\tau_\nu(d_\alpha a^\dagger+\overline d_\alpha a)^2]
 &=|d_\alpha|^2(2\nu+1).
 \end{aligned}
\end{equation}
The symmetrized covariance under the state $\tau_\nu$ of the linear operator
$d_\alpha a^\dagger+\overline d_\alpha a$ with the centered photon-number
operator $a^\dagger a-\nu I$ is zero because every term in the symmetrized
product contains unequal numbers of creation and annihilation operators.
Combining~\eqref{supp:eq:coherentlogdifference}
and~\eqref{supp:eq:thermalquadraturemoments} with the vanishing covariance
and the thermal photon-number variance $\nu(\nu+1)$, we obtain the
relative-entropy variance~\eqref{supp:eq:relativevariance}
\begin{equation}
\begin{aligned}
V_{\mathrm{rel}}(\rho_\alpha\Vert\tau_{\kappa N+\nu})
&=\nu(\nu+1)(\beta_{\kappa N+\nu}-\beta_\nu)^2\\
&\quad+\kappa|\alpha|^2(2\nu+1)\beta_{\kappa N+\nu}^2.
\end{aligned}
\end{equation}
Averaging over an input modulation with $\E[|\alpha|^2]=N$
gives~\eqref{supp:eq:cohvariance}. At $\nu=0$, the received state $\rho_\alpha$ is pure, and the
relative-entropy variance $V_{\mathrm{rel}}(\rho_\alpha\Vert\tau_{\kappa N})$
equals $\kappa|\alpha|^2\beta_{\kappa N}^{\,2}$ by the Poisson
photon-number variance, agreeing with the continuous limit.

Subtracting \eqref{supp:eq:dispersion} gives
\begin{equation}\label{supp:eq:dispersiondifference}
 \vcoh(N)-\vph(N)=\kappa^2N\beta_{\kappa N+\nu}^2=N \left[\frac{\partial}{\partial N}C(N) \right]^2.
\end{equation}
The difference is $N\lambda^2$, with $\lambda$ from~\eqref{supp:eq:capacityslope}: a Poisson input has photon-number variance $N$, and a small photon-number offset shifts information with slope $\lambda$. This identifies the extra fluctuation but does not alone prove the restricted coding theorem; Section~\ref{supp:sec:coherent} establishes the operational comparison.

At $V=0$, the variance identity~\eqref{supp:eq:shotnoise} forces every ordinary coherent input to be vacuum. Yet Corollary~\ref{supp:cor:zero} attains $C(N)>0$ with fixed-number signals. Thus coherent-state optimality already fails at zero variance. Section~\ref{supp:sec:coherent} determines the exact comparison at positive $V$.

\subsection{The identity channel}\label{supp:subsec:identity}
At the identity channel $(\kappa,\nu)=(1,0)$, the information variance~\eqref{supp:eq:dispersion} vanishes. We therefore use photon-sector dimensions and a one-sided variance bound, rather than divide by $\sqrt{\vph(N)}$. The following expansion treats arbitrary encodings under the same mean--variance constraint \eqref{supp:eq:constraints}.

\begin{proposition}\label{supp:prop:identity}
For the identity channel $(\kappa,\nu)=(1,0)$ in \eqref{supp:eq:GaussianWeyl}, impose \eqref{supp:eq:constraints} with $N>0$, $V\ge0$, and $0<\varepsilon<1$. With $g$ and $\beta_N$ defined in \eqref{supp:eq:capacitydefs},
\begin{equation}\label{supp:eq:identityrate}
 \log_2M^*(n,\varepsilon,N,V)
 =ng(N)+\sqrt n\,\beta_N\sqrt{\frac{V\varepsilon}{1-\varepsilon}}+o(\sqrt n).
\end{equation}
\end{proposition}
\begin{proof}
For achievability with $V>0$, choose $0<\delta<\varepsilon$ and a small strict moment slack. Use a fraction $1-\delta$ of good messages, encoded as mutually orthogonal Fock-basis vectors in a high sector
\begin{equation}
 k_+=nN+\sqrt n\,a+O(1),\qquad
 0<a<\sqrt{\frac{V\delta}{1-\delta}}.
\end{equation}
Encode the remaining fraction $\delta$ as the same Fock vector in a low sector
\begin{equation}
 k_-=nN-\sqrt n\,\frac{1-\delta}{\delta}a+O(1).
\end{equation}
The two offsets have weighted mean $(1-\delta)a-\delta(1-\delta)a/\delta=0$ and second moment $a^2(1-\delta)/\delta$. Thus the unrounded mean is $nN$, and the variance is $na^2(1-\delta)/\delta<nV$. A common fixed downward shift and sufficiently large $n$ enforce the mean after integer and message-count rounding; the strict variance slack absorbs the $O(\sqrt n)$ variance error. Decode every good message perfectly. Since every good message is decoded perfectly, the average error is at most $\delta+o(1)$. The high sector supplies $d_{n,k_+}$ mutually orthogonal states, and Stirling's formula gives
\begin{equation}
 \log_2d_{n,k_+}=ng(N)+\sqrt n\,\beta_Na+O(\log n).
\end{equation}
The factor $1/(1-\delta)$ between the total and good-message counts changes the logarithm by only $O(1)$. Let $a$ approach its upper bound and $\delta\uparrow\varepsilon$. For $V=0$, use all basis states in sector $\lfloor nN\rfloor$, giving coefficient zero and zero error.

For the converse, let $\mathsf K$ denote the total-photon-number outcome on the average input state~\eqref{supp:eq:codeerror}. Define $P_k\coloneqq\sum_{\ell=0}^k\Pi_{n,\ell}$ and $d_{\le k}\coloneqq\rank P_k=\binom{n+k}{k}$, using the sector projectors~\eqref{supp:eq:sectorprojector}. For arbitrary input states and decoding operators, the same cross-term estimate used in \eqref{supp:eq:pinching-success}, now with the trivial bound $P_k\rho_mP_k\le P_k$, yields
\begin{equation}\label{supp:eq:dimensionconverse}
 P_{\rm succ}\le\left(\sqrt{d_{\le k}/M}+\sqrt{\Prb\{\mathsf K>k\}}\right)^2.
\end{equation}
Here $P_{\rm succ}\coloneqq1-\varepsilon_n$. As in~\eqref{supp:eq:diagonalsuccessbounds}--\eqref{supp:eq:averagedcrossbound}, the low-sector contribution is at most $\Tr P_k/M$, the high-sector contribution is at most $\Prb\{\mathsf K>k\}$, and Cauchy--Schwarz bounds their cross term.

Suppose $\log_2M=ng(N)+r\sqrt n+o(\sqrt n)$ with $r>0$. Choose $0<s<r/\beta_N$ and $k\coloneqq\lfloor nN+s\sqrt n\rfloor$. The inequality $\beta_Ns<r$ puts the cutoff-sector dimension below the code size: Stirling's formula gives $\log_2(d_{\le k}/M)=(\beta_Ns-r)\sqrt n+o(\sqrt n)\to-\infty$. To obtain the required one-sided bound without a hidden concentration assumption, let $X$ be centered with variance $v$, and let $a>0$. For every $t\ge0$, Markov's inequality on $(X+t)^2$ gives
\begin{equation}
 \Prb\{X\ge a\}\le\frac{v+t^2}{(a+t)^2}.
\end{equation}
Choosing $t=v/a$ yields $\Prb\{X\ge a\}\le v/(v+a^2)$, the one-sided variance inequality. Apply this to $X=\mathsf K-\E\mathsf K$, using $\E\mathsf K\le nN$, $\Var(\mathsf K)\le nV$, and $k-nN=s\sqrt n+O(1)$. We obtain
\begin{equation}
 \limsup_{n\to\infty}\Prb\{\mathsf K>k\}\le\frac V{V+s^2}.
\end{equation}
Thus $1-\varepsilon\le V/(V+s^2)$. Letting $s\uparrow r/\beta_N$ proves $r\le\beta_N\sqrt{V\varepsilon/(1-\varepsilon)}$. The same argument rules out every $r>0$ when $V=0$. It also bounds subsequences with larger offsets by using any fixed smaller positive offset, completing the rate converse.
\end{proof}

\subsection{Replacer channels, zero energy, and phase conjugation}\label{supp:subsec:conjugating}
This subsection completes the scope of the main result. Identical outputs give an elementary message bound; for phase conjugation, an exact correspondence between chosen input states transfers the covariant-channel results.
If $\kappa=0$, the channel output is independent of the input. The success probability of an arbitrary $M$-message code is exactly $1/M$, so $M^*=\lfloor(1-\varepsilon)^{-1}\rfloor$ and both the first- and second-order coefficients are zero. If $N=0$, the nonnegativity of $\widehat N_n$ forces every input to be vacuum, giving the same conclusion for every channel.

For the phase-conjugating channel $\widetilde{\cG}_{\kappa,\nu}$ defined in \eqref{supp:eq:conjugatingchar}, consider matrix transposition $\mathsf T$ in the Fock basis. Since $a^{\mathsf T}=a^\dagger$,
\begin{equation}\label{supp:eq:transposecharacteristic}
 D(z)^{\mathsf T}=D(-\overline z),\qquad
 \chi_{\rho^{\mathsf T}}(z)=\Tr[\rho D(z)^{\mathsf T}]=\chi_\rho(-\overline z).
\end{equation}
Equations~\eqref{supp:eq:GaussianWeyl} and \eqref{supp:eq:conjugatingchar} now give, for every input state,
\begin{equation}\label{supp:eq:conjugatingreduction}
 \widetilde{\cG}_{\kappa,\nu}(\rho)=\cG_{\kappa,\nu}(\rho^{\mathsf T}).
\end{equation}
The covariant channel on the right is physical because the conjugating condition $\nu\ge\kappa$ implies \eqref{supp:eq:physical}. No unspecified phase rotation is needed in the characteristic-function conventions fixed here.

For $n$ uses, transpose every input mode. This is global matrix transposition, not a partial transpose on a subset of an entangled state. It sends every joint density operator to another density operator and is a bijection. Since both $\widehat N_n$ and $\widehat N_n^2$ are diagonal in the Fock basis,
\begin{equation}
 \Tr[\widehat N_n^j\rho^{\mathsf T}]=\Tr[(\widehat N_n^j)^{\mathsf T}\rho]
 =\Tr[\widehat N_n^j\rho],\qquad j\in\{1,2\}.
\end{equation}
Both mean and variance constraints are therefore preserved. In particular, transposing the signal~\eqref{supp:eq:numbercoherent} replaces $u$ by $\overline u$ and leaves its photon total $k$ fixed. The same two total photon numbers suffice for the phase-conjugating channel. Pair every codebook with its transposed codebook and keep the same decoder; \eqref{supp:eq:conjugatingreduction} makes the received states equal. This proves equality of coding performance for every $n,M,N,V$, not merely asymptotically. Transposition is not assumed to be a physical channel applied to an unknown state: the correspondence relates two explicitly chosen collections of classical code states.

Equation~\eqref{supp:eq:conjugatingreduction} completes the extension to phase conjugation. We next return to the encoding restriction: the variance identity~\eqref{supp:eq:dispersiondifference} motivates, but does not replace, the separate coherent-state coding proof.

\section{Coherent-state encodings and the recovery threshold}\label{supp:sec:coherent}
The unrestricted construction uses fixed-number states. We now ask what changes when a transmitter is restricted to ordinary coherent states~\eqref{supp:eq:nmodecoherentstatedef}, allowing stochastic selection of the amplitude vector as in \eqref{9i4jueue}. Their Poisson photon statistics consume part of the physical variance allowance. We derive both the first-order recovery threshold and the remaining second-order gap, using the completed bounds of Sections~\ref{supp:sec:conv} and~\ref{supp:sec:ach}.
\subsection{Definitions and statement}\label{coh:subsec:statement}
We keep the same channel, average-error criterion~\eqref{supp:eq:codeerror}, and mean–variance constraint~\eqref{supp:eq:constraints}; only the allowed encodings change. The restricted optimum below is therefore comparable with Theorem~\ref{supp:thm:main}.
Fix $N>0$, $0\le V<\infty$, $\kappa>0$, $\nu\ge\max\{0,\kappa-1\}$, and $(\kappa,\nu)\ne(1,0)$. The channel is the phase-covariant bosonic Gaussian channel $\cG_{\kappa,\nu}$ defined in~\eqref{supp:eq:GaussianWeyl}. Define $M^*_{\rm coh}(n,\varepsilon,N,V)$ by restricting each message-conditioned input to a mixture of ordinary multimode coherent states of the form~\eqref{9i4jueue}, while permitting arbitrary collective decoding. The converse allows encoder randomness in the selection of the amplitude vector \(\boldsymbol{\alpha}\). Achievability uses random codebook generation but requires no encoder randomness once the codebook has been fixed.

Use $g$, $\beta_x$, and $C(N)$ from~\eqref{supp:eq:capacitydefs}, $\lambda$ from~\eqref{supp:eq:capacityslope}, and $\vph(N)$ from~\eqref{supp:eq:dispersion}. Define the coherent-state information variance by
\begin{equation}\label{coh:eq:coeff}
 \vcoh(N)\coloneqq\vph(N)+\lambda^2N.
\end{equation}
Terms involving the absent thermal fluctuation at $\nu=0$ are interpreted by their continuous limit. Both information variances are positive in the stated nondegenerate setting. Analogous to the unrestricted error function
\begin{equation}
    \mathcal E(r;N,V)=\min_{\substack{\E S\leq 0\\\Var(S)\le V}}
  \E\Phi\!\left(\frac{r-\lambda S}{\sqrt{\vph(N)}}\right)
\end{equation}
defined in~\eqref{supp:eq:Edef}, we define its coherent-state counterpart by
\begin{equation}\label{coh:eq:errors}
\begin{aligned}
 \mathcal E_{\rm coh}(r;N,V)&\coloneqq
 \min_{\substack{\E T\leq 0\\\Var(T)\le V-N}}
  \E\Phi\!\left(\frac{r-\lambda T}{\sqrt{\vcoh(N)}}\right),\quad V\ge N.
\end{aligned}
\end{equation}
Lemma~\ref{supp:lem:scalar} applies to both minimizations above. In particular, each minimum is attained, is continuous and strictly increasing in $r$, and ranges from zero to one. Also, by Lemma~\ref{supp:lem:scalar},  replacing the inequality constraints in both minimizations by equalities leaves the values unchanged. 

\begin{theorem}[Coherent-state-restricted coding]\label{coh:thm:coherent}
For the coherent-state codes with the total-photon-number constraints \eqref{supp:eq:constraints}, let $N>0$, $V\ge0$, and $0<\varepsilon<1$. Let the channel \eqref{supp:eq:GaussianWeyl} satisfy \eqref{supp:eq:physical}, with $\kappa>0$ and $(\kappa,\nu)\ne(1,0)$. With $C(N)$ from~\eqref{supp:eq:capacitydefs},
\begin{equation}\label{coh:eq:first}
 \lim_{n\to\infty}\frac1n\log_2M^*_{\rm coh}(n,\varepsilon,N,V)
 =C(\min\{N,V\}).
\end{equation}
For every fixed finite $V\ge N$, let $r_{\varepsilon,\rm coh}(N,V)$ be the unique root of $\mathcal E_{\rm coh}(r;N,V)=\varepsilon$, where~\eqref{coh:eq:errors} uses $\lambda$ in~\eqref{supp:eq:capacityslope} and $\vcoh(N)$ in~\eqref{coh:eq:coeff}. Then
\begin{equation}\label{coh:eq:second}
 \log_2M^*_{\rm coh}(n,\varepsilon,N,V)
 =nC(N)+\sqrt n\,r_{\varepsilon,\rm coh}(N,V)+o(\sqrt n).
\end{equation}
If $r_\varepsilon(N,V)$ is the unrestricted root of $\mathcal E(r;N,V)=\varepsilon$, then
\begin{equation}\label{coh:eq:strict}
 r_{\varepsilon,\rm coh}(N,V)<r_\varepsilon(N,V)
 \qquad (N\le V<\infty).
\end{equation}
Thus $V=N$ is the exact first-order recovery threshold, but there is no finite second-order recovery threshold in this nondegenerate setting.
\end{theorem}
The statement is about the optimal asymptotic coefficient, not about a pointwise ordering of all finite-block codes. It does not treat the identity boundary, whose unrestricted coefficient is degenerate and is proved separately in Supplementary Section~\ref{supp:subsec:identity}.

\subsection{Coding bounds from the preceding proofs}\label{coh:subsec:operational}

We reuse the converse and
achievability bounds from the proof of Theorem~\ref{supp:thm:main}. The converse
bound~\eqref{supp:eq:convCDF} retains the dependence on the input
photon-number distribution, allowing us to account for the Poisson
fluctuations of coherent states. For achievability, we adapt the
PGM-based bound~\eqref{supp:eq:randomcoding} to phase-dephased coherent
states by establishing the corresponding thermal domination and
likelihood estimates.

Specifically, for the converse, consider a sequence of codes of size \(M_n\) satisfying~\eqref{supp:eq:constraints}, with average decoding error probability \(\varepsilon_n\) as defined in~\eqref{supp:eq:codeerror}, and suppose that $\log_2 M_n=nC(N)+r\sqrt n+o(\sqrt n).$ Let \(\mathsf K\) denote the total photon-number outcome on the average input state, and define \(S_n\coloneqq(\mathsf K-nN)/\sqrt n\). Combining the converse bound \eqref{supp:eq:convCDF} with the truncation estimate \eqref{supp:eq:truncatederror} gives $\varepsilon_n
\geq \mathbb E[F_{n,\mathsf K}(a_n)]-O(n^{-1/2}),$ where \(F_{n,k}\) is the likelihood cumulative distribution function defined in \eqref{supp:eq:thresholdCDF} and \(a_n=\log_2 M_n-O(\log n)\). Here we have replaced the truncated photon-number distribution \eqref{supp:eq:truncatedcount} by the original one, which incurs only an additional \(O(n^{-1})\) error by \eqref{supp:eq:discardedprobability}. Since \(a_n=nC(N)+r\sqrt n+o(\sqrt n)\), applying the uniform Gaussian lower bound~\eqref{supp:eq:quantitativeglobal} and the Lipschitz continuity of \(\Phi\) yields
\begin{equation}\label{coh:eq:importconverse}
 \varepsilon_n\ge
 \E\Phi\!\left(\frac{r-\lambda S_n}{\sqrt{\vph(N)}}\right)-o(1).
\end{equation}
For a fixed sequence of code sizes, the remainder in~\eqref{coh:eq:importconverse} is uniform over all codes satisfying~\eqref{supp:eq:constraints}.


For achievability, reuse the proof of~\eqref{supp:eq:randomcoding} for independent received states $W_m$ after the phase dephasing~\eqref{coh:eq:dephasingdefinition}. These replace the fixed-number states~\eqref{supp:eq:receivedcodebook}. With reference $\sigma_n$ from~\eqref{supp:eq:omegadef} and $\E W_m\le c_n\sigma_n$, that argument gives
\begin{equation}\label{coh:eq:importach}
 \varepsilon_n\le\frac1M\sum_{m=1}^{M}
 \Pr\{L_m\le\gamma\}+(M-1)c_n2^{-\gamma}
\end{equation}
for some deterministic codebook, whenever $L_m$ is the commuting likelihood for the rotated correct state. The same argument works for independent, nonidentically distributed message ensembles. The construction below verifies these hypotheses with $c_n=O(1)$.

\subsection{Coherent photon statistics}\label{coh:subsec:photonstatistics}

To identify the part of the variance unavailable for modulation, recall the total-variance identity~\eqref{supp:eq:shotnoise}. Recall from Section \ref{supp:subsec:capacitymoments} that \(E=\sum_{i=1}^{n}|\alpha_i|^2\) and \(K\) are the mean photon number and total photon-number measurement outcome of the randomly selected coherent state. Conditional on \(E\), \(K\) is Poisson:
\begin{equation}\label{coh:eq:poisson}
 K\mid E\sim\operatorname{Poisson}(E),\qquad
 \E K=\E E,\qquad \Var(K)=\E E+\Var(E).
\end{equation}
Combining \eqref{coh:eq:poisson} with \eqref{supp:eq:constraints} gives $\E E\le n\min\{N,V\}$. Applying Theorem \ref{supp:thm:main} with the mean constraint parameter \(\min\{N,V\}\) and variance constraint parameter \(V\) gives the upper bound for \eqref{coh:eq:first} for \(V>0\). For \(V=0\), only vacuum inputs are possible, yielding zero capacity.

\subsection{Achievability with spherical coherent signals}\label{coh:subsec:achievability}
We construct coherent signals satisfying the same mean--variance constraint \eqref{supp:eq:constraints}, then use a permissible receiver operation to reduce their outputs to commuting likelihoods. Global-phase dephasing is imposed only in this achievable construction; no such operation is assumed harmless in the converse.
Fix a finite list of energies $E_m=nN+t_m\sqrt n$ with bounded $t_m$. Choose independent Haar-distributed unit vectors $u_m$ and send the \emph{pure} coherent state $\ket{\sqrt{E_m}u_m}$. As part of the receiver, deliberately dephase global optical phase before decoding. This is a legitimate degrading receiver operation for achievability. Write the phase-dephasing channel explicitly as
\begin{equation}\label{coh:eq:dephasingdefinition}
 \Theta(X)\coloneqq\frac1{2\pi}\int_0^{2\pi}
 e^{-i\theta\widehat N_n}X e^{i\theta\widehat N_n}\,d\theta
 =\sum_{k=0}^{\infty}\Pi_{n,k}X\Pi_{n,k}.
\end{equation}
The integral removes matrix elements between unequal total photon numbers. Covariance identifies the received dephased state with the channel output on
\begin{equation}\label{coh:eq:phaseinput}
 \Theta\!\left(\kb{\sqrt E u}\right)=
 \sum_{k=0}^{\infty}p_E(k)\kb{u;k},\qquad
 p_E(k)\coloneqq e^{-E}\frac{E^k}{k!}.
\end{equation}

\subsubsection{Uniform domination of the averaged outputs}\label{coh:subsubsec:domination}
The PGM bound~\eqref{coh:eq:importach} needs an averaged-competitor comparison with $\sigma_n$ from~\eqref{supp:eq:omegadef}. We prove that this factor is bounded for energy offsets of order $\sqrt n$, using the exact ratio of Poisson photon weights to the thermal sector weights~\eqref{supp:eq:thermaldecomp}.
The Haar average of~\eqref{coh:eq:phaseinput} is
\begin{equation}\label{coh:eq:sphereaverage}
 A_{n,E}\coloneqq\sum_{k=0}^{\infty}p_E(k)\frac{\Pi_{n,k}}{d_{n,k}},
 \qquad d_{n,k}=\binom{n+k-1}{k}.
\end{equation}
The input thermal state has the same sector decomposition with probabilities
$\pi_n(k)=d_{n,k}N^k/(N+1)^{n+k}$. Their exact ratio is (with $\Gamma(n)=(n-1)!$ for positive integers $n$)
\begin{equation}\label{coh:eq:ratio}
 R_k\coloneqq\frac{p_E(k)}{\pi_n(k)}
 =e^{-E}(N+1)^n
 \left(\frac{E(N+1)}N\right)^k\frac{\Gamma(n)}{\Gamma(n+k)}.
\end{equation}
Set $a\coloneqq E(N+1)/N$. Then $R_{k+1}/R_k=a/(n+k)$. For all sufficiently large $n$, a maximizing index is $k_*\coloneqq\lceil a-n\rceil$ (an adjacent index can tie). In particular $n+k_*=a+O(1)$. Uniform Stirling expansions at $E=nN+t\sqrt n$, for bounded $t$, yield
\begin{equation}\label{coh:eq:ratiostirling}
\begin{aligned}
 \ln R_{k_*}
 &=-E+n\ln(N+1)+(a-n)\ln a\\
 &\quad +(n-\tfrac12)\ln n-n
 -(a-\tfrac12)\ln a+a+o(1)\\
 &=\frac12\ln(N+1)
 +\frac{t\sqrt n}{N}
 -(n-\tfrac12)\ln\!\left(1+\frac{t}{N\sqrt n}\right)+o(1)\\
 &=\frac12\ln(N+1)+\frac{t^2}{2N^2}+o(1).
\end{aligned}
\end{equation}
Replacing $a$ by $n+k_*$ in the first line changes the expansion only by $o(1)$, because it is at the maximum up to $O(1)$ in an index of order $n$. More explicitly the first derivative is $O(n^{-1})$ and the second derivative is $O(n^{-1})$ in that interval. Define $c_{n,E}\coloneqq\sup_{k\in\mathbb N_0}R_k$. The componentwise comparison in~\eqref{coh:eq:ratio} and expansion~\eqref{coh:eq:ratiostirling} give
\begin{equation}\label{coh:eq:dominate}
 A_{n,E}\le c_{n,E}\tau_N^{\otimes n},\qquad
 c_{n,E}=(1+o(1))\sqrt{N+1}\,e^{t^2/(2N^2)}=O(1).
\end{equation}
Applying the channel proves domination of the Haar-averaged received state $\mathcal G_{\kappa,\nu}^{\otimes n}(A_{n,E})$ by \(c_{n,E}\sigma_n\), where $\sigma_n=\tau_{\kappa N+\nu}^{\otimes n}$ is defined in~\eqref{supp:eq:omegadef}. The operator bound~\eqref{coh:eq:dominate} is uniform over the finitely many energy offsets used in the code. It supplies the competing-output hypothesis of~\eqref{coh:eq:importach}, just as~\eqref{supp:eq:averagedomination} did for fixed-number signals.

\subsubsection{The coherent likelihood and its variance}\label{coh:subsubsec:likelihood}
We now calculate the likelihood for the dephased coherent signals~\eqref{coh:eq:phaseinput}. Compared with~\eqref{supp:eq:likelihoodcentered}, the initial photon count is Poisson rather than fixed. Its additional variance yields $\vcoh(N)$ in~\eqref{coh:eq:coeff} and the limiting error used in~\eqref{coh:eq:importach}.
Define $q_E(j)\coloneqq\sum_{k=0}^{\infty}p_E(k)q_k(j)$, with $p_E$ from~\eqref{coh:eq:phaseinput} and $q_k$ from~\eqref{supp:eq:explicitq}. This is the output count distribution obtained by Poisson mixing the fixed-number inputs. Rotating $u$ into the first mode as in~\eqref{supp:eq:representativerotation} gives the phase-dephased received state
\begin{equation}\label{coh:eq:cohoutput}
 \Omega_{n,E}\coloneqq\left(\sum_{j=0}^{\infty}q_E(j)\kb j\right)
 \otimes\tau_\nu^{\otimes(n-1)}.
\end{equation}
Averaging~\eqref{supp:eq:pgf} over $p_E$ and using $\sum_{k=0}^{\infty}p_E(k)a^k=e^{E(a-1)}$ gives
\begin{equation}\label{coh:eq:cohpgf}
 \sum_{j=0}^{\infty}q_E(j)z^j=
 \frac1{1+\nu(1-z)}
 \exp\!\left[-\frac{\kappa E(1-z)}{1+\nu(1-z)}\right].
\end{equation}
Equivalently,
\begin{equation}\label{coh:eq:compound}
 J_E\coloneqq G_0+\sum_{i=1}^{P_E}Z_i,
 \qquad P_E\sim\operatorname{Poisson}(E),
\end{equation}
where $P_E$, $G_0$, and the sequence $(Z_i)_{i\ge1}$ are mutually independent. The geometric variable $G_0$ and the jumps $Z_i$ have the same distributions as in~\eqref{supp:eq:Jrepresentation}. The random upper limit $P_E$ replaces the deterministic number $k$ of signal contributions; the random sum $J_E$ is not independent of $P_E$. Thus
\begin{equation}\label{coh:eq:compoundmoments}
\begin{aligned}
 \E J_E&=\kappa E+\nu,\\
 \Var(J_E)&=\nu(\nu+1)+E\,\E Z_i^2
 =\nu(\nu+1)+\kappa(2\nu+1)E.
\end{aligned}
\end{equation}
For clarity, the compound-Poisson variance uses the \emph{second moment} $\E Z_i^2$, not $\Var(Z_i)$: conditioning on $P_E$ adds the term $\kappa^2E$.

Let $R_n$ be the total count in the other $n-1$ thermal modes, as in~\eqref{supp:eq:loglikelihooddefinition}. In the common eigenbasis of $\Omega_{n,E}$ and the reference $\sigma_n$ from~\eqref{supp:eq:omegadef}, define $L^{\rm coh}_{n,E}$ by the logarithm of their eigenvalue ratio, sampled under $\Omega_{n,E}$. Replacing $q_k$ by $q_E$ in~\eqref{supp:eq:likelihoodlogs}--\eqref{supp:eq:likelihood} gives
\begin{equation}\label{coh:eq:cohL}
\begin{aligned}
 L^{\rm coh}_{n,E}
 &=n\log_2(\kappa N+\nu+1)-(n-1)\log_2(\nu+1)\\
 &\quad+\beta_{\kappa N+\nu}J_E+
 (\beta_{\kappa N+\nu}-\beta_\nu)R_n+\log_2q_E(J_E)\\
 &=nC(N)+\lambda(E-nN)+Y_{n,E}+g(\nu)+\log_2q_E(J_E),
\end{aligned}
\end{equation}
Here the centered linear count term is defined by
\begin{equation}\label{coh:eq:centeredY}
 Y_{n,E}\coloneqq\beta_{\kappa N+\nu}(J_E-\kappa E-\nu)
 +(\beta_{\kappa N+\nu}-\beta_\nu)(R_n-(n-1)\nu).
\end{equation}
As in~\eqref{supp:eq:fullcenteredlikelihood}, $\E Y_{n,E}=0$ but it is not the full centered likelihood: the latter also includes $\log_2q_E(J_E)+H(q_E)$. In particular, $\E L^{\rm coh}_{n,E}=nC(N)+\lambda(E-nN)+g(\nu)-H(q_E)$. Independence of the first-mode and remaining counts gives
\begin{equation}\label{coh:eq:cohYvar}
\begin{aligned}
 \Var(Y_{n,E})={}&\beta_{\kappa N+\nu}^2
 [\kappa(2\nu+1)E+\nu(\nu+1)]\\
 &+(\beta_{\kappa N+\nu}-\beta_\nu)^2(n-1)\nu(\nu+1).
\end{aligned}
\end{equation}
Division by $n$ at $E=nN+O(\sqrt n)$ gives $\vcoh(N)$ in~\eqref{coh:eq:coeff}.

To apply the ordinary independent-summand estimate~\eqref{supp:eq:BE}, rather than assume a central limit theorem for a random number of summands, split $P_E$ into $n$ independent Poisson variables of means $E/n$. The signal part in~\eqref{coh:eq:compound} is thereby a sum of $n$ independent compound-Poisson variables. For $E/n$ in a compact neighborhood of $N$, their third absolute centered moments are uniformly bounded: the jump distribution has finite moments of all orders and the Poisson parameter is bounded. Combining them with the independent thermal variables and applying Berry--Esseen gives the uniform normal approximation for $Y_{n,E}$. The entropy correction satisfies
\begin{equation}
 \E[-\log_2q_E(J_E)]=H(q_E)\le g(\kappa E+\nu)=O(\log n).
\end{equation}
For every fixed $a>0$, Markov's inequality bounds the probability that the correction exceeds $a\sqrt n$ in magnitude by $O((\log n)/\sqrt n)$. Thus it is $o_{\Pr}(\sqrt n)$, meaning that its ratio to $\sqrt n$ converges to zero in probability, uniformly over the chosen bounded offsets. The event inclusions~\eqref{supp:eq:logshiftCDFsandwich}, now applied to this coherent-state likelihood, prove
\begin{equation}\label{coh:eq:cohCLT}
 \Pr\{L^{\rm coh}_{n,E}\le nC(N)+r\sqrt n+O(\log n)\}
 \longrightarrow \Phi\!\left(\frac{r-\lambda t}{\sqrt{\vcoh(N)}}\right).
\end{equation}
At $\nu=0$, omit the thermal terms; the first-mode count is simply Poisson with mean $\kappa E$, and the same argument applies.

The PGM construction~\eqref{coh:eq:importach} and~\eqref{coh:eq:dominate} now apply with a bounded $c_n$. Taking $\gamma=\log_2M+\log_2n+O(1)$ makes the interference error vanish. Averaging~\eqref{coh:eq:cohCLT} over the prescribed energy offsets yields the objective defining $\mathcal E_{\rm coh}$.

\subsubsection{Enforcing both physical moments}\label{coh:subsubsec:moments}
The coherent likelihood limit~\eqref{coh:eq:cohCLT} provides an error estimate at prescribed energies. We must also realize the minimizing distribution in~\eqref{coh:eq:errors} without exceeding the physical photon variance, which includes the Poisson contribution~\eqref{coh:eq:poisson}. Here only an $o(\sqrt n)$ rate remainder is claimed, so a fixed slack followed by a limit suffices.
For $V>N$, apply Lemma~\ref{supp:lem:scalar} to the coherent objective in~\eqref{coh:eq:errors}. The optimal centered energy offset $T$ takes two values $t_1,t_2$ with probabilities $p_1,p_2$ and variance $V-N$. These two settings specify mean energies. Photon counts at either setting still fluctuate according to~\eqref{coh:eq:poisson}. For $0<\delta<1$, contract the offsets to leave variance slack and shift them downward to leave mean slack. Unlike integer photon numbers, the coherent energies may be any nonnegative real numbers; only the message counts must be rounded. Use energies
\begin{equation}
 E_{n,j}\coloneqq nN+\sqrt n[(1-\delta)t_j-\delta].
\end{equation}
They are positive for large $n$. Assign integer message counts with fractions $p_j+O(M^{-1})$. The mean energy is $nN-\delta\sqrt n+O(n/M)$ and its variance is
$n(1-\delta)^2\Var(T)+O(n^2/M)$. Therefore the actual photon variance, the sum of these two quantities by~\eqref{coh:eq:poisson}, is at most $nV$ for sufficiently large $n$. Every direction realization has these same moments. First take $n\to\infty$ and then $\delta\downarrow0$.

For $V=N$, use the single energy $E=nN$ in every message. Its actual variance is exactly $nN$ and its energy variance is zero. This proves the matching direct bound for~\eqref{coh:eq:second} at the boundary as well. For $0<V<N$, the same single-energy construction at $E=nV$ attains first-order rate $C(V)$, proving the lower bound in~\eqref{coh:eq:first}. At $V=0$,~\eqref{coh:eq:poisson} forces vacuum inputs and the first-order rate is zero.

\subsection{The coherent-state converse}\label{coh:subsec:converse}
We now show that retaining optical phase or choosing a different coherent codebook cannot improve the limiting error achieved above. The unrestricted converse~\eqref{coh:eq:importconverse} reduces the problem to the photon statistics~\eqref{coh:eq:poisson}; conditional Poisson fluctuations produce an independent Gaussian term in the limit.
Take a sequence of coherent codes with rate offset $r$ and errors bounded above by a constant less than one. Define
\begin{equation}\label{coh:eq:TandU}
 T_n\coloneqq\frac{E-nN}{\sqrt n},\qquad
 U_n\coloneqq\frac{K-E}{\sqrt n},\qquad S_n\coloneqq T_n+U_n.
\end{equation}
We first justify tightness rather than assume that a near-capacity code uses exactly the allowed mean. Since $\Var(S_n)\le V$ and $\E S_n\le0$, a subsequence with $\E S_n\to-\infty$ would satisfy $S_n\to-\infty$ in probability, by Chebyshev's inequality. The expectation in~\eqref{coh:eq:importconverse} would then tend to one, a contradiction. Therefore the means of $S_n$, equivalently of $T_n$, are bounded. Moreover,
\begin{equation}\label{coh:eq:Tmoments}
 \E T_n\le0,\qquad
 \Var(T_n)=\frac{\Var(E)}n\le V-\frac{\E E}{n}
 =V-N+O(n^{-1/2}).
\end{equation}
The variables $T_n$ have uniformly bounded second moments. As in~\eqref{supp:eq:uniformintegrability}, this both bounds the probability outside large intervals and controls the expectation in those tails. Thus subsequences have weak limits and their means pass to the limit. Moreover, $\Pr\{|T_n|>a\sqrt n\}\le \E[T_n^2]/(a^2n)\to0$ for each $a>0$, proving $E/n=N+T_n/\sqrt n\to N$ in probability.

Choose a subsequence on which $T_n$ converges in distribution to $T$ and its means converge. Uniform integrability preserves the mean, so $\E T\le0$. Lower semicontinuity of second moments, together with convergence of the means, gives $\Var(T)\le V-N$. The Poisson conditional characteristic function is
\begin{equation}\label{coh:eq:charU}
 \E[e^{itU_n}\mid E]
 =\exp\{E(e^{it/\sqrt n}-1-it/\sqrt n)\}
 \longrightarrow e^{-Nt^2/2}
\end{equation}
in probability. Indeed, the exponent is $-t^2E/(2n)+O(E/n^{3/2})$, and $E/n\to N$. Define $D_n(t)\coloneqq\E[e^{itU_n}\mid E]-e^{-Nt^2/2}$. Then $|D_n(t)|\le2$, and for every $a>0$, $\E|D_n(t)|\le a+2\Prb\{|D_n(t)|>a\}$. First let $n\to\infty$, using~\eqref{coh:eq:charU}, and then $a\downarrow0$ to obtain $\E|D_n(t)|\to0$. For real $s,t$,
\begin{equation}
\begin{aligned}
 \E[e^{isT_n+itU_n}]
 &=\E\!\left[e^{isT_n}\E(e^{itU_n}\mid E)\right]\\
 &\longrightarrow \E[e^{isT}]e^{-Nt^2/2}.
\end{aligned}
\end{equation}
Thus $(T_n,U_n)$ converges jointly to $(T,\sqrt N Z)$ with an independent standard normal $Z$.

For fixed $r$, the function in~\eqref{coh:eq:importconverse} is bounded and continuous. Its limiting expectation is
\begin{equation}\label{coh:eq:gaussconvolution}
\begin{aligned}
 \E\Phi\!\left(\frac{r-\lambda(T+\sqrt N Z)}{\sqrt{\vph(N)}}\right)
 &=\E\Phi\!\left(\frac{r-\lambda T}{\sqrt{\vph(N)+\lambda^2N}}\right)\\
 &\ge\mathcal E_{\rm coh}(r;N,V).
\end{aligned}
\end{equation}
The equality follows from the definition of $\Phi$ in~\eqref{supp:eq:normalCDF}: introduce another independent standard normal $Z'$ and observe that $\sqrt{\vph(N)}Z'+\lambda\sqrt N Z$ is normal with variance $\vcoh(N)$. Every subsequential limit satisfies the same lower bound, proving the coherent converse. For fixed $r$, nearly optimal codes can be assumed to have errors bounded below one by the achievability construction just established. Thus the preceding argument also establishes the limiting-error converse, not just the rate converse.

The direct and converse limiting errors coincide. Strict monotonicity in~\eqref{coh:eq:errors} permits inversion at every $0<\varepsilon<1$, proving~\eqref{coh:eq:second}. For a sequence of larger code sizes, the same converse is evaluated at any fixed smaller rate offset using monotonicity of $F_{n,k}$ in~\eqref{supp:eq:thresholdCDF}, as in~\eqref{supp:eq:logconverseerror}. No expurgation or message deletion is used, since either could change the mean and variance constraints.

\subsection{Why the second-order gap is strict}\label{coh:subsec:strictgap}
Lemma~\ref{supp:lem:scalar} gives a direct test for equality of the coherent and unrestricted limiting errors. At positive variance the unrestricted optimizer has exactly two support points, while shot noise gives the limiting photon-number offset of a coherent code a continuous density.

Let $T$ have a minimizing distribution for $\mathcal E_{\rm coh}(r;N,V)$ in~\eqref{coh:eq:errors}, and let $Z$ be an independent standard normal variable. The convolution $S\coloneqq T+\sqrt N Z$ has mean zero and variance $\Var(T)+N\le V$. Writing $P_T$ for the distribution of $T$, its density is
\begin{equation}\label{coh:eq:convolutiondensity}
 p_S(s)\coloneqq\int_{\mathbb R}\frac{1}{\sqrt{2\pi N}}
        \exp\!\left[-\frac{(s-t)^2}{2N}\right]dP_T(t)>0
        \qquad(s\in\mathbb R).
\end{equation}
Its unrestricted objective equals $\mathcal E_{\rm coh}(r;N,V)$ by~\eqref{coh:eq:gaussconvolution}. Since $N>0$ and $V\ge N$, the two-point characterization in Lemma~\ref{supp:lem:scalar} applies to the unrestricted objective under the affine map~\eqref{supp:eq:affinemoments}. The distribution with density~\eqref{coh:eq:convolutiondensity} cannot be its optimizer. Thus
\begin{equation}\label{coh:eq:stricterror}
 \mathcal E(r;N,V)<\mathcal E_{\rm coh}(r;N,V)
 \quad\text{for every finite }r\text{ and }N\le V<\infty.
\end{equation}
At $r=r_{\varepsilon,\rm coh}$, the left side is strictly below $\varepsilon$. Strict increase of $\mathcal E$ then implies~\eqref{coh:eq:strict}. This completes the proof of Theorem~\ref{coh:thm:coherent}.

The correspondence~\eqref{supp:eq:conjugatingreduction} also applies here: for phase-conjugating channels, global Fock-basis transposition sends $\ket{\boldsymbol\alpha}$ to $\ket{\overline{\boldsymbol\alpha}}$. The channel correspondence therefore preserves the coherent-state restriction as well as the photon moments, so the same statements apply in its physical parameter regime.

\subsection{Interpretation and moment saturation}\label{coh:subsec:interpretation}
Theorem~\ref{coh:thm:coherent} distinguishes first-order recovery from second-order optimality. We summarize that distinction in terms of the variance identity~\eqref{coh:eq:poisson} and explain what saturation of the scalar moment allowance means for finite codebooks.
Lemma~\ref{supp:lem:scalar} gives variance $V$ for the unrestricted optimal offsets and variance $V-N$ for the coherent optimal energy offsets when $V>N$. For finite codes, the number-state construction obeys~\eqref{supp:eq:roundingvariance}. For coherent states, the construction in Section~\ref{coh:subsubsec:moments} uses the Poisson variance identity~\eqref{coh:eq:poisson} to enforce both bounds.

Below $V=N$, ordinary coherent signals cannot use the full mean energy and lose first-order rate. At and above $V=N$, they recover $C(N)$, but their scaled photon-number probability distributions retain an independent Gaussian convolution. The unrestricted optimizer is not subject to this restriction. This gives a strict comparison of asymptotic coefficients, not a pointwise comparison of every finite-block code. Removing the variance constraint is a different order of limits; no formula here substitutes $V=\infty$.

\section{Finite-block formulas}\label{supp:app:finite}
We first turn the PGM guarantee~\eqref{supp:eq:exactPGM} into scalar finite-block sums for the general Gaussian channel. We then derive a common PGM bound for the pure-loss constructions in Sections~\ref{supp:subsec:finitepureloss} and~\ref{supp:subsec:coherentcomparison}. Recall the representative output $\omega_{n,k}$ in~\eqref{supp:eq:omegadef} and averaged competitor $\overline R_m$ in~\eqref{supp:eq:competingaverage}. For $n\ge2$, let $r$ be the photon count in the first mode and $q$ the total count in the remaining $n-1$ modes; these are summation indices in the following formulas, not the rate offset or a probability distribution. Write
\begin{equation}\label{supp:eq:thermalmultiplicityweight}
 t_{\nu,n-1}(q)\coloneqq(\nu+1)^{-(n-1)}
       \left(\frac{\nu}{\nu+1}\right)^q.
\end{equation}
For $\nu=0$, its value is one at $q=0$ and zero at $q>0$. The eigenvalue of $\omega_{n,k}$ in such an occupation vector is
\begin{equation}\label{supp:eq:numericalsignaleigenvalue}
 w_k(r,q)\coloneqq q_k(r)t_{\nu,n-1}(q),
\end{equation}
with multiplicity $d_{n-1,q}$ from~\eqref{supp:eq:dimension}, because that many occupations of the remaining $n-1$ modes have total $q$. The weight $t_{\nu,n-1}(q)$ in~\eqref{supp:eq:thermalmultiplicityweight} belongs to one occupation vector; multiplying it by $d_{n-1,q}$ gives the total-count probability. The eigenvalue of $\overline R_m$ on the total-$j$ sector is
\begin{equation}\label{supp:eq:numericalcompetitoreigenvalue}
 h_m(j)\coloneqq\frac1{d_{n,j}}\sum_{\substack{\ell=1\\\ell\ne m}}^Mp_{j|k_\ell}.
\end{equation}
The eigenvalues~\eqref{supp:eq:numericalsignaleigenvalue} and~\eqref{supp:eq:numericalcompetitoreigenvalue} share an occupation basis. The binary cost~\eqref{supp:eq:binarycost} is therefore the sum of their minima, with the above multiplicity:
\begin{equation}\label{supp:eq:computableam}
 a_m=\sum_{j=0}^{\infty}\sum_{r=0}^j d_{n-1,j-r}
       \min\{q_{k_m}(r)t_{\nu,n-1}(j-r),\ h_m(j)\}.
\end{equation}
All summands are nonnegative. The probability mass function $q_k$ is given explicitly in~\eqref{supp:eq:explicitq}, and its generating function is~\eqref{supp:eq:pgf}. The transition probabilities $p_{j|k}$ are given by \eqref{supp:eq:transition}. Thus every quantity in \eqref{supp:eq:computableam} is explicit.

Let $a_m^{(j_{\max})}$ denote the sum restricted to $j\le j_{\max}$. Since each minimum is at most its first argument,
\begin{equation}\label{supp:eq:costtail}
 0\le a_m-a_m^{(j_{\max})}
 \le\sum_{j=j_{\max}+1}^{\infty}p_{j|k_m}
 \le\frac{\kappa k_m+n\nu}{j_{\max}+1}.
\end{equation}
The omitted output count has mean $\kappa k_m+n\nu$ by~\eqref{supp:eq:photonmean}, summed over modes. Since it is integer valued, the event of exceeding $j_{\max}$ requires at least $j_{\max}+1$ photons. Markov's inequality gives the last bound. The exact tail sum is usually much sharper. An upper error certificate must add such a tail bound to a truncated computation; a bare partial sum is a lower bound on $a_m$, not an upper bound. More explicitly, if $t_m$ bounds the omitted tail, define
\begin{equation}
 a_m^{\rm up}\coloneqq\min\{1,a_m^{(j_{\max})}+t_m\}.
\end{equation}
Then $a_m\le a_m^{\rm up}\le1$, so \eqref{supp:eq:exactPGM} and the monotonicity of $f_M(x)=x(1-x/M)$ on $[0,1]$ give the certified achievable bound
\begin{equation}
 \varepsilon_n\le\frac1M\sum_{m=1}^M a_m^{\rm up}\left(1-\frac{a_m^{\rm up}}M\right).
\end{equation}
The cap at one is important: a loose tail bound could otherwise leave the interval on which the monotonicity argument was proved. For $n=1$, omit the $q$ sum and use $a_m=\sum_{r=0}^\infty\min\{q_{k_m}(r),\sum_{\substack{\ell=1\\\ell\ne m}}^Mq_{k_\ell}(r)\}$.

\par\medskip\noindent\textbf{A common PGM bound for pure loss.}
The rank-one conditional outputs in the pure-loss constructions below allow us to bound the PGM success directly. We set $\kappa=\eta\in(0,1)$ and $\nu=0$, and consider $n\ge1$, $M\ge2$, and received states of the form
\begin{equation}\label{supp:eq:comparisonsectorstates}
 W_m=\sum_{j=0}^\infty r_m(j)\kb{u_m;j},
 \qquad \sum_{j=0}^\infty r_m(j)=1,
\end{equation}
where each $r_m$ is a prescribed probability distribution and the directions $u_m$ are chosen independently from Haar measure. Passively distributed Fock inputs have this form with the binomial sector weights specified below. Ordinary coherent inputs after global-phase dephasing~\eqref{coh:eq:dephasingdefinition} also have this form, with Poisson weights of mean $\eta E$ by~\eqref{coh:eq:phaseinput}.

Use the completed PGM \eqref{supp:eq:PGMblock}--\eqref{supp:eq:completedPGM} and let $Z_j=\sum_\ell r_\ell(j)\kb{u_\ell;j}$. For $r_m(j)>0$, the vector $\ket{u_m;j}$ is in the support of $Z_j$. Scalar Jensen applied to the spectral measure of $Z_j$ in this vector gives
\begin{equation}\label{supp:eq:comparisonPGMJensen}
 \begin{aligned}
 \Tr[\Lambda_{m,j}W_{m,j}]
 &=r_m(j)^2\left(\bra{u_m;j}Z_j^{-1/2}\ket{u_m;j}\right)^2\\
 &\ge
 \frac{r_m(j)^2}{\bra{u_m;j}Z_j\ket{u_m;j}}.
 \end{aligned}
\end{equation}
The inverse is restricted to the support as in \eqref{supp:eq:PGMblock}. Conditional on $u_m$, \eqref{supp:eq:twirl} gives
$\E|\langle u_m;j|u_\ell;j\rangle|^2=d_{n,j}^{-1}$ for $\ell\ne m$. Applying Jensen once more to the reciprocal in \eqref{supp:eq:comparisonPGMJensen}, and then averaging over messages, proves the existence of a deterministic code with
\begin{equation}\label{supp:eq:comparisonPGM}
 \varepsilon_n\le
 \frac1M\sum_{m=1}^M\sum_{j=0}^\infty
 \frac{r_m(j)c_m(j)}{r_m(j)+c_m(j)},
 \qquad
 c_m(j)\coloneqq\frac{\sum_{\ell\ne m}r_\ell(j)}{d_{n,j}}.
\end{equation}
We set a summand with zero numerator and denominator to zero. The sums are nonnegative and bounded by one for each message, so the same argument applies to the infinite Poisson sums.

\subsection{A worked finite-block case: pure loss at fixed photon number}\label{supp:subsec:finitepureloss}

For the pure-loss channel, \eqref{supp:eq:lossdecomp} and \eqref{supp:eq:reducedcoherent} give the conditional output $\ket{u;j}$ for the input $\ket{u;k}$. Its sector weights are the binomial probabilities
\begin{equation}
 b_{k,j}(\eta)\coloneqq\binom{k}{j}\eta^j(1-\eta)^{k-j},
\end{equation}
with value zero outside $0\le j\le k$. If every message uses the same photon number $k$, then $r_m(j)=b_{k,j}(\eta)$ and $c_m(j)=(M-1)b_{k,j}(\eta)/d_{n,j}$ in~\eqref{supp:eq:comparisonPGM}. Hence there exists a code satisfying
\begin{equation}\label{supp:eq:purelosscommon}
 \varepsilon_n\le\sum_{j=0}^k b_{k,j}(\eta)
       \frac{M-1}{d_{n,j}+M-1}
 =\E\!\left[\frac{M-1}{d_{n,J}+M-1}\right],
 \qquad J\sim\Bin(k,\eta).
\end{equation}

This is an achievable bound for a finite-block code with exactly $k$ photons in every codeword and its state-based PGM. It has no thermal domination factor and no smoothing parameter. The number $d_{n,j}$ measures how many orthogonal directions are available after $j$ photons arrive; the ratio $(M-1)/d_{n,j}$ compares the number of competitors with that dimension. The outer binomial average accounts for the channel's random loss. Equation~\eqref{supp:eq:purelosscommon} is an achievability guarantee, not a claim that the finite-block optimum or the average PGM error equals its right side.

The achievability bound in \eqref{supp:eq:purelosscommon} applies to the pure-loss channel with a common fixed input photon number. We now derive a converse bound for the same setting. The number of received photons selects a Hilbert-space dimension, and that dimension limits how many messages the receiver can distinguish.

The same mechanism can be seen without the general noisy-channel majorization theorem when every codeword has the same fixed photon number $k$. Let $\rho_{m,j}$ be its normalized output conditional on receiving $j$ photons and let $\Lambda_{m,j}$ be the corresponding decoder block. The probability $b_{k,j}(\eta)$ is independent of $m$, so the conditional message distribution is uniform. Since $0\le\rho_{m,j}\le I_{\mathcal H_{n,j}}$ and $\sum_{m=1}^M\Lambda_{m,j}=I_{\mathcal H_{n,j}}$,
\begin{equation}\label{supp:eq:fixedsectordimension}
 P_{\rm succ\mid j}
 =\frac1M\sum_{m=1}^M\Tr[\Lambda_{m,j}\rho_{m,j}]
 \le\frac1M\sum_{m=1}^M\Tr\Lambda_{m,j}
 =\frac{d_{n,j}}M.
\end{equation}
Combining this with $P_{\rm succ\mid j}\le1$ and the achievable bound~\eqref{supp:eq:purelosscommon} gives
\begin{equation}\label{supp:eq:purelosssandwich}
 \E\left[\left(1-\frac{d_{n,J}}M\right)_+\right]
 \le P_{\rm e}^{*,\,\text{fixed }k}
 \le\E\!\left[\frac{M-1}{d_{n,J}+M-1}\right],
 \qquad J\sim\Bin(k,\eta).
\end{equation}

For $k=\lfloor nN\rfloor$, Stirling's formula for~\eqref{supp:eq:dimension}, followed by the derivative in~\eqref{supp:eq:capacityslope}, gives
\begin{equation}\label{supp:eq:sectordimensionexpansion}
 \log_2d_{n,J}=ng(\eta N)+\beta_{\eta N}(J-n\eta N)+O(\log n)
\end{equation}
uniformly when $|J-n\eta N|\le A\sqrt n$ for each fixed $A$. The displayed linear count term has variance $\beta_{\eta N}^2\eta(1-\eta)k=n\eta(1-\eta)N\beta_{\eta N}^2+O(1)$, which explains~\eqref{supp:eq:purelossdisp}; this is not an exact finite-$n$ variance formula for $\log_2d_{n,J}$. The factor $1-\eta$ records the fact that only random loss remains; fluctuations in the initial total photon number have been removed.

The bounds~\eqref{supp:eq:purelosssandwich} concern the fixed-$k$ problem, and both change near $\log_2 d_{n,J}=\log_2M$. To compare the smooth bounds with a threshold event, choose a transition width $h_n\to\infty$ with $h_n=o(\sqrt n)$, for example $h_n=\log_2n$. The first condition makes $2^{-h_n}$ vanish; the second makes the displacement negligible on the normal fluctuation scale. The lower bound is at least $(1-2^{-h_n})\Prb\{\log_2d_{n,J}\le\log_2M-h_n\}$; the upper bound is at most $\Prb\{\log_2d_{n,J}\le\log_2M+h_n\}+2^{-h_n}$. Stirling's formula and the binomial central limit theorem make the two probabilities have the same limit at $k=\lfloor nN\rfloor$. This explains the pure-loss coefficient: only the random loss changes the available sector dimension.

\subsection{Coherent versus unrestricted signaling}\label{supp:subsec:coherentcomparison}
\begin{figure}[!t]
\centering
\includegraphics[width=\linewidth]{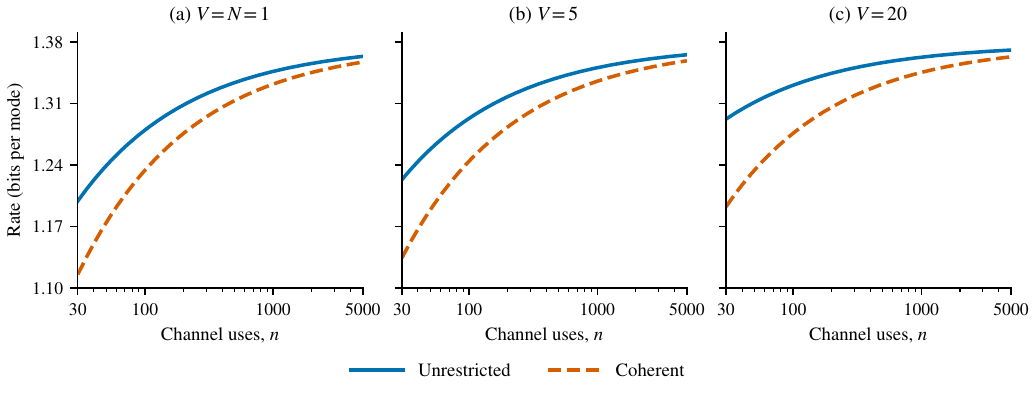}
\caption{\textbf{Second-order comparison.} Pure loss with $\eta=0.5$, $N=1$, and $\varepsilon=0.1$. The panels compare unrestricted and coherent-state rate approximations \eqref{supp:eq:comparisonnormal} at $V=1,5,20$. The curves are approximations, not finite-block achievable or converse bounds.}\label{supp:fig:coherentnormal}
\end{figure}

Figure~\ref{supp:fig:coherentnormal} compares the second-order rate approximations for the same pure-loss channel and physical mean--variance constraints. For $V\ge N$, the two curves are
\begin{equation}\label{supp:eq:comparisonnormal}
 R_{\rm un}^{(2)}(n)\coloneqq C(N)+\frac{r_\varepsilon(N,V)}{\sqrt n},
 \qquad
 R_{\rm coh}^{(2)}(n)\coloneqq C(N)+\frac{r_{\varepsilon,\rm coh}(N,V)}{\sqrt n}.
\end{equation}
The coefficients are defined by \eqref{supp:eq:rroot} and \eqref{coh:eq:errors}--\eqref{coh:eq:second}. For pure loss, \eqref{supp:eq:purelossdisp} and \eqref{coh:eq:coeff} give $\vph(N)=\eta(1-\eta)N\beta_{\eta N}^2$ and $\vcoh(N)=\eta N\beta_{\eta N}^2$. Equation~\eqref{coh:eq:strict} makes the unrestricted approximation strictly larger at every plotted blocklength. 

\FloatBarrier

The curves in Figure~\ref{supp:fig:coherentnormal} omit the remainders in the coding theorems. We next give a finite-block comparison based on explicit achievable and converse bounds.

\subsubsection{An explicit finite-block separation from every coherent encoder}\label{supp:subsubsec:recomputedcomparison}
The main-text comparison in Figure~\ref{fig:coherentfinite} uses a simpler converse that can be evaluated without a moment optimization. We derive it here and combine it with the fixed-photon-number PGM bound~\eqref{supp:eq:purelosscommon}. The resulting separation holds for particular finite blocklengths, independently of the Gaussian approximations and the unspecified constants in the asymptotic remainder.

Consider pure loss with $0<\eta<1$, and set $N_0\coloneqq\min\{N,V\}$. The coherent-state variance identity~\eqref{coh:eq:poisson} implies that the average transmitted energy is at most $nN_0$. Let $\mathsf W$ denote the uniform message and let $\widehat{\mathsf W}$ denote the receiver's estimate. We use $I$ for classical mutual information. Write $\rho_{B^n}^m$ for message $m$'s received state and $\overline\rho_{B^n}\coloneqq M^{-1}\sum_m\rho_{B^n}^m$ for the average received state. Its mean photon number is at most $n\eta N_0$. The Holevo bound, nonnegativity of the individual state entropies, and the maximal entropy of thermal states give\cite{Wilde2017QIT,Serafini2017}
\begin{equation}\label{supp:eq:comparisonholevoinformation}
 I(\mathsf W;\widehat{\mathsf W})
 \le H(\overline\rho_{B^n})-\frac1M\sum_{m=1}^M H(\rho_{B^n}^m)
 \le n g(\eta N_0).
\end{equation}
The last inequality follows from entropy subadditivity and concavity of $g$: among $n$-mode states with a given total mean photon number, equally populated thermal modes maximize entropy. This argument permits a mixture of coherent states for every message and an arbitrary collective decoder.

If the average decoding error is at most $0<\varepsilon\le1/2$, Fano's inequality gives\cite{Wilde2017QIT}
\begin{equation}\label{supp:eq:comparisonfano}
 H(\mathsf W\mid\widehat{\mathsf W})
 \le h_2(\varepsilon)+\varepsilon\log_2 M,
\end{equation}
where $h_2$ is the binary entropy defined after Proposition~\ref{supp:prop:multimodefock}. Combining $H(\mathsf W)=\log_2M$ with~\eqref{supp:eq:comparisonholevoinformation} and~\eqref{supp:eq:comparisonfano} yields the Holevo--Fano rate bound
\begin{equation}\label{supp:eq:comparisonholevofano}
 \frac1n\log_2M_{\rm coh}^*(n,\varepsilon,N,V)
 \le R_{\rm HF}(n)\coloneqq
 \frac{g(\eta\min\{N,V\})+h_2(\varepsilon)/n}{1-\varepsilon}.
\end{equation}
The bound~\eqref{supp:eq:comparisonholevofano} permits every coherent encoder and collective decoder, and suffices for the finite-block separation below.

For Figure~\ref{fig:coherentfinite}, take $\eta=1/2$, $N=1$, $V=1/2$, and $\varepsilon=1/10$. The single-input Fock construction uses $k=n$ photons for every message, so its mean is exactly $n$ and its variance is zero. Replacing $M-1$ by $M$ in~\eqref{supp:eq:purelosscommon} gives the convenient upper error bound
\begin{equation}\label{supp:eq:recomputedpgmbound}
 \varepsilon_n\le A_n(M)\coloneqq
 \sum_{j=0}^{n}2^{-n}\binom nj
       \frac{M}{M+\binom{n+j-1}{j}}.
\end{equation}
Every integer $M\ge2$ with $A_n(M)\le1/10$ therefore certifies an achievable rate. At $n=30$, the choice $M=2{,}248{,}124{,}178$ gives approximately $1.03554$ bits per mode, whereas~\eqref{supp:eq:comparisonholevofano} is approximately $1.02005$ bits per mode. Thus an allowed Fock-state code already exceeds the rate of every allowed coherent-state code at this finite blocklength.

The accompanying \texttt{finite\_comparison.py} records the selected integer $M$, the photon moments, and an upper error certificate at every evaluated blocklength. Floating-point calculations propose $M$; acceptance uses exact integer arithmetic. Each retained summand in~\eqref{supp:eq:recomputedpgmbound} is enclosed by outward rounding on a dyadic grid, and a Hoeffding bound covers omitted binomial tails. The comparison with~\eqref{supp:eq:comparisonholevofano} is also checked without evaluating logarithms: for these parameters it is equivalent to
\begin{equation}\label{supp:eq:exactfiniterategap}
 M^{18}\,2^{40n}\,9^{18}>5^{25n}\,10^{20}.
\end{equation}
The inequality holds at all evaluated integer blocklengths in Figure~\ref{fig:coherentfinite}; the plotted lines join those points. The archive includes the data and certificates, as well as the independently recomputed scalar coefficients for the approximation curves in Figures~\ref{fig:coherentcomparison} and~\ref{supp:fig:coherentnormal}.

\label{page:suppend}
\end{document}